\documentclass[a4paper,11pt]{article}
\usepackage{pos}
\usepackage{tikz}
\usetikzlibrary{calc,arrows.meta,shapes.misc,positioning}
\usepackage{booktabs}
\usepackage{array}
\usepackage{float}
\usepackage{multirow}
\numberwithin{equation}{section}

\newcommand{\bea}{\begin{eqnarray}}
\newcommand{\eea}{\end{eqnarray}}
\newcommand{\be}{\begin{equation}}
\newcommand{\ee}{\end{equation}}
\newcommand{\eps}{\epsilon}
\newcommand{\nn}{\nonumber}
\newcommand{\cC}{\mathcal{C}}
\newcommand{\cN}{\mathcal{N}}
\newcommand{\cO}{\mathcal{O}}
\newcommand{\cT}{\mathcal{T}}
\newcommand{\bR}{\mathbb{R}}

\newcommand{\dd}{\partial}
\newcommand{\jbar}{\bar{j}}
\newcommand{\Qbar}{\overline{Q}}
\newcommand{\de}{\delta}
\newcommand{\s}{\sigma}
\newcommand{\w}{\omega}
\newcommand{\g}{\gamma}
\newcommand{\D}{\Delta}
\newcommand{\La}{\Lambda}
\newcommand{\gYM}{g_{\rm YM}}
\newcommand{\SU}[1]{{\rm SU}(#1)}
\newcommand{\UU}[1]{{\rm U}(#1)}
\newcommand{\SO}[1]{{\rm SO}(#1)}
\newcommand{\Sp}[1]{{\rm Sp}(#1)}
\newcommand{\su}[1]{\mathfrak{su}(#1)}
\newcommand{\PSU}[1]{{\rm PSU}(#1)}
\newcommand{\psu}[1]{\mathfrak{psu}(#1)}
\newcommand{\uu}[1]{\mathfrak{u}(#1)}
\newcommand{\so}[1]{\mathfrak{so}(#1)}
\newcommand{\spLie}[1]{\mathfrak{sp}(#1)}
\newcommand{\norm}[1]{|| \, {#1} \, ||^2}
\DeclareMathOperator{\Li}{Li}

\DeclareMathOperator{\tr}{tr}
\DeclareMathOperator{\PE}{PE}
\newcommand{\trb}[1]{\tr{\left[ {#1} \right]}}
\newcommand{\expb}[1]{\exp{\left[ {#1} \right]}}

\newcommand{\PEb}[1]{\PE{\left[ {#1} \right]}}

\newcommand{\ket}[1]{\lvert #1 \rangle}
\definecolor{nullc}{RGB}{204,32,32}
\newcommand{\blue}{\textcolor{blue}}

\let\oldthebibliography\thebibliography
\renewcommand{\thebibliography}[1]{%
\oldthebibliography{#1}%
\setlength{\itemsep}{8pt}
\setlength{\parsep}{0pt}
\small                          
}

\tikzset{
  dyn/.style  = {circle, draw=black, thick, fill=white,
                 minimum size=5.5pt, inner sep=0pt},
  dlab/.style = {font=\scriptsize, inner sep=1.5pt}
}
 
\newcommand{\dnode}[2]{%
  \node[dyn] at (#1) {};%
  \node[dlab, below=3pt] at (#1) {$#2$};%
}
 
\newcommand{\sbond}[2]{\draw[thick] (#1) -- (#2);}
 
\newcommand{\chevron}[3][3.3pt]{%
  \pgfmathanglebetweenpoints{\pgfpointanchor{#2}{center}}%
                            {\pgfpointanchor{#3}{center}}%
  \edef\bondangle{\pgfmathresult}%
  \draw[thick, line join=round, line cap=round,
        shift={($(#2)!0.5!(#3)$)}, rotate=\bondangle]
       (-2.2pt,#1) -- (1.6pt,0) -- (-2.2pt,-#1);%
}
 
\newcommand{\dbond}[2]{%
  \draw[thick] ($(#1)+(0,1.7pt)$) -- ($(#2)+(0,1.7pt)$);%
  \draw[thick] ($(#1)-(0,1.7pt)$) -- ($(#2)-(0,1.7pt)$);%
  \chevron[3.3pt]{#1}{#2}%
}
 
\newcommand{\tbond}[2]{%
  \draw[thick] (#1) -- (#2);%
  \draw[thick] ($(#1)+(0,2.4pt)$) -- ($(#2)+(0,2.4pt)$);%
  \draw[thick] ($(#1)-(0,2.4pt)$) -- ($(#2)-(0,2.4pt)$);%
  \chevron[3.7pt]{#1}{#2}%
}
 
\newcommand{\dgap}[3]{%
  \draw[thick] (#1,#3) -- ({#1+0.60},#3);%
  \node at ({(#1+#2)/2},#3) {$\cdots$};%
  \draw[thick] ({#2-0.60},#3) -- (#2,#3);%
}
 
\newcommand{\dpic}[1]{%
  \begin{tikzpicture}[baseline=(current bounding box.center),x=1cm,y=1cm]#1\end{tikzpicture}}

\tikzset{
  blk/.style   = {draw, thick, rounded corners=1.5pt, font=\small,
                  minimum width=1.05cm, minimum height=0.72cm, inner sep=2pt},
  dblk/.style  = {blk, double, double distance=1.2pt},   
  nblk/.style  = {blk, draw=nullc, text=nullc},
  ar/.style    = {-{Stealth[length=5pt,width=4pt]}, thick},
  nar/.style   = {ar, draw=nullc},
  lbl/.style   = {font=\footnotesize, inner sep=2pt},
  mth/.style   = {inner sep=3pt, font=\large},
  xout/.style  = {cross out, draw=nullc, line width=1pt,
                  minimum size=8pt, inner sep=0pt},
}
\newcommand{\fan}[1]{%
  \draw[ar] ([xshift=-2.2mm]#1.north) -- ++(-0.30,0.70);
  \draw[ar] ([xshift= 2.2mm]#1.north) -- ++( 0.30,0.70);}
\newcommand{\tvdots}[3][black]{%
  \foreach \k in {0,1,2} {\fill[#1] (#2,{#3+\k*0.33}) circle (0.037);}}

\title{Modave Lecture Notes: Operators, Index, Black Holes and Fortuity
in $\mathcal{N}=4$ Super-Yang-Mills}
\ShortTitle{Operators, Index, Black Holes and Fortuity
in $\mathcal{N}=4$ Super-Yang-Mills}

\author{Siyul Lee}

\affiliation{Instituut voor Theoretische Fysica, KU Leuven, 
Celestijnenlaan 200D, 3001 Leuven, Belgium.}

\emailAdd{siyul.lee@kuleuven.be}

\abstract{We explore operators in the $\cN=4$ super-Yang-Mills (SYM) theory:
how to count and write, with a goal of understanding black holes microscopically.
We start with representations of Lie, conformal, and superconformal algebras,
which provide the basic organizing principle for the operators.
Then we turn to the index, a crucial tool for counting states/operators
in supersymmetric theories.
We define the index, discuss how it is invariant under continuous deformations,
and learn how to use it to count BPS operators so that it matches the
supersymmetric AdS$_5$ black hole entropy via the AdS/CFT correspondence.
After discussing a shortcoming of the index, 
we study the operators more individually in the second half.
We examine the concrete $\frac12$-BPS spectrum on both sides of the correspondence
and meet giant gravitons.
Finally, we reach the most mysterious part of the spectrum where true black hole
microstates live. The last lecture will be a review of the fortuity program,
with focus on foundational and motivational aspects and progress in $\cN=4$ SYM.
This includes the census, constructions and composite structure of fortuitous operators,
as well as their connection to black hole hairs and their quantum corrections.
\\[10pt]
These lecture notes are based on a series of lectures given at
the 22nd edition of the Modave Summer School in Mathematical Physics (2026).}

\FullConference{
}

\tableofcontents

\begin{document}
\maketitle

\setcounter{section}{-1}

\section{Motivation}

Hawking radiation \cite{Hawking:1974rv,Hawking:1975vcx} is evidence that
the temperature of the black hole, computed from the surface gravity,
is not an equational artifact but an actual thermodynamic entity.
Similarly, microscopic origin of the black hole entropy computed from
the horizon area \cite{Bekenstein:1972tm,Bekenstein:1973ur,Bekenstein:1974ax},
is further evidence that black hole thermodynamics \cite{Bardeen:1973gs}
is not merely an analogy but an actual thermodynamic and statistical mechanical phenomenon.
Quantized number of microscopic states for the gigantic gravitational object with
matching entropy. There is no better window to quantum gravity.

The AdS/CFT correspondence \cite{Maldacena:1997re,Gubser:1998bc,Witten:1998qj}
offers plenty of walls on which to open this window.
With the addition of supersymmetry, superconformal field theories realize the largest symmetry algebra
for nontrivial interacting quantum field theories \cite{Haag:1974qh,Nahm:1977tg},
allowing for some, albeit still very rare, exact computations.
At the same time, many supersymmetric black hole solutions are known
in the supergravity limits of holographic duals across dimensions.
However, a successful microscopic accounting for the entropy had been missing on these walls
two decades after the success of \cite{Strominger:1996sh} with asymptotically flat extremal black holes.

These lectures will focus on the first and the most popular wall,
namely the duality between the 4-dimensional Yang-Mills theory with $\cN=4$ supersymmetries
and type IIB theory on AdS$_5 \times S^5$.
The same algebra is shared by the 4d conformal symmetry group $\SU{2,2}$
and the R-symmetry group $\SU{4}$ between $\cN=4$ supersymmetries in the former,
and by the $\SO{4,2} \times \SO{6}$ isometry in the latter.
They promote to a Lie superalgebra $\psu{2,2|4}$.

On the supergravity side, a 4-parameter family of supersymmetric black holes is known
\cite{Gutowski:2004ez,Gutowski:2004yv,Chong:2005da,Chong:2005hr,Kunduri:2006ek}.
According to the symmetry group structure,
both theories contain 6 conserved charges including the energy (or the scaling dimension),
two angular momenta $J_1$, $J_2$ and three electric (or R-)charges $Q_1$, $Q_2$, $Q_3$.
The supersymmetric black holes that preserve $\frac{1}{16}$ of the supersymmetries,
thus referred to as $\frac{1}{16}$-BPS,
are parametrized by the five charges subject to one constraint between them \cite{Kim:2006he},
\be\label{5dcc}
\left( Q_1Q_2Q_3 + \frac{N^2}{2}J_1J_2 \right)
- \left( Q_1+Q_2+Q_3 + \frac{N^2}{2}\right)
\left( Q_1Q_2 + Q_2Q_3 + Q_3Q_1 - \frac{N^2}{2}(J_1+J_2) \right) = 0~,
\ee
where $N$ is related to gravitational quantities $\ell_5$ the AdS$_5$ radius and
$G_5$ the 5d Newton constant via $\frac{1}{2}N^2 = \frac{\pi\ell^3_5}{4G_5}$,
already anticipating the holography.
Such black holes have the minimal possible energy
$E = J_1 + J_2 + Q_1 + Q_2 + Q_3$ (upon setting $\ell_5 = 1$ that we will take throughout)
given the rest of the charges, and they carry the entropy
\be\label{BHentropy}
S_{\rm BH} = 2 \pi \, \sqrt{Q_1Q_2 + Q_2Q_3 + Q_3Q_1 - \frac{N^2}{2} (J_1+J_2)}~,
\ee
computed from the horizon area.
All charges of the black holes scale as $N^2$ which make \eqref{5dcc} natural and homogeneous,
and they further imply that the entropy \eqref{BHentropy} also scales as $N^2$.
The grand goal is to understand this entropy as a count of the black hole's microscopic states.

This note\footnote{I have learned to use footnotes sparingly for papers,
but I believe lecture notes are a different story.}
consists of four sections, or four lectures, of different lengths and weights by design.
We will start in the first lecture with the superconformal algebras and their (unitary) representations.
The symmetry algebras and their representations are the essential tool for basically
anything that one does in a quantum theory; they are the kinematics of the theory.
Representations are the basic building blocks for the Hilbert space to say the least,
but much more than that.
They contain important information on which states/operators are supersymmetric,
how some are related to one another, and sometimes even how they would behave
under deformations of the theory.
The first lecture might not be strictly necessary to follow the rest of the lectures,
but it will help you understand the hidden dynamics, and much more importantly,
it is itself an important skill for a large part of research in high energy theory.

In the second lecture, we will derive the black hole entropy \eqref{BHentropy}
as a microscopic counting of states in the dual $\cN=4$ super-Yang-Mills (SYM) theory.
The central tool for the counting is the index \cite{Kinney:2005ej,Romelsberger:2005eg},
a magical partition function that receives contributions only from supersymmetric states
and that is independent of the coupling.
The coupling independence is what allows us to reliably compute the index in the perturbative
(weakly coupled) regime of the field theory, but still apply the result towards the
holographic duality with supergravity, which is valid at strong coupling.
We will carefully define the index and review how it can be used to
count the number of supersymmetric states.
Then we will go through the actual derivation of the entropy,
including the index computation in a Cardy-like limit and its Laplace transform.
We will also discuss the fundamental shortcoming of the index that it cannot resolve
along one direction in the charge space.
For this reason, the complete microscopic accounting of the black hole entropy still remains open,
in particular regarding the charge constraint \eqref{5dcc} obeyed by supersymmetric AdS black holes.

Motivated by the discussion,
we change gears a bit to answer a more specific question:
what are the supersymmetric states or local operators that account for the black hole?
In the third lecture, we consider a special family of (the most) supersymmetric operators,
namely the $\frac12$-BPS operators,
where this question can be answered completely and precisely.
We will meet giant gravitons on the way, learn how they are related to the spectrum
on the gauge theory side, relax them into less supersymmetric versions and quantize them.

The final lecture will be an introduction to the fortuity program, a recent research activity
aiming to find quantum microstates of black holes in the most direct way available.
We will first learn how to fully represent the supersymmetric Hilbert space in the weakly
interacting $\cN=4$ SYM, establishing $Q$-cohomologies as proxies for the BPS operators.
Behaviors of the cohomologies under varying rank of the gauge group
combined with lessons from the earlier lectures,
will motivate a classification between the cohomologies known as monotone vs. fortuitous,
as a way to distinguish between gravitons and black holes in the gauge theory language.
After this foundational discussion, we will hear about the up-to-date progress in $\cN=4$ SYM
on locating and constructing the fortuitous cohomologies,
mostly classical (the first interacting order of $\gYM$) but also some results on quantum corrections.
Along the way we will learn about systematic construction techniques with
an enigmatic physical interpretation as black hole hairs.

The last section about the fortuity program is also intended as a review on the subject for
a broader audience.
There will be some references to earlier sections for a more streamlined and themed exposition,
but it should regardless be readable on its own for most experts trying to understand
what is going on in this area.

\vspace{1cm}

\section{Representations of Superconformal Algebras}\label{sec:irrep}

In the first lecture, we will learn about the structure and classification of irreducible representations (irreps)
of superconformal algebras, aiming for the 4d $\cN=4$ superconformal algebra.
We will proceed in 3 steps, each of which uses the step before as building blocks.
First, we will review compact simple Lie algebras and their irreps,
i.e. $\su{N}$, $\so{N}$, $\spLie{N}$ and the five exceptional ones.
Second, we will build irreps of the conformal algebra, which is non-compact.
Finally, we will learn about irreps of the superconformal algebra,
which consist of a finite number of conformal algebra irreps.
The second step will also include a very short review of radial quantization and the state-operator correspondence,
because these concepts will be taken for granted in the lectures to follow.

A remark on the notation.
Usually, the capital letters e.g. $\SU{N}$ represent Lie groups and the \texttt{\textbackslash mathfrak} letters
e.g. $\su{N}$ represent corresponding algebras.
Lie algebra refers to the infinitesimal generators of a Lie group and their relations.
The algebra does not care about the global structure of the group, so the two are not completely identical.
For example, $\so{3}$ and $\su{2}$ are famously the same algebras but the corresponding groups are different.
It is quite conventional that physicists do not distinguish the two,
but I will (try to) consistently use the terminology ``algebra'' and the
uglier $\su{N}$, $\so{N}$ and $\spLie{N}$.

Contents of this section are all completely standard,
and there are excellent references for every part of this section.
Section \ref{sec:Lie} is especially the case, and it could be a course for an entire semester.
I will try to extract the minimum amount of working knowledge that physicists should know,
handwaving all the arguments. But there are reasons, often beautiful, behind them.
For more details and rigor, some of the key references are:
a textbook \cite{Fuchs:1997jv} and a Mathematica package \cite{Feger:2019tvk} for Lie algebras,
another standard textbook \cite{DiFrancesco:1997nk} for CFT in general,
excellent lecture notes \cite{Rychkov:2016iqz,Simmons-Duffin:2016gjk} for many parts of Section \ref{sec:CA},
\cite{Minwalla:1997ka} for the structure of irreps in Sections \ref{sec:CA} and \ref{sec:SCA}.
Above all, the single most important reference is \cite{Cordova:2016emh};
it is fair to say that this section is a summary of this paper.\footnote{
Still a better one than what an AI would produce. I think.}

\subsection{Simple Lie Algebra}\label{sec:Lie}

\subsubsection{Lie Algebra and Representations}

Recall the angular momentum theory from quantum mechanics.
It involves the $\su{2}$ algebra with 3 generators $L_0$, $L_1$ and $L_2$,
whose complex combinations $L_\pm = L_1 \pm i L_2$ satisfy
commutation relations\footnote{It is more conventional in quantum mechanics to write
$[L_0, L_\pm] = \pm L_\pm$ and $[L_+, L_-] = 2 L_0$ by redefining $L_0 \to 2L_0$,
so that weights, or spins, are half-integers for fermions.
Here we use a convention where the weights are odd for fermions, and integers whatsoever.
This is more consistent with the rest of Lie algebras we will shortly generalize to.}
\be
[L_0, L_\pm] = \pm 2 L_\pm~, \qquad [L_+, L_-] = L_0~,
\ee
%
The first equation is the key structure of ladder operators.
We can diagonalize $L_0$ so every quantum state, on which the operators act,
is an eigenstate of $L_0$. The eigenvalue is called the {\bf weight}.
There is no other generator in the algebra that can be simultaneously diagonalized.
Then, $L_\pm$ acting on the states raises/lowers the weight by 2.

The standard argument in quantum mechanics demands that the ladder terminate at both ends.
As a result, there must be a {\bf highest weight} state $| j \rangle$ such that $L_+ | j \rangle = 0$.
Then the lowering operator generates the series $| j-2 \rangle, \cdots, |-j \rangle$, the last of which is the
lowest weight state $L_- | -j \rangle = 0$. $j$ must be an integer.
These states form an {\bf irreducible representation} (irrep) of the algebra $\su{2}$;
each irrep is labeled by a non-negative integer $j$, which is the highest weight.
For us, irrep is a web of states that are connected via operators in the algebra.
Intuitively, if one state is in the Hilbert space, anything that can be obtained from it by a symmetry transformation
should also be in the Hilbert space, i.e. it must be a kinematically possible state.
Thus, quantum states are always included in the Hilbert space as an irrep of the symmetry algebra.
Irreps are basic building blocks of the Hilbert space, and that's why we care about them.\footnote{It is
a property of semi-simple Lie algebra, via Weyl's theorem on complete reducibility,
that any finite representation is cleanly split into irreps.
This is exactly the kind of things that I want to handwave.}

The reason I reviewed such trivial statements is that any other semi-simple Lie algebra works
more or less the same way. Semi-simple Lie algebras are direct sums\footnote{Direct sum ($\oplus$)
of algebras locally corresponds to direct product ($\times$) of their groups.} of simple Lie algebras,
so we will now generalize the $\su{2}$ representation theory to all \emph{compact}, \emph{simple} Lie algebras.
We will shortly see an example of non-compact algebra in the next subsection.
We will not be interested in what is not simple.
$\uu{N} = \su{N} \oplus \uu{1}$ is one example of non-simple algebra,
but this particular non-simplicity is easy to take care of,
and the distinction between $\uu{N}$ and $\su{N}$ will not be important in these lectures.

Given a (compact, simple) Lie algebra $\mathfrak{g}$, the first job is to find the analogue of $L_0$ in $\su{2}$,
which is the set of operators that we want to simultaneously diagonalize.
Thus, we need a maximally commuting subalgebra of $\mathfrak{g}$,
which is often related to the maximal torus ${\UU{1}}^r$ of the group where $r$,
called {\bf rank}, is the number of such operators.
Such an abelian subalgebra is called a {\bf Cartan subalgebra},
and the $r$ commuting operators are often simply called the Cartans.
In physics, Cartans are synonymous with quantum numbers.
With this, we can label every state in terms of its $r$ eigenvalues with respect to the Cartans, like a coordinate system.

The next step is to find ladder operators.
It turns out that all other operators in the algebra come in pairs of raising and lowering operators;
if one operator changes the $r$ eigenvalues by an $r$-vector $\vec{\alpha}$,
another operator will change them by $-\vec{\alpha}$.
They will sit opposite to each other in the $r$-dim space.
One needs to fix a convention to draw a hyperplane and define what are raising and what are lowering.
At any rate, the $r$-vectors $\vec{\alpha}$ of raising/lowering operators are called the positive/negative {\bf roots}.
In a simple Lie algebra, no two generators share the same root.
The number of raising operators is generally\footnote{With the only exception of $\su{2}$.}
larger than the rank $r$, in which case the positive roots are not all linearly independent.
There will be a subset of exactly $r$ positive roots, called {\bf simple roots}, such that all positive roots are
linear combinations of simple roots with non-negative integer coefficients.

Each positive root, its negative root, and one element of the Cartan subalgebra (called the coroot)
form an $\su{2}$ subalgebra of $\mathfrak{g}$.
These connect states along a ladder, finite at both ends, in one direction in the $r$-dim space.
There are ladders in $r$ linearly independent directions, so we have an $r$-dimensional web of states
that are connected via operators, i.e. the irrep.
Each irrep is labeled by the $r$ eigenvalues carried by the highest weight state, which is annihilated by
all raising operators. Then, lowering operators invite other states into the irrep.
According to the Peter-Weyl theorem, only a finite number of them are invited;
every unitary irrep of a compact group is finite.

This completes the basic principle in abstract words for irreps of any compact simple Lie algebra.
Apparently, all data one needs to start building the irreps is the $r$ set of $r$-vectors,
i.e. an $r \times r$ matrix, that correspond to the simple roots in the basis of chosen Cartan subalgebra.
Just like the number ``2'' was all that is needed for constructing any irreps of $\su{2}$.
Of course, these numbers depend a lot on the convention;
one can use any other basis for the Cartans or another convention for raising vs. lowering operators
to arrive at different sets of numbers that correspond to the same algebra.
Mathematicians (most profoundly Killing, Cartan, Dynkin) have brilliantly classified all inequivalent
simple Lie algebras, nailing down a natural convention.

\begin{table}
\begin{center}
\renewcommand{\arraystretch}{1.3}
\setlength{\tabcolsep}{10pt}
\begin{tabular}{@{}>{\centering\arraybackslash}m{3.2cm}
                   >{\centering\arraybackslash}m{7.2cm}@{}}
\toprule
\textbf{Algebra} & \textbf{Dynkin diagram} \\
\midrule
 
$A_r=\mathfrak{su}(r{+}1)$ 
&
\dpic{
  \coordinate (a1) at (0,0);   \coordinate (a2) at (1.0,0);
  \coordinate (a3) at (3.0,0); \coordinate (a4) at (4.0,0);
  \sbond{a1}{a2}\dgap{1.0}{3.0}{0}\sbond{a3}{a4}
  \dnode{a1}{1}\dnode{a2}{2}\dnode{a3}{r-1}\dnode{a4}{r}
} \\[6pt]
\midrule
 
$B_r=\mathfrak{so}(2r{+}1)$ 
&
\dpic{
  \coordinate (a1) at (0,0);   \coordinate (a2) at (1.0,0);
  \coordinate (a3) at (3.0,0); \coordinate (a4) at (4.0,0);
  \sbond{a1}{a2}\dgap{1.0}{3.0}{0}\dbond{a3}{a4}
  \dnode{a1}{1}\dnode{a2}{2}\dnode{a3}{r-1}\dnode{a4}{r}
} \\[6pt]
\midrule
 
$C_r=\mathfrak{sp}(2 r)$ 
&
\dpic{
  \coordinate (a1) at (0,0);   \coordinate (a2) at (1.0,0);
  \coordinate (a3) at (3.0,0); \coordinate (a4) at (4.0,0);
  \sbond{a1}{a2}\dgap{1.0}{3.0}{0}\dbond{a4}{a3}
  \dnode{a1}{1}\dnode{a2}{2}\dnode{a3}{r-1}\dnode{a4}{r}
} \\[6pt]
\midrule
 
$D_r=\mathfrak{so}(2r)$ 
&
\dpic{
  \coordinate (a1) at (0,0);   \coordinate (a2) at (1.0,0);
  \coordinate (a3) at (3.0,0); \coordinate (a4) at (3.75,0.6);
  \coordinate (a5) at (3.75,-0.6);
  \sbond{a1}{a2}\dgap{1.0}{3.0}{0}\sbond{a3}{a4}\sbond{a3}{a5}
  \dnode{a1}{1}\dnode{a2}{2}
  \node[dyn] at (a3) {}; \node[dlab,below=3pt,xshift=-7pt] at (a3) {$r-2$};
  \node[dyn] at (a4) {}; \node[dlab,right=3pt] at (a4) {$r-1$};
  \node[dyn] at (a5) {}; \node[dlab,right=3pt] at (a5) {$r$};
} \\[6pt]
\midrule
 
$E_6$
&
\dpic{
  \coordinate (a1) at (0,0);   \coordinate (a3) at (1.0,0);
  \coordinate (a4) at (2.0,0); \coordinate (a5) at (3.0,0);
  \coordinate (a6) at (4.0,0); \coordinate (a2) at (2.0,1.0);
  \sbond{a1}{a3}\sbond{a3}{a4}\sbond{a4}{a5}\sbond{a5}{a6}\sbond{a4}{a2}
  \dnode{a1}{1}\dnode{a3}{3}\dnode{a4}{4}\dnode{a5}{5}\dnode{a6}{6}
  \node[dyn] at (a2) {}; \node[dlab,right=3pt] at (a2) {$2$};
} \\[6pt]
\midrule
 
$E_7$
&
\dpic{
  \coordinate (a1) at (0,0);   \coordinate (a3) at (1.0,0);
  \coordinate (a4) at (2.0,0); \coordinate (a5) at (3.0,0);
  \coordinate (a6) at (4.0,0); \coordinate (a7) at (5.0,0);
  \coordinate (a2) at (2.0,1.0);
  \sbond{a1}{a3}\sbond{a3}{a4}\sbond{a4}{a5}\sbond{a5}{a6}
  \sbond{a6}{a7}\sbond{a4}{a2}
  \dnode{a1}{1}\dnode{a3}{3}\dnode{a4}{4}\dnode{a5}{5}
  \dnode{a6}{6}\dnode{a7}{7}
  \node[dyn] at (a2) {}; \node[dlab,right=3pt] at (a2) {$2$};
} \\[6pt]
\midrule
 
$E_8$
&
\dpic{
  \coordinate (a1) at (0,0);   \coordinate (a3) at (1.0,0);
  \coordinate (a4) at (2.0,0); \coordinate (a5) at (3.0,0);
  \coordinate (a6) at (4.0,0); \coordinate (a7) at (5.0,0);
  \coordinate (a8) at (6.0,0); \coordinate (a2) at (2.0,1.0);
  \sbond{a1}{a3}\sbond{a3}{a4}\sbond{a4}{a5}\sbond{a5}{a6}
  \sbond{a6}{a7}\sbond{a7}{a8}\sbond{a4}{a2}
  \dnode{a1}{1}\dnode{a3}{3}\dnode{a4}{4}\dnode{a5}{5}
  \dnode{a6}{6}\dnode{a7}{7}\dnode{a8}{8}
  \node[dyn] at (a2) {}; \node[dlab,right=3pt] at (a2) {$2$};
} \\[6pt]
\midrule
 
$F_4$
&
\dpic{
  \coordinate (a1) at (0,0);   \coordinate (a2) at (1.0,0);
  \coordinate (a3) at (2.0,0); \coordinate (a4) at (3.0,0);
  \sbond{a1}{a2}\dbond{a2}{a3}\sbond{a3}{a4}
  \dnode{a1}{1}\dnode{a2}{2}\dnode{a3}{3}\dnode{a4}{4}
} \\[6pt]
\midrule
 
$G_2$
&
\dpic{
  \coordinate (a1) at (0,0); \coordinate (a2) at (1.3,0);
  \tbond{a2}{a1}
  \dnode{a1}{1}\dnode{a2}{2}
} \\[6pt]
\bottomrule
\end{tabular}
\caption{\label{tab:Dynkin} Dynkin's classification of simple Lie algebras and Dynkin diagrams.}
\end{center}
\end{table}

Every (complex) simple Lie algebra is isomorphic to one of the cases in Table \ref{tab:Dynkin}.
There are four infinite series $A_r$, $B_r$, $C_r$, $D_r$ for each rank $r$,
and five exceptional cases $E_6$, $E_7$, $E_8$, $F_4$ and $G_2$.
Number of nodes in the diagram equals the rank.
A {\bf Dynkin diagram} is translated into a {\bf Cartan matrix}, an $r \times r$ matrix whose rows represent simple roots,
according to the following rules.
\begin{itemize}
\item All diagonal entries are 2.

\item If the $i$'th and $j$'th nodes are connected by a simple line, put $-1$ for the $(i,j)$ and $(j,i)$ entries.

\item For a double (triple) line connecting $i \to j$, put $-2$ ($-3$) for the $(i,j)$ entry and $-1$ for $(j,i)$.\footnote{
An arrow merges the lines. If a double (or triple) line is directed $i \to j$, it looks like a double line from node $i$
but like a single line from node $j$. So $i$'th row contains $-2$ (or $-3$) but the $j$'th row has $-1$,
as if it were a simple line.}

\item All other entries are zero.
\end{itemize}
For examples, the Cartan matrices for the $A$-series ($\su{r+1}$) and the $B$-series ($\so{2r+1}$) are
\be
A_r \to
\begin{bmatrix}
  2 & -1 & & & & \\
 -1 & 2 & -1 & & & \\
    & -1 & \ddots & & & \\
    &  & & \ddots & -1 & \\
    &  & &  -1 & 2 & -1 \\
   & & & & -1 & 2
\end{bmatrix}~, \qquad
B_r \to
\begin{bmatrix}
  2 & -1 & & & & \\
 -1 & 2 & -1 & & & \\
    & -1 & \ddots & & & \\
    &  & & \ddots & -1 & \\
    &  & &  -1 & 2 & -2 \\
   & & & & -1 & 2
\end{bmatrix}~.
\ee
The weights written in this convention,\footnote{It is not merely one of the conventions,
but there is a whole theory behind it. Consult \cite{Fuchs:1997jv} for more.}
are called the {\bf Dynkin labels}.

The 2's in the diagonals make irrep building as similar as possible to the familiar $\su{2}$ case.
The Dynkin labels for the highest weight of a finite irrep, for any of the simple Lie algebras,
must be non-negative integers and can be any non-negative integers.
Thus an irrep is labeled by a set of $r$ non-negative integers $[w_1, \cdots , w_r]$.
Then an irrep is built by thinking about $\su{2}$ subalgebras at every moment.
Starting from the highest weight $[w_1, \cdots , w_r]$,
we can apply the $i$'th lowering operator (corresponding to the $i$'th row of Cartan matrix)
exactly $w_i$ times, until the $i$'th weight $w_i$ reaches $-w_i$.
For any of the intermediate weights $[w'_1, \cdots , w'_r]$, if its $j$'th label is positive,
the $j$'th lowering operator can be applied exactly $w'_j$ times from there.
Note that an $i$'th lowering operator lowers the $i$'th Dynkin label, but increases some of the others.
Therefore, an intermediate weight obtained by lowering in one direction,
can have a larger Dynkin label in another direction that opens up a longer ladder.
Still, this process eventually terminates when we run out of weights with any positive label,
from which a new $\su{2}$ subrepresentation can start.
See example below for the 6-dimensional representation $[2 \, 0]$ of $\su{3}$:
vertical and horizontal arrows indicate the two lowering operators $\alpha_{1,2}$,
and the weights of the $\su{2}$ subrepresentations are color-coded.
\begin{center}
\definecolor{strA}{RGB}{0,114,178}    
\definecolor{strB}{RGB}{0,158,115}    
\definecolor{strC}{RGB}{230,159,0}    
\definecolor{strD}{RGB}{204,121,167}  
\begin{tikzpicture}[baseline=(current bounding box.center), x=2.6cm, y=1.3cm,
  lab/.style   = {inner sep=1.5pt, text width=4.8mm, align=center, minimum height=4.6mm},
  hl/.style    = {lab, fill=#1!35},
  plain/.style = {lab},
  br/.style    = {inner sep=0pt},
  low/.style   = {-{Stealth[length=2mm]}, thick, #1, shorten <=1.5pt, shorten >=1.5pt}]
\def\wt#1#2#3#4#5#6{%
  \node[#5] (#1-1) at ($(#2)+(-0.127,0)$) {$#3$};
  \node[#6] (#1-2) at ($(#2)+( 0.127,0)$) {$#4$};
  \node[br, anchor=east] (#1-l) at (#1-1.west) {$[$};
  \node[br, anchor=west] (#1-r) at (#1-2.east) {$]$};}
\wt{A}{0, 0}{2}{0}{hl=strA}{plain}
\wt{B}{0,-1}{0}{1}{hl=strA}{hl=strC}
\wt{C}{0,-2}{-2}{2}{hl=strA}{hl=strD}
\wt{D}{1,-1}{1}{-1}{hl=strB}{hl=strC}
\wt{E}{1,-2}{-1}{0}{hl=strB}{hl=strD}
\wt{F}{2,-2}{0}{-2}{plain}{hl=strD}
\draw[low=strA] (A-1) -- node[left, font=\footnotesize, black] {$\alpha_1$} (B-1);
\draw[low=strA] (B-1) -- (C-1);
\draw[low=strB] (D-1) -- (E-1);
\draw[low=strC] (B-r) -- node[above, font=\footnotesize, black] {$\alpha_2$} (D-l);
\draw[low=strD] (C-r) -- (E-l);
\draw[low=strD] (E-r) -- (F-l);
\end{tikzpicture}
\end{center}

This process produces all weights in an irrep, but some weights can appear with non-trivial multiplicities.
One knows when this happens, when the number of weights obtained during the process
does not match the dimension of the irrep.
There are formulas, by Weyl, to compute dimensions of irreps directly,
and the dimension of an irrep is considered
the key property of the irrep, so much that it is more common to denote an irrep by a boldfaced dimension.
${\bf 4}$ for the fundamental $[1 \, 0 \, 0]$ of $\su{4}$, for example.\footnote{The dimension label
is not unique, because there are sometimes different irreps with same dimensions.
In that case, primes are used to distinguish them. See Appendix A of \cite{Feger:2019tvk} for a dictionary,
or Appendix A of \cite{Yamatsu:2015npn} for a more overwhelming one.} 
The multiplicity of a given weight does not necessarily equal the number of times
it repeatedly appeared during the process.
Instead, the multiplicity of a weight in an irrep can be computed using the Freudenthal multiplicity formula,
but that's when you should stop building the irrep by hand and turn to \cite{Feger:2019tvk}.

The Dynkin diagrams make some features of low-rank Lie algebras clear.
\begin{itemize}
\item $A_1$, $B_1$ and $C_1$ algebras all correspond to a diagram with just a single node.
This is the reason behind the coincidence $\su{2} = \so{3} = \spLie{2}$.\footnote{The rank-$r$ symplectic algebra
is denoted as $\spLie{2r}$ or $\spLie{r}$ depending on convention. I chose the former.}

\item Compare $B_2 = \so{5}$ and $C_2 = \spLie{4}$.
Two diagrams are identical, up to swapping the two nodes. Note that the order of nodes is purely conventional.
So the two algebras are equivalent, and a representation $[w_1 \, w_2]$ of $\so{5}$ is identical
to the representation $[w_2 \, w_1]$ of $\spLie{4}$.

\item Consider $D_2 = \so{4}$. The essence of the $D$-series is the fork structure on the right,
so the diagram for $D_2$ is the two nodes on the right, without a third node to fork from.
It is a diagram with two disconnected nodes, therefore $\so{4} = \su{2} \oplus \su{2}$.

\item Consider $D_3 = \so{6}$. The diagram is just three nodes simply laced, thus $\so{6} = \su{4}$,
provided that the nodes 1 and 2 are swapped.

\item $D_4 = \so{8}$ consists of a center node with three legs.
The symmetry between these three legs is the $S_3$ outer automorphism of $\so{8}$, namely its triality,
leading (among others) to three inequivalent 8-dimensional irreps ${\bf 8}_v$, ${\bf 8}_s$ and ${\bf 8}_c$.
\end{itemize}

\subsubsection{Racah-Speiser Algorithm for Multiplying Irreps}

We have learned how to classify simple Lie algebras and construct their irreps.
As a last objective of this subsection, we discuss how to multiply two irreps of a given algebra
and decompose in irreps, known as the Racah-Speiser algorithm.
Similarly to building the irreps, one should use computers for complicated examples.
However, it very often happens while doing physics, that we need to multiply simple representations,
or take a simple tensor product. It is useful to be familiar with how to do it,
just like you should be able to add and multiply even though you can use a calculator.

Suppose we want to multiply two irreps, with Dynkin labels $\lambda_1$ and $\lambda_2$.
Take one, preferably a smaller one although the result does not depend on the choice,
and obtain its full weight system correctly counting the multiplicities.
That is, make a list of Dynkin labels for all of its weights.
We will take $\lambda_2$, and let the set of all its weights be $\{ \mu_1, \cdots, \mu_d \}$
where $d$ is the dimension of the irrep $\lambda_2$.
Simply add each $\mu$ to the highest weight $\lambda_1$ to obtain a preliminary list
$\{ \lambda_1 + \mu_1, \cdots, \lambda_1 + \mu_d \}$.

If every element $\lambda_1 + \mu_i$ (which is a set of $r$ numbers) is a valid Dynkin label for an irrep,
i.e. when all labels are non-negative,
the product simply decomposes as
\be\label{RSexpansion}
\lambda_1 \otimes \lambda_2 = \bigoplus_{i} (\lambda_1 + \mu_i)~.
\ee
However, it may happen that some of the summed weight contains a negative number.
In that case, we perform Weyl reflections to such weights to turn them into valid,
non-negative Dynkin labels\footnote{In mathematical terms,
this is known as bringing them into the dominant Weyl chamber.}
and include them in the sum.
Let $\lambda_1 + \mu_i = [w_1 \, \cdots \, w_r]$ be one of such weights.
If $w_j$ is negative, we perform a reflection in the $j$'th direction:\footnote{The $+1$
after $w_j$ is a hidden indication of the Weyl vector.}
\be\label{Weylreflect}
[w_1 \, \cdots \, w_r] ~\to~ [w_1 \, \cdots \, w_r] - (w_j+1) \cdot (\text{$j$'th row of Cartan matrix}).
\ee
The result of this reflection should be morally taken with a negative sign.
That is, if the weight $\lambda_1 + \mu_i = [w_1 \, \cdots \, w_r]$ finally becomes a
valid, non-negative Dynkin label after an odd number of reflections,
the output of the reflections enter the sum in the right hand side of \eqref{RSexpansion} with a negative sign,
canceling an identical irrep already in the sum. (It is guaranteed that there is something to cancel.)
Note that whenever any of $w_j$ is $-1$, the reflection in the $j$'th direction does not change the weight.
Then, this weight is mapped to itself upon reflection, which means it is negative of itself, thus zero.
So one can simply drop an irrep from the right hand side of \eqref{RSexpansion} when it contains a Dynkin label $-1$.
Otherwise, it is always possible to bring it to a non-negative Dynkin label by a series of reflections.

Let's work out an example.
Consider $[0 \, 1] \otimes [2 \, 0]$ of $\su{3}$, i.e. $\bar{\bf 3} \otimes {\bf 6}$.
We have worked out the entire weight system of $[2 \, 0]$ two pages ago.
We can add the highest weight of the first irrep, namely $[0 \, 1]$, to all six weights.\footnote{I'm
going against my own advice to choose the smaller irrep for expanding the weights.
This is just to demonstrate the Weyl reflection.
If you take the weight system of $[0 \, 1]$ and add $[2 \, 0]$,
it is indeed simpler and gives the same result.}
That gives the following six weights:
\be
[2 \, 1], \quad [0 \, 2], \quad [-2 \, 3], \quad [1 \, 0], \quad [-1 \, 1], \quad [0 \, -1]~.
\ee
The last two weights contain $-1$, so we simply drop them.
One weight contains $-2$, so we need to perform the Weyl reflection on it.
Following \eqref{Weylreflect}, we should add (because $-(-2+1) = +1$) the first row of
the Cartan matrix, which is $[2 \, -1]$.
That brings it to $[-2 \, 3] \to [0 \, 2]$, now counted negatively.
Fortunately, there is already a $[0 \, 2]$ in the list, so they cancel and
we are left with
\be
[0 \, 1] \otimes [2 \, 0] = [2 \, 1] \oplus [1 \, 0]~.
\ee
The representation on the right hand side is, in dimensional notation, a ${\bf 15} \oplus {\bf 3}$.
Of course, $3 \times 6 = 15 + 3$ is a useful consistency check.

\subsection{Conformal Algebra}\label{sec:CA}

\subsubsection{CFT Basics}

The conformal group is a group of transformations that preserves angles, but not necessarily lengths.
For a $d$-dimensional Euclidean space $\mathbb{R}^d$, there are translations and rotations,
\be
p_\mu = \dd_\mu~, \qquad
m_{\mu \nu} = x_\nu \dd_\mu - x_\mu \dd_\nu~,
\ee
but also dilatation and special conformal transformations
\be
d = x^\mu \dd_\mu~, \qquad
k_\mu = 2x_\mu (x \cdot \dd) - x^2 \dd_\mu~.
\ee
The corresponding operators appropriately defined, will satisfy commutation relations
(only displaying non-vanishing ones)
\begin{align}\label{conformalcommutator}
[M_{\mu\nu},P_\rho] &= \de_{\nu\rho}P_\mu - \de_{\mu\rho}P_\nu~, &
[D,P_\mu] &= P_\mu~, \nn \\
[M_{\mu\nu},K_\rho] &= \de_{\nu\rho}K_\mu - \de_{\mu\rho}K_\nu~, &
[D,K_\mu] &= -K_\mu~, \\
[M_{\mu\nu},M_{\rho\s}] &= \de_{\nu\rho}M_{\mu\s}-\de_{\mu\rho}M_{\nu\s}+\de_{\nu\s}M_{\rho\mu}-\de_{\mu\s}M_{\rho\nu}~, ~~&
[K_\mu,P_\nu] &= 2\de_{\mu\nu}D-2M_{\mu\nu}~, \nn
\end{align}
which completes $\so{d+1,1}$, a non-compact version of $\so{d+2}$.
Had we started from the Minkowski space $\mathbb{R}^{d-1,1}$, we would have had $\so{d,2}$.
The Minkowski $\so{d,2}$ differs from the Euclidean $\so{d+1,1}$ only by factors of $i$. 
The two signatures have their own advantages; hermiticity is more clear with Minkowski,
radial quantization is more clear with Euclidean.
We are taking the Euclidean signature for now but will use Minkowski at some point,
trying not to think about it too much.

We can understand the structure of the conformal algebra as follows.
The Lorentz group generators $M_{\mu\nu}$, which realize the $\so{d}$ rotation in $\mathbb{R}^d$,
form a subalgebra since $[M_{\mu\nu},M_{\rho\s}]$ only depends on $M$.
Similarly, the dilatation generator $D$ realizes the $\so{1,1}$ subalgebra.
$P_\mu$ and $K_\mu$ bridge between the two blocks.
\be
\left[\begin{array}{c|cc}
  \\[4pt]
  M_{\mu\nu} & \frac{P_\mu+K_\mu}{2} & \frac{P_\mu - K_\mu}{2} \\[4pt]
  \\[4pt]\hline
  \rule{0pt}{3ex}
  \quad -\frac{P_\mu + K_\mu}{2} \quad & 0 & D \\[2pt]
  \quad -\frac{P_\mu - K_\mu}{2} \quad & -D & 0
\end{array}\right]
\ee
According to \eqref{conformalcommutator}, $P_\mu$ and $K_\mu$ act as raising and lowering
operators, respectively, with respect to the abelian $\so{1,1}$ algebra of $D$ alone.
It is already suggestive how to build a representation of the conformal algebra;
we can simultaneously diagonalize $M_{\mu\nu}$ and $D$,
and $P_\mu$ and $K_\mu$ will generate a ladder climbing up and down the $D$.
At each step in the ladder will be an entire representation of $\so{d}$ that we have studied
in the previous subsection, that we are now squeezing and packaging into a box.
One notable new feature is that, because of the non-compactness of $\so{1,1}$,
the ladder will be (semi-)infinite in the $D$-direction.
There will be infinite-dimensional representations in the conformal algebra.

However, before we discuss the representations, let me make a quick digression into the CFT
to mention radial quantization and the state-operator correspondence.
I recommend \cite{Rychkov:2016iqz} for more details in this subject.

In a quantum theory, we normally choose the time direction and define a Hilbert space
at each time slice. Hilbert spaces at different times are related by time evolution,
so it does not matter too much which one we use.
However, in Euclidean CFT, a constant time slice is simply a very asymmetric thing to have.
The time being one of the $d$ dimensions, it will break the $\SO{d}$ symmetry,
whose representation we wanted to package into a box.
A much more natural choice is concentric spheres $S^{d-1}$ around the origin,
that preserve the $\SO{d}$ symmetry.

Another way to view the radial quantization is to Weyl transform $\bR^d$ into a cylinder.
For a conformally invariant theory, we can perform a Weyl rescaling $g \to \Omega(x)^2 g$,
i.e. a rescaling of the metric but by a position-dependent factor,
to convert $\bR^d$ into $\bR \times S^{d-1}$.
Specifically, by writing $\bR^d$ in spherical coordinates and defining $r = e^\tau$,
\bea
ds_{\bR^d}^2 &=& dr^2 + r^2 ds_{S^{d-1}}^2\nn\\
&=& r^2 \left( \frac{dr^2}{r^2} + ds_{S^{d-1}}^2 \right) \nn\\
&=& e^{2\tau}(d\tau^2 + ds_{S^{d-1}}^2) = e^{2\tau} ds_{\bR \times S^{d-1}}^2.
\eea
So upon a careful transformation that preserves the conformal invariance,
the propagation in the radial direction from an $S^{d-1}$ to a larger $S^{d-1}$ has become
a translation along the cylinder, which is the new concept of ``time evolution''.
What was dilatation, $r \to \lambda r$ rescaling the distance from the origin,
is now the time translation $\tau \to \tau + \log \lambda$.
This way, the dilatation operator $D$ serves as a Hamiltonian in radial quantization.

Now, what does a Hilbert space consist of?
There is a vacuum $|0\rangle$ to start with, which is conformally invariant,
i.e. annihilated by all generators of the conformal algebra.
A state is obtained by inserting a local operator at some point, say $\cO(x)$.
But of course, this is related to the corresponding operator at the origin via
$\cO(x) = e^{x \cdot P} \cO(0) e^{-x \cdot P}$, so
\be
\cO(x) |0\rangle = e^{x \cdot P} \cO(0) e^{-x \cdot P} |0\rangle
= \sum_{n=0}^\infty \frac{1}{n!} (x \cdot P)^n \cO(0) |0\rangle~.
\ee
Thus, it suffices to construct the Hilbert space by acting local operators at the origin on the vacuum $|0\rangle$.
This is a cheap and insufficient way to claim the {\bf state-operator correspondence}:
the Hilbert space in the radial quantization of a CFT, is in one-to-one correspondence with
local operators at the origin.
Based on this principle, we will often use `states' and `local operators' interchangeably throughout these lectures.

\subsubsection{Unitary Conformal Multiplets}

We can now talk about irreps of the conformal algebra.
In this context and for superconformal algebra,
the physicists' terminology {\bf multiplets} is often used instead of irreps,
one advantage being that multiplets sound like they can more innocently be infinite dimensional than irreps.
The basic idea is as described as above.
We treat irreps of the Lorentz group $\so{d}$ as if they behave as a single piece,
although they consist of a finite number of states or weights.
We also diagonalize what is now ``energy'', which is $D$, and referred to as the {\bf scaling dimension}.
So every state is its eigenstate.
Then, $P_\mu$ and $K_\mu$ act as raising/lowering operators of $D$,
and as a vector representation of the $\so{d}$.
That is $[2]$ for $\so{3}$, $[1;1]$ for $\so{4}$, $[1 \, 0]$ for $\so{5}$ and $[1 \, 0 \, 0]$ for $\so{6}$.

\begin{figure}
\begin{center}
\begin{tikzpicture}[x=1cm,y=1cm,scale=0.9,transform shape]
  \node[blk,minimum width=1.5cm] (CP) at (-0.3,0) {CP};
  \node[blk] (D1) at (-2.6,1.9) {CD};
  \node[blk] (D2) at (-0.4,1.9) {CD};
  \node      (EL) at ( 0.80,1.9) {$\cdots$};
  \node[blk] (D3) at ( 2.0,1.9) {CD};
  \draw[ar] (CP) -- (D1);
  \draw[ar] (CP) -- (D2);
  \draw[ar] (CP) -- node[lbl,anchor=west,xshift=6pt,pos=0.5]{$P_\mu$} (D3);
  \fan{D1}\fan{D2}\fan{D3}
  \tvdots{-0.34}{3.25}
\end{tikzpicture}
\end{center}
\caption{\label{fig:c-mplet} Structure of a generic (long) conformal multiplet.}
\end{figure}
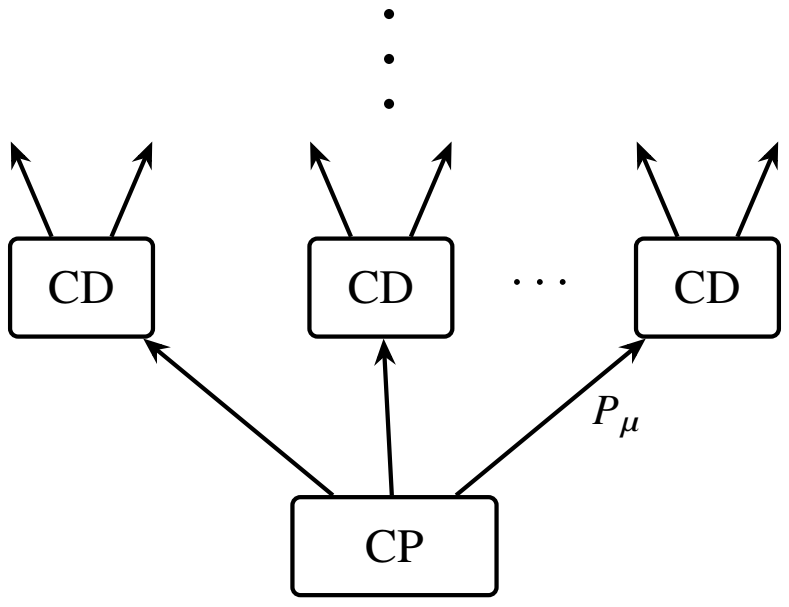

We define a {\bf conformal primary} $|\lambda \rangle_\D$ as an eigenstate of $D$ with eigenvalue $\Delta$,
irrep $\lambda$ under the Lorentz algebra $\so{d}$, that is annihilated by all $K_\mu$:
\be
\text{a conformal primary:} \quad
D |\lambda \rangle_\D = \D |\lambda \rangle_\D~, \quad
K_\mu |\lambda \rangle_\D = 0~.
\ee
Thinking of $\D$ as another version of weights, this is the \emph{lowest} weight state,\footnote{We
could flip everything in Lie algebra and start from the lowest weight there as well,
but no one does that.}
because we can act $P_\mu$ to produce {\bf conformal descendants} with higher $\Delta$, one by one.
Unlike for the compact Lie algebra, $P_\mu$ can be multiplied an arbitrary number of times,
so a conformal multiplet contains an infinite number of states with unbounded $\D$.
The structure of a typical conformal multiplet is as in Figure \ref{fig:c-mplet} and Table \ref{tab:c-mplet}.
Note that in level 2 and higher, momentum generators are symmetrized since they commute
($[P_\mu, P_\nu] = 0$), so one may as well write $P_{(\mu}P_{\nu)}\ket{\lambda}_\Delta$
which does not change anything.

\begin{table}
\begin{center}
\begin{tabular}{@{}l c ccc@{}}
\toprule
 & conformal primary & \multicolumn{3}{c@{}}{conformal descendants} \\
\midrule
 & $\ket{\lambda}_\Delta$ & $P_\mu\ket{\lambda}_\Delta$
 & $P_{\mu}P_{\nu}\ket{\lambda}_\Delta$ & $\cdots$ \\[5pt]
Lorentz rep    & $\lambda$ & $V\otimes\lambda$
               & $\operatorname{Sym}^2 V\otimes\lambda$ & $\cdots$ \\
$D$-eigenvalue & $\Delta$  & $\Delta+1$ & $\Delta+2$ & $\cdots$ \\
\bottomrule
\end{tabular}
\caption{\label{tab:c-mplet} Structure of a generic (long) conformal multiplet.}
\end{center}
\end{table}

This is not the end of the story.
{\bf Unitarity} puts additional constraints on $\Delta$ and $\lambda$ that a conformal primary may take.
Furthermore, in non-generic cases where a constraint is saturated, the structure of a conformal multiplet can change.

Unitarity is a statement in theories with Lorentzian signature.
In Wick rotated theories, unitarity is translated into {\bf reflection positivity}.
In short, because of the relation $t_L = -i t_E$ the Hermitian conjugation flips the sign of Euclidean time.
In a radially quantized Euclidean CFT, the conjugation operates on the conformal charges as\footnote{The
last relation can be intuitively understood from conjugation being time reversal in Euclidean time,
thus the inversion $I$ in radial quantization, but $K_\mu$ is just an inversed $P_\mu$, i.e. $K_\mu = I P_\mu I$.}
\be\label{confconjugation}
M^\dagger_{\mu\nu} = - M_{\mu\nu}~, \qquad
D^\dagger = D~, \qquad
P^\dagger_\mu = K_\mu~.
\ee
Conjugation allows us to define an inner product, thus norm, in the Hilbert space.
Then, unitarity requires that states in the Hilbert space have {\bf non-negative norms}.
We proceed directly to the multiplets with this principle, while referring to Section 7 of \cite{Simmons-Duffin:2016gjk}
for the potentially confusing arguments.

To see what kind of constraints can arise, let's assume that we have a primary $|\lambda \rangle_\D$ with positive norm.
If this state is in the Hilbert space, the Hilbert space must also contain the descendant $P_1 |\lambda \rangle_\D$
where we chose any particular component of $P_\mu$.
But its norm, which must be non-negative, is
\be
\norm{P_1 |\lambda \rangle_\D}
= \langle \lambda | K_1 P_1 | \lambda \rangle
= \langle \lambda | [K_1, P_1] | \lambda \rangle
= \langle \lambda | 2D | \lambda \rangle
= 2 \D \cdot  \langle \lambda | \lambda \rangle~.
\ee
For the second equality we used the fact that $K_1$ annihilates $|\lambda \rangle_\D$,
for the third we used \eqref{conformalcommutator} and that $M_{11} = 0$ since $M_{\mu\nu}$ is antisymmetric.
This proves that a primary must have a non-negative $\Delta$.

The boundary case $\Delta = 0$ is interesting and extremely important.
In this case, $P_1 |\lambda \rangle_\D$ has zero norm, or {\bf null},
in other words $P_1$ annihilates $|\lambda \rangle_\D$.
This does not cause any trouble with unitarity, but an important consequence is that
the `generic' structure of conformal multiplets as in Table \ref{tab:c-mplet} is modified.
Fewer (in fact, none in this case) raising operators $P_\mu$ may act on the primary,
and the multiplet becomes thinner.
The thinner, non-generic multiplets are often called {\bf short} as opposed to the {\bf long} multiplets,
although these adjectives are more suited to superconformal multiplets we shall shortly meet.

Let's take a more systematic approach.
More generally, one should consider the entire set $P_\mu |\lambda \rangle_\D$,
as well as the second level descendants $P_\mu P_\nu |\lambda \rangle_\D$.
One can show that higher level descendants ($\geq 3$ factors of $P_\mu$) do not impose
any further constraints \cite{Mack:1975je}.
We present the result only for $d=4$; other dimensions are all worked out
\cite{Mack:1975je,Minwalla:1997ka,Dolan:2005wy} and all work in more or less the same way.

For $d=4$, the (Euclidean) Lorentz algebra is $\so{4} = \su{2} \oplus \su{2}$ so we can spell out $\lambda$
in terms of two numbers $j$ and $\jbar$ of respective $\su{2}$.\footnote{In the
Lorentzian signature $\so{3,1}$, the two $\su{2}$'s are conjugate to each other, thus the bar notation.}
Don't forget that they are integers; they are $2 \times $(spin) in physicists' mind.
The raising operator $P_\mu$ is a vector in $\so{4}$, that is $[1;1]$ in Dynkin label,\footnote{Semicolon
is used to emphasize that the numbers refer to separate simple Lie algebras in the direct sum $\su{2} \oplus \su{2}$.
We don't use the semicolon between $r$ Dynkin labels for a rank-$r$ simple Lie algebra.}
consisting of four weights $[\pm 1 ; \pm 1]$.
So given a primary $[j; \bar{j}]_\D$,\footnote{I'm silently (well, not any more) dropping the ket sign for states.}
the first-level descendant is
\be
[j+1 ; \jbar+1 ]_{\D+1} \oplus
[j+1 ; \jbar-1 ]_{\D+1} \oplus
[j-1 ; \jbar+1 ]_{\D+1} \oplus
[j-1 ; \jbar-1 ]_{\D+1}~.
\ee
Recall that whenever $j-1 = -1$ or $\jbar-1 = -1$, we simply drop that one from the sum.
\begin{enumerate}
\item Norm of $[j - 1 ; \jbar - 1 ]_{\D+1}$ imposes $\D \geq \frac{j + \jbar}{2} + 2$.
When the inequality is saturated, $[j-1 ; \jbar-1 ]_{\D+1}$ is null.
Of course, this happens only when $j \geq 1$ and $\jbar \geq 1$.

\item Norm of $[j - 1 ; \jbar + 1]_{\D+1}$ imposes a weaker bound $\D \geq \frac{j - \jbar}{2} + 1$.
But when $\jbar = 0$, the stronger bound above is not there, so this is what really bounds $\D$.
When $\jbar = 0$ and the inequality is saturated, $[j-1 ; 1]_{\D+1}$ is null.

\item Similarly, norm of $[j + 1 ; \jbar - 1]_{\D+1}$ imposes $\D \geq \frac{\jbar - j}{2} + 1$.
When $j = 0$ this bound is in play. Saturated inequality means $[1 ; \jbar - 1]_{\D+1}$ is null.

\item When both $j = \jbar = 0$, $[j+1 ; \jbar+1 ]_{\D+1}$ is the only first-level descendant,
which imposes $\D \geq 0$.
But a stronger bound comes from the second-level descendant $P^\mu P_\mu [0;0]_\D = [0;0]_{\D+2}$,
which imposes $\D \geq 1$.\footnote{This is a $d=4$ case of $\D \geq \frac{d-2}{2}$,
familiar from the mass dimensions of free scalars.}

\item There is an exception when $j = \jbar = 0$.
Despite the bound $\D \geq 1$ imposed by $[0;0]_{\D+2}$, $\D = 0$ is exceptionally allowed.
It is because when $\D = 0$, its only first-level descendant $[j+1 ; \jbar+1 ]_{\D+1}$ is already null,
so there is no second-level descendant to go wrong.
\end{enumerate}
The five rules correspond to the five rows in Table 26 of \cite{Cordova:2016emh},
which we reproduce in Table \ref{tab:4Dcurrents} below.

\renewcommand{\arraystretch}{1.4}
\renewcommand\tabcolsep{7pt}
\begin{table}[H]
  \centering
  \begin{tabular}{ | l | l |l |c| }
\hline
\multicolumn{1}{|c|}{\bf Primary} &  \multicolumn{1}{c |}{\bf Unitarity Bound} & \multicolumn{1}{c|}{\bf Null State } & \multicolumn{1}{c|}{\bf Comments}\\
\hline
\hline
$ [j ; \overline{j}]_{\Delta}~,~j ,\overline{j} \geq 1 $ & $\Delta \geq \frac12 \left(j+\overline{j}\right)  + 2 $ & $[j-1;\overline{j}-1]_{\Delta+1}$ & -\\
\hline
\hline
$ [j; 0]_{\Delta}~,~j\geq 1 $ & $\Delta \geq \frac12 j+ 1$ & $[j-1;1]_{\Delta+1}$ & free field\\
\hline
$ [0; \overline{j}]_{\Delta}~,~\overline{j}\geq 1 $ & $\Delta \geq  \frac12 \overline{j} + 1$ & $[1;\overline{j}-1]_{\Delta+1}$ & free field \\
\hline
$ [0; 0]_{\Delta}~~ $ & $\Delta \geq 1$ & $[0;0]_{\Delta+2}$ & free field \\
\hline
\hline 
$ [0;0]_{\Delta}~~ $ & $\Delta = 0 $ & $[1;1]_{\Delta+1}$ & unit operator\\
\hline
\end{tabular}
  \caption{Unitary representations of the conformal algebra in~$d=4$. Brought from Table 26 of \cite{Cordova:2016emh}.}
   \label{tab:4Dcurrents}
\end{table}

One important message is that quantum numbers, or Cartans,
of the primary $|\lambda \rangle_\D$ unambiguously determine the complete contents of the multiplet.
Just like the $r$($=$rank) set of non-negative Dynkin labels for the highest weight
unambiguously determined the entire irrep of a simple Lie algebra.

\begin{figure}
\begin{center}
\begin{tikzpicture}[x=1cm,y=1cm,scale=0.9,transform shape]
  \node[blk,minimum width=1.5cm] (CP) at (-0.3,0) {CP};
  \node[nblk] (D1) at (-2.6,1.9) {CD};
  \node[blk]  (D2) at (-0.4,1.9) {CD};
  \node       (EL) at ( 0.80,1.9) {$\cdots$};
  \node[blk]  (D3) at ( 2.0,1.9) {CD};
  \draw[ar] (CP) -- node[xout,pos=0.55]{} (D1);
  \draw[ar] (CP) -- (D2);
  \draw[ar] (CP) -- node[lbl,anchor=west,xshift=3pt,pos=0.55]{$P_\mu$} (D3);
  \fan{D2}\fan{D3}
  \node at (0.80,3.15) {$\vdots$};
  \node[nblk] (N1) at (-3.85,3.8) {CD};
  \node[nblk] (N2) at (-2.15,3.8) {CD};
  \draw[nar] (D1) -- (N1);
  \draw[nar] (D1) -- (N2);
  \node[nullc] at (-3.0,3.8) {$\cdots$};
  \draw[nar] (N1) -- ++(-0.30,0.70);
  \draw[nar] (N2) -- ++( 0.30,0.70);
  \node[nullc] at (-3.0,5.05) {$\vdots$};
\end{tikzpicture}
\end{center}
\caption{\label{fig:short-c-mplet} Structure of a short conformal multiplet and recombination.
The bridge from the CP to one of the CD's is broken.
Disconnected states form a conformal multiplet on their own.}
\end{figure}
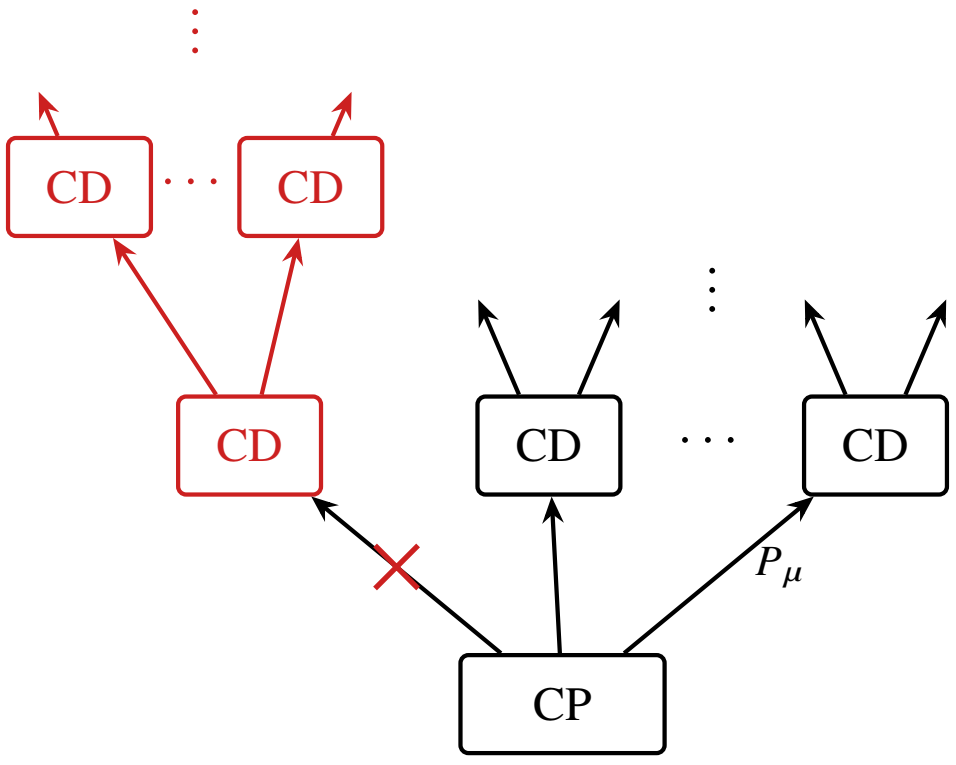

With the exception of the rule 5, all four rules impose inequalities on $\D$.
When an inequality is saturated, a null state arises and the structure of the conformal multiplet
changes discontinuously. What remains continuous?
Imagine a limit, as $\D$ approaches its lower bound, of a generic multiplet with the structure
of Table \ref{tab:c-mplet}, and compare with the non-generic multiplet at the limit.
The latter contains a smaller number (although both are infinite) of states in the multiplet.
In some sense, the link between the primary and the null state is broken.
As a result some states are disconnected from the primary.
These disconnected states form another representation on their own.
See Figure \ref{fig:short-c-mplet}.

Take rule 1 for example. For $j \geq 1$ and $\jbar \geq 1$, let $\D_0 \equiv \frac{j + \jbar}{2} + 2$.
The first state that is in the limit of the generic multiplet $\lim_{\eps \to 0} [j; \jbar]_{\D_0 + \eps}$
but not in the non-generic multiplet $[j; \jbar]_{\D_0}$ is the null state $[j-1 ; \jbar-1 ]_{\D_0+1}$.
Then, consider another multiplet that has $[j-1 ; \jbar-1 ]_{\D_0+1}$ as its primary.
These numbers ($j-1$, $\jbar - 1$, $\D_0+1$) do not saturate any of the inequalities in rules 1-5.
Thus, this multiplet would be a generic multiplet.
The states in the original generic multiplets are cleanly split into two:
\be
\lim_{\eps \to 0} [j; \jbar]_{\D_0 + \eps} ~=~
[j; \jbar]_{\D_0} \oplus [j-1 ; \jbar-1 ]_{\D_0+1}~.
\ee
This is called a {\bf recombination rule}.
Note that it can be more complicated for other shortening scenarios,
e.g. both factors on the RHS may be short, or there may even be more than two factors on the RHS.

Under continuous deformations of the theory, such as variation of the coupling constant,
the spectrum may change continuously.
At some point during the variation, a generic multiplet (on the LHS) contained in the Hilbert space,
may hit the unitarity bound.
After this point, the Hilbert space must include both multiplets on the RHS,
otherwise the spectrum of the theory is changing discontinuously.
The opposite process may happen: if both multiplets on the RHS are present in the Hilbert space,
it is kinematically possible that the two multiplets join into the generic, long multiplet on the LHS
at any point of a continuous deformation.

This implies the following.
If there is a non-generic multiplet that does not appear in any of the recombination rules,
and if such a multiplet is contained in the Hilbert space,
that multiplet must stay like that in the Hilbert space under any continuous deformation of the theory.
In other words, states in that multiplet will never gain an anomalous dimension.
Such a multiplet is said to be {\bf protected}.
In the conformal algebra, the unit operator under the rule 5 is the only protected operator.
However, this concept plays an extremely important role in supersymmetric theories.

\subsection{Superconformal Algebra}\label{sec:SCA}

We are now at the final stop of extending symmetry of a theory.
{\bf Supersymmetry} can be introduced into CFT's.
This is not very different from extending Lorentz symmetry into the conformal symmetry:
we append a new layer of operators $Q$ and $S$ to the existing conformal algebra,
that bridge the conformal algebra and a new commuting block $\mathfrak{R}$, called the {\bf R-symmetry}.
One difference is that these operators are Grassmann-odd, thus they produce a {\bf Lie superalgebra}.
Another difference is that the second block, the R-symmetry, can be non-abelian.
Schematically,
\be
\text{superconformal algebra} ~\approx~
\left[\begin{array}{c|cc}
  \\[-8pt]
  ~~~\so{d,2}~~~ & {\color{blue} Q, S} \\
  \\[-4pt] \hline
  \rule{0pt}{3ex}
  {\color{blue} Q, S} & \mathfrak{R} \\
\end{array}\right]~, \nn
\ee
where the off-block-diagonals, colored blue, are Grassmann-odd.

We focus on 4 spacetime dimensions, with conformal algebra $\so{4,2} = \su{2,2}$ or $\so{5,1}$
depending on the signature.
On a 4d CFT, one can introduce a supersymmetry, up to 4 times.
$\cN=4$ is the maximal number of copies of supersymmetries (often called extended supersymmetry)
one can have in 4d.\footnote{See Section 5.1.4 of \cite{Cordova:2016emh} for why.}
$\cN$ supersymmetries (in 4d) generate a $\uu{\cN}$ R-symmetry,
because one can rotate between the complex copies of supercharges.
Together with the conformal algebra, they generate an $\su{2,2 | \cN}$\footnote{It reads ``two comma two slash $\cN$''.}
superalgebra, whose maximal bosonic subalgebra is $\su{2,2} \oplus \uu{\cN}$.
In the maximally supersymmetric case $\cN=4$,
only $\su{4}$ is allowed instead of $\uu{4}$ for the R-symmetry, which makes it $\psu{2,2 | 4}$.
This one will be our friend.

As we needed to know that $P_\mu$ transforms as a vector under the Lorentz algebra,
we now need to know how the {\bf Poincar\'e supercharge} $Q$ transforms under the conformal algebra.
It is a spinor, namely $[1;0] \oplus [0;1]$ in Dynkin label,\footnote{It is different from $[1;1]$,
which is an $\so{4}$ vector.} under the Lorentz algebra $\so{4} = \su{2} \oplus \su{2}$.
Often, the $[1;0]$ and $[0;1]$ parts are separately referred to as left and right,
$Q_\alpha$ and $\overline{Q}_{\dot\alpha}$. This separation is a special feature of 4 dimensions.
$Q$ also carries, or raises, the scaling dimension $\D_Q = \frac12$.
In addition, the supercharges carry an extra index $I = 1, \cdots, \cN$ to distinguish between $\cN$
copies of supercharges.
This index behaves as the (anti-)fundamental of the R-symmetry,
in particular $[1 \, 0 \, 0]$ and $[0 \, 0 \, 1]$ of $\su{4}$. Thus,
\be\label{4dN4-Q}
Q_\alpha^I: [1;0]_{1/2}^{[1 \, 0 \, 0]}~, \qquad \overline{Q}_{\dot\alpha I}: [0;1]_{1/2}^{[0 \, 0 \, 1]}~.
\ee
As there are $K_\mu$ to $P_\mu$, there are {\bf conformal supercharges} $S$ to $Q$
that lower the scaling dimension by $\frac12$,
and in radial quantization $S = Q^\dagger$.
As such $Q$ and $S$ play the same (but fermionic) role as $P$ and $K$ in building multiplets.

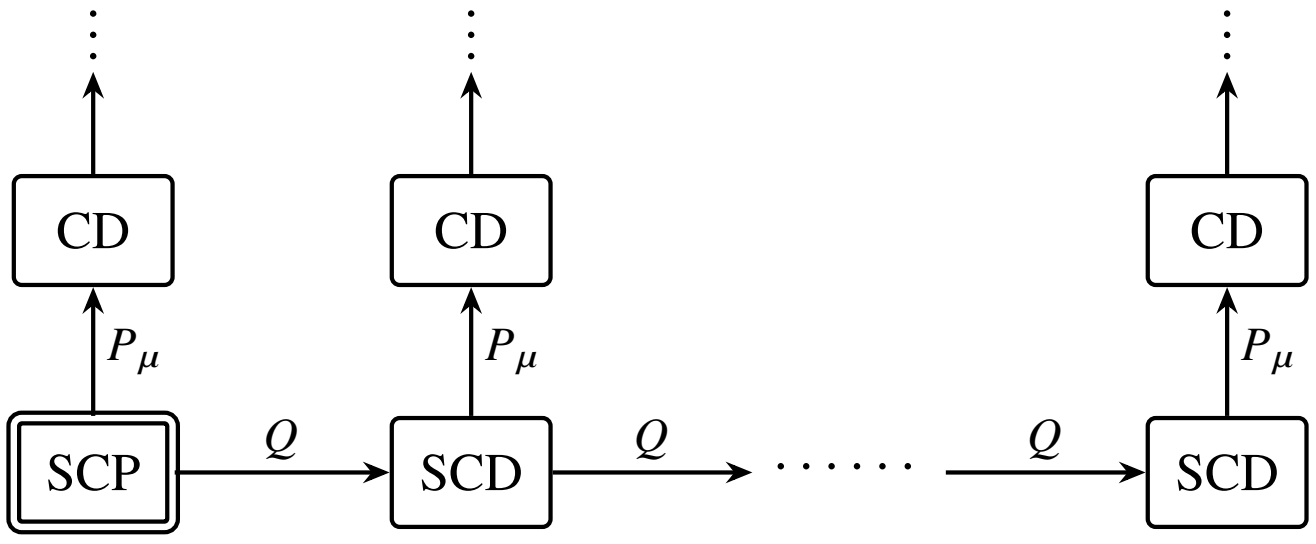
\begin{figure}
\begin{center}
\begin{tikzpicture}[x=1cm,y=1cm]
  \node[dblk] (A) at (0,0)   {SCP};
  \node[blk]  (B) at (2.5,0) {SCD};
  \node       (E) at (5,0) {$\cdots\cdots$};
  \node[blk]  (C) at (7.5,0) {SCD};
  \draw[ar] (A) -- node[above,lbl]{$Q$} (B);
  \draw[ar] (B) -- node[above,lbl]{$Q$} (E);
  \draw[ar] (E) -- node[above,lbl]{$Q$} (C);
  \foreach \n/\x in {A/0, B/2.5, C/7.5}{
    \node[blk] (CD\n) at (\x,1.6) {CD};
    \draw[ar] (\n) -- node[right,lbl]{$P_\mu$} (CD\n);
    \draw[ar] (CD\n) -- (\x,2.65);
    \node at (\x,3.0) {$\vdots$};
  }
\end{tikzpicture}
\end{center}
\caption{\label{fig:sc-mplet} Structure of a generic (long) superconformal multiplet.}
\end{figure}

The algorithm for building a {\bf superconformal multiplet} has the same skeleton as
how we constructed conformal multiplets.
Once we squeeze and package each conformal multiplet into a single piece represented by its primary,
we only need to construct a web of conformal primaries that are related via $Q$ and $S$.
We start from a {\bf superconformal primary} (SCP), labelled by its Dynkin labels
under the bosonic subalgebra $\su{2,2} \oplus \su{4}$,
\be
\text{SCP:}~~[j ; \jbar]_\D^{[R_1 \, R_2  \, R_3]}~,
\ee
which is a conformal primary (thus annihilated by $K_\mu$)
that, in addition, is annihilated by the conformal supercharges $S$ and $\overline{S}$.
From SCP, we obtain other members of the superconformal multiplet by acting $Q$ and $\overline{Q}$.
As a result we will obtain other conformal primaries that are however {\bf superconformal descendants} (SCD).
A conformal multiplet is built upon each of them.
All these conformal multiplets together form a single superconformal multiplet.
An important difference from acting $P_\mu$ on a conformal primary is that,
each component of the Grassmann-odd $Q$, $\overline{Q}$ cannot act twice.
In the 4d $\cN=4$ algebra, there are 16 components of Poincar\'e supercharges in total,
so (generically) there will be in total \emph{only} $2^{16} = 65536$ pieces of conformal multiplets
in a single superconformal multiplet. See Figure \ref{fig:sc-mplet} 
for the structure, while not forgetting that each entry represents the infinite conformal multiplet
extending vertically.

The \emph{finite} list of superconformal descendants (SCD) is constructed simply by acting
the Poincar\'e supercharges, $Q_\alpha^I \oplus \bar{Q}_{\dot\alpha I}$ in 4d, 
on a given superconformal primary (SCP).
At level-$k$, 
multiply the totally antisymmetric product $\wedge^{k} (Q_\alpha^I \oplus \bar{Q}_{\dot\alpha I})$
to the SCP. This will give a (generally reducible) SCD at that level.
From each SCD with a definite Lorentz Dynkin label and scaling dimension,
we can build the conformal multiplet.
Depending on the Dynkin labels of the SCD which act as a conformal primary of its own conformal multiplet,
it may be either long or short conformal multiplet, according to the previous subsection.
In this process, we are pretending that the supercharges are 16 independent fermionic ladder operators.
Concretely, we are not distinguishing (up to an overall sign) $Q_1 Q_2 |\text{SCP}\rangle$ and
$Q_2 Q_1 |\text{SCP}\rangle$, by taking the totally antisymmetric product between $Q$'s.
This is not entirely true, because $\{ Q, \bar{Q} \} \sim P_\mu$ schematically, not zero,
so $Q_1 Q_2 |\text{SCP}\rangle$ and $-Q_2 Q_1 |\text{SCP}\rangle$
actually differ by some $P_\mu |\text{SCP}\rangle$.
But this difference is one of the conformal descendants of the SCP, which is effectively already counted
when we work in the units of conformal multiplets.
So when constructing the list of conformal primaries (superconformal descendants)
\emph{up to} the conformal descendant structure, it is safe to ignore the non-vanishing $\{ Q, Q \}$
and treat the 16 components of $Q$ as free generators acting on the SCP.

Then there are unitarity bounds similar to what we had for conformal multiplets.
Slightly more complicated, but principles remain unchanged.
Given a primary $|\text{SCP}\rangle$, some of its superconformal descendant, say $Q|\text{SCP}\rangle$,
might turn out to have negative norm $\norm{Q|\text{SCP}\rangle} = \langle \text{SCP} | S Q | \text{SCP} \rangle$,
which forbids the primary. In practice, these constraints put a lower bound on the scaling dimension of the SCP.
In the boundary case, the norm will vanish, meaning that $|\text{SCP}\rangle$ is annihilated by
some component of $Q$.
More concretely, some part of the irrep decomposition of $Q|\text{SCP}\rangle$ is null.
In this case, $|\text{SCP}\rangle$ can be acted upon by a smaller number of Poincar\`e supercharges.
Consequently, the finite number of SCD in the superconformal multiplet will be smaller than
that for the generic multiplet, say $2^{16}$, and the maximal level will be lower, say than 16.
This is where the adjective `short' makes a precise sense.
In some cases when the Lorentz and/or R-symmetry representation of the SCP is also non-generic,
it may happen that an {\bf isolated} discrete value of scaling dimension for the SCP
is exceptionally allowed below a unitarity bound.
Such non-generic short multiplets are the interesting ones, as they contain supersymmetric states
that are annihilated by $Q$.
The isolated cases are even more interesting, as they are more likely to be protected.

All information needed to construct these non-generic multiplets given a SCP,
in fact for all superconformal algebras in dimensions $3 \leq d \leq 6$,\footnote{We leave out $d=2$
because it is special in many aspects.
The 2d conformal algebra, extended into the Virasoro algebra, is infinite.
Still, a global subalgebra of the 2d conformal algebra is quite analogous to the higher dimensions.
Multiplets under the global subalgebra were worked out in \cite{Lee:2019uen}.}\footnote{Superconformal
algebras do not exist for $d > 6$ \cite{Nahm:1977tg}.}
is contained in \cite{Cordova:2016emh}.\footnote{Before \cite{Cordova:2016emh} nailed it down,
superconformal multiplets in different dimensions and with different amounts of supersymmetries
have been studied as needed in many works, e.g.
\cite{Gunaydin:1984fk,Dobrev:1985qv,Minwalla:1997ka,Ferrara:2000xg,Dobrev:2002dt,Dolan:2002zh,
Dolan:2005wy,Kinney:2005ej,Bhattacharya:2008zy,Dolan:2008vc,Cordova:2016xhm}.}
In the rest of this section, I will essentially explain how to read this superconformal encyclopedia,
focusing on the 4d $\cN=4$ superconformal algebra $\psu{2,2|4}$.

\renewcommand{\arraystretch}{1.35}
\renewcommand\tabcolsep{7pt}
\begin{table}[H]
  \centering
  \begin{tabular}{ |c| l| l|l| }
\hline
{\bf Name} & \multicolumn{1}{c|}{\bf Primary} & \multicolumn{1}{c|}{\bf Unitarity Bound} & \multicolumn{1}{c|}{\bf $Q$~Null State } \\
\hline
\hline
$L$ & $[ j;\overline{j} ]_{\Delta}^{(R_1,R_2,R_3)}$ &$\Delta>2 + j+\frac12\left(3R_1 +2R_2 +R_3\right)$ & \multicolumn{1}{c|}{$-$} \\
\hline
\hline
$A_{1}$ & $[j;\overline{j} ]_{\Delta}^{(R_1,R_2,R_3)}$~($j\geq1$) &$\Delta= 2+j+\frac12\left(3R_1 +2R_2 +R_3\right)$ & $[j-1;\overline{j} ]_{\Delta+1/2}^{(R_1+1,R_2,R_3)}$ \\
\hline 
$A_{2}$ & $[ 0;\overline{j} ]_{\Delta}^{(R_1,R_2,R_3)}$ &$\Delta=2+\frac12\left(3R_1 +2R_2 +R_3\right)$ & $[0;\overline{j}]_{\Delta+1}^{(R_1+2,R_2,R_3)}$ \\
\hline
\hline
$B_{1}$ & $[0;\overline{j}]_{\Delta}^{(R_1,R_2,R_3)}$ &$\Delta=\frac12\left(3R_1 +2R_2 +R_3\right)$ & $[1;\overline{j}]_{\Delta+1/2}^{(R_1+1, R_2,R_3)}$ \\
\hline
\end{tabular}

\vspace{1.5em}

\begin{tabular}{ |c| l| l|l| }
\hline
{\bf Name} & \multicolumn{1}{c|}{\bf Primary} &  \multicolumn{1}{c|}{\bf Unitarity Bound} & \multicolumn{1}{c|}{\bf $\bar{Q}$~Null State } \\
\hline
\hline
$\overline{L}$ & $[j;\overline{j}]_{\Delta}^{(R_1,R_2,R_3)}$  &$\Delta>2+ \overline{j}+\frac12\left(R_1+2R_2 +3 R_3\right)$ & \multicolumn{1}{c|}{$-$} \\
\hline
\hline
$\overline{A}_{1}$ & $[j;\overline{j}]_{\Delta}^{(R_1,R_2,R_3)}$~($\overline{j}\geq1$) &$\Delta=2+ \overline{j}+\frac12\left(R_1+2R_2 +3 R_3\right)$ & $[j;\overline{j}-1]_{\Delta+1/2}^{(R_1,R_2,R_3+1)}$ \\
\hline 
$\overline{A}_{2}$ & $[j;0]_{\Delta}^{(R_1,R_2,R_3)}$ &$\Delta=2+\frac12\left(R_1+2R_2 +3 R_3\right)$ & $[j;0]_{\Delta+1}^{(R_1,R_2,R_3+2)}$ \\
\hline
\hline
$\overline{B}_{1}$ & $[j;0]_{\Delta}^{(R_1,R_2,R_3)}$ &$\Delta=\frac12\left(R_1+2R_2+3R_3\right)$ & $[j;1]_{\Delta+1/2}^{(R_1,R_2,R_3+1)}$ \\
\hline
\end{tabular}
  \caption{$Q$ and $\bar{Q}$ shortening conditions in 4d $\cN=4$ SCFTs. Brought from Tables 19 and 20 of \cite{Cordova:2016emh}.}
  \label{tab:shortening4dN4}
\end{table}

Tables 19 and 20 there are the key, reproduced in Table \ref{tab:shortening4dN4} here,
which summarizes all shortening conditions in this algebra.
Almost identical shortening conditions apply to $Q$ and $\Qbar$, so we shall only focus on the former.
In any case, if $\D$ is large enough, no $Q$ annihilates the primary $[j ; \jbar]_\D^{[R_1 \, R_2  \, R_3]}$
and the multiplet is generic, or long. We use a symbol $L$ for them.

Once the unitarity bound is saturated, i.e. $\D = 2 + j+\frac12 \left(3R_1 +2R_2 +R_3\right)$,
the first null state $[j-1 ; \jbar]_{\D+\frac12}^{[R_1+1 \, R_2  \, R_3]}$ arises at the first level.
$\D$ cannot be below this, because this state will then have negative norm.
This is the most generic type of short multiplets, which we give the name $A_1$,
the subscript indicating that the null state arises at level 1.

In case of $j=0$, the previous paragraph needs to be modified,
as there is no $[j-1 ; \jbar]_{\D+\frac12}^{[R_1+1 \, R_2  \, R_3]}$ at the first level.
However, it turns out that at the same (but $j=0$) value of $\D = 2 + \frac12 \left(3R_1 +2R_2 +R_3\right)$,
$[0 ; \jbar]_{\D+1}^{[R_1+2 \, R_2  \, R_3]}$ at the \emph{second} level becomes null.
This is still the most generic type of short multiplets in a sense that its $\D$ can be reached
as a limit from the long multiplets. This gets the name $A_2$.

Despite the bound $\D \geq 2 + \frac12 \left(3R_1 +2R_2 +R_3\right)$ for the $j=0$ case,
saturation of which leads to the $A_2$-type multiplet,
a lower isolated value $\D = \frac12 \left(3R_1 +2R_2 +R_3\right)$ is allowed.
It is where another SCD at the first level, namely $[1 ; \jbar]_{\D+\frac12}^{[R_1+1 \, R_2  \, R_3]}$,
becomes null. Because this at the first level is null, there is no
$[0 ; \jbar]_{\D+1}^{[R_1+2 \, R_2  \, R_3]}$ to worry about at the second level,
so we can override the arguments of the previous paragraph.
Such isolated multiplets get the name $B$, $C$, $\cdots$, in decreasing $\D$,
but in the 4d $\cN=4$ algebra there is only one which gets the name $B_1$.

Given a SCP $[j ; \jbar]_\D^{[R_1 \, R_2  \, R_3]}$, one can examine its quantum numbers
and compare with both tables to determine the shortening pattern on both sides.
With both patterns, we denote the multiplet using the two letters and the Cartans of the SCP, such as
\be
\text{(example) superconformal multiplet:}~~A_2\overline{L} [j ; \jbar]_\D^{[R_1 \, R_2  \, R_3]}~. \nn
\ee
For all possible 16 combinations of shortening patterns on both sides, see Table 21 of \cite{Cordova:2016emh}.

Now, one can look for recombination rules of the 4d $\cN=4$ algebra.
By taking the limit of unitarity bound saturation for arbitrary $L\overline{L}$-type multiplets
(whose primary scaling dimension is not fixed),
the complete list of recombination rules are obtained in (2.51-53) of \cite{Cordova:2016emh}.
There is a very limited class of multiplets that never appear in any of the recombination rules:
\be
B_1 \overline{B}_1 [0;0]_{R_2}^{[0 \, R_2 \, 0]}
\quad \text{and} \quad
B_1 \overline{B}_1 [0;0]_{R_2+2}^{[1 \, R_2 \, 1]}~.
\ee
These are the absolutely protected multiplets;
states in these multiplets do not acquire anomalous dimensions,
nor can they vanish from or appear in the Hilbert space
as the coupling constant varies.

\subsubsection{The Free Vector Multiplet of 4d $\cN=4$ Super-Yang-Mills}\label{sec:fvm}

Now we discuss more practically how to list the SCD in a short superconformal multiplet.
More concretely, we will construct
\be\label{fvm-level0}
\text{free vector multiplet:}~~B_1 \overline{B}_1 [0;0]_1^{[0 \, 1 \, 0]}~.
\ee
It is known as the {\bf free vector multiplet} which is the entire field content of the
4d $\cN=4$ super-Yang-Mills theory.
Note that this is one of the absolutely protected multiplets,
and it will play an important role in the later lectures.
In addition, constructing this multiplet explains essentially everything you need to know for
constructing any superconformal multiplet.
Again, consult \cite{Cordova:2016emh} for the full explanation.

For the first-level SCD, we multiply one factor of Poincar\'e supercharge \eqref{4dN4-Q},
i.e. $$Q_\alpha^I: [1;0]_{1/2}^{[1 \, 0 \, 0]} ~~~~\text{and}~~~~ \overline{Q}_{\dot\alpha I}: [0;1]_{1/2}^{[0 \, 0 \, 1]}~,$$
to the primary.
To multiply irreps of the bosonic subalgebra $\su{2} \oplus \su{2} \oplus \su{4}$ by Racah-Speiser algorithm,
we need to lay out all the weights of the supercharges. They are
\bea\label{4dN4-Qweights}
Q_\alpha^I:&&
[\pm1 ; 0]_{1/2}^{[1 \, 0 \, 0]}~,
[\pm1 ; 0]_{1/2}^{[-1\, 1 \, 0]}~,
[\pm1 ; 0]_{1/2}^{[0 \, -1 \, 1]}~,
[\pm1 ; 0]_{1/2}^{[0 \, 0 \, -1]}~, \nn\\
\Qbar_{\dot\alpha I}:&&
[0; \pm1]_{1/2}^{[0 \, 0 \, 1]}~,
[0; \pm1]_{1/2}^{[0 \, 1 \, -1]}~,
[0; \pm1]_{1/2}^{[1 \, -1 \, 0]}~,
[0; \pm1]_{1/2}^{[-1 \, 0 \, 0]}~.
\eea
We would add each of these 16 weights to the primary $[0;0]_1^{[0 \, 1 \, 0]}$.
Many of them will contain $-1$ as one of the Dynkin labels, which simply drop from the sum.
This is what we'd do if it were a long multiplet.
However, we know from Table \ref{tab:shortening4dN4} that two of them will drop out,
namely $[1;0]_{\frac32}^{[1 \, 1 \, 0]}$ and $[0;1]_{\frac32}^{[0 \, 1 \, 1]}$.
What remain on the first level are
\be\label{fvm-level1}
\text{first-level SCD:}~~~[1;0]_{\frac32}^{[0 \, 0 \, 1]} \oplus [0;1]_{\frac32}^{[1 \, 0 \, 0]}~.
\ee

Moving on to the second level, we take a rank-2 antisymmetric product of
$Q_\alpha^I \oplus \overline{Q}_{\dot\alpha I}$ and multiply it to the primary.
If it were a long multiplet, according to Racah-Speiser algorithm we would list all
${}_{16}C_2$ combinations of the weights \eqref{4dN4-Qweights},
add them to the Dynkin labels of the primary, and perform Weyl reflections as needed.
For short multiplets, we again need to take the null states into account.
Recall that we are treating the 16 supercharge components as independent fermionic modes,
justified up to conformal descendants.
In this sense, the component that annihilates the primary should not be excited.

A clever way to account for the null states at any level of SCD goes as follows.
By comparing Dynkin labels of the primary and the null state as given in Table \ref{tab:shortening4dN4},
identify the component, or weight, of the supercharge that annihilates the primary.
In this case, $[1; 0]_{1/2}^{[1 \, 0 \, 0]}$ and $[0; 1]_{1/2}^{[0 \, 0 \, 1]}$ among \eqref{4dN4-Qweights}
are the guilty ones.
Simply exclude these weights from the available fermionic modes.\footnote{
This is not as trivial as it sounds. Let me give a simple $\su{2}$ example.
Suppose we have a spin-half system $\ket{\pm 1}$ and another spin-half operator $Q: [1]$,
such that the $[2]$ part of the product $Q \ket{\pm 1} = [2] \oplus [0]$ is null.
It sounds as if the up-component $Q_+$ with weight $1$ annihilates $\ket{\pm 1}$,
so we should only multiply it by $Q_-$ with weight $-1$.
This works in terms of Racah-Speiser algorithm in that we are indeed left with $[0]$ in the product.
But it is not an $\su{2}$ covariant statement, and it is simply not true that
``the component $Q_+$ annihilates $\ket{\pm 1}$ and $Q_-$ does not''.
Note that the annihilated states $[2]$ have dimension 3 while only 1 is left in $[0]$.
The weights of $Q$ that we are either omitting or keeping, should only be understood as
\emph{proxies} for the supercharge components, not the supercharge operator itself.}
We'd be down to 14 components, so at level $k$ we'd construct (only) ${}_{14}C_k$ combinations
of the supercharge components to add to the primary.

Sometimes, including for the example at hand, there are additional supercharge (proxies) that annihilate the primary.
We have established that the weight $Q_1 \equiv [1; 0]_{1/2}^{[1 \, 0 \, 0]}$ of $Q_\alpha^I$ annihilates the primary.
Then consider another weight $Q_2 \equiv [-1; 0]_{1/2}^{[1 \, 0 \, 0]}$. This weight is obtained from the previous one
by a lowering operator $L_-$ in the left-Lorentz $\su{2}$ algebra, i.e. $Q_2 = [L_-, Q_1]$.
However, the primary has Dynkin label 0 at that place, meaning that the primary is annihilated by this lowering operator,
i.e. $Q_1 \ket{{\rm SCP}} = L_- \ket{{\rm SCP}} = 0$.
So $Q_2 \ket{{\rm SCP}} = [L_-, Q_1] \ket{{\rm SCP}} = 0$.
Thus, $Q_2$ is another weight of the supercharge that annihilates the primary.
Similarly, the weight $[1 ; 0]_{1/2}^{[-1\, 1 \, 0]}$ also annihilates the primary, since it is obtained from
the annihilating weight $Q_1$ by the first lowering operator of the R-symmetry algebra $\su{4}$,
but the primary has vanishing first Dynkin label, meaning that $\ket{\rm SCP}$ is also annihilated by this lowering operator.
This propagation of annihilating weights happens until it is stopped by a non-vanishing Dynkin label.

For the free vector multiplet whose primary has a lot of vanishing Dynkin labels,
many of \eqref{4dN4-Qweights} annihilate the primary.
Only half the weights are left:
\bea\label{4dN4-Qweights-surv}
\text{surviving weights:}~~~
[\pm1 ; 0]_{1/2}^{[0 \, -1 \, 1]}~,
[\pm1 ; 0]_{1/2}^{[0 \, 0 \, -1]}~,
[0; \pm1]_{1/2}^{[1 \, -1 \, 0]}~,
[0; \pm1]_{1/2}^{[-1 \, 0 \, 0]}~,
\eea
dramatically shortening the multiplet.
$2^8 = 256$ still seems like a lot to write down,
but after dropping anything with $-1$ in the Dynkin labels and Weyl reflecting even lower ones,
it turns out that extremely few descendants survive.
In fact, at the second level there are
\be\label{fvm-level2}
\text{second-level SCD:}~~~[2;0]_{2}^{[0 \, 0 \, 0]} \oplus [0;2]_{2}^{[0 \, 0 \, 0]}~,
\ee
then nothing beyond the second level.

It is worth noting from Table \ref{tab:4Dcurrents} that every SCD in this multiplet,
namely \eqref{fvm-level0}, \eqref{fvm-level1} and \eqref{fvm-level2},
is a conformal primary for a short conformal multiplet.
Specifically, some of their conformal descendants (which are derivatives in the spacetime) vanish.
The vanishing combinations are called the equations of motion,
and the conformal primaries are free fields, thus the name free vector multiplet.

\newpage

\section{The Index and AdS$_5$ Black Hole Entropy}

In this second lecture, we will learn how to count supersymmetric states, or local operators,
in the 4d $\cN=4$ super-Yang-Mills (SYM) theory.
We will define the {\bf index} as a crucial tool for the counting.
Thanks to its coupling independence, we can compute the index at the weakly coupled regime
of the field theory but obtain information about the strongly coupled regime,
which is then holographically dual to supergravity in AdS$_5$.
Supersymmetric black hole entropy in AdS$_5$ will be matched with index computation.

Key references for this section include the seminal paper \cite{Kinney:2005ej}
and reviews \cite{Zaffaroni:2019dhb} on the black hole entropy countings
and \cite{Gadde:2020yah} on the index itself.

\subsection{Partition Function, Index and Plethysm}

Let's start with another small toolset.
Contents of a Hilbert space can be described in many ways.
One might make an Excel spreadsheet, or an \texttt{Association} in Mathematica.
An algebraic way that is the most useful, is the {\bf partition function} familiar from statistical mechanics.
Let
\be
Z(x) = \tr{x^H}~,
\ee
where $H$ is the Hamiltonian and the trace runs over the Hilbert space.
The function $Z$ in the {\bf fugacity} $x$ contains information on how many states there are
with any given energy, as coefficients and powers.
This is of course a very ubiquitous idea, that is used in every context under the names of
partition function, generating function, characters, Hilbert series, and so on.
When there are other charges, or quantum numbers, that commute with energy and with each other,
one can introduce more fugacities $y$, $z$, $\cdots$ so that the partition function is a function of many variables.
Often the fugacities are written in the exponential form, e.g. $x = e^{-\beta}$ or $y = e^{-\omega}$.
This gives a more familiar form of partition function from statistical mechanics.
Parameters in the exponent are often called the chemical potentials,\footnote{In statistical mechanics
$\beta$ is the inverse temperature and only the other exponents are called chemical potentials.
We will sometimes use the term chemical potential to include the inverse temperature.}
which can be used interchangeably with fugacities.

In quantum theories, there are usually modes to excite.
A bosonic mode can be excited any number of times, a fermionic mode can be excited only once.
If each excitation increases $H$ by $1$, so that it contributes a factor of $x$,
the corresponding partition functions would be
\be
Z_B (x) = \frac{1}{1-x} \equiv \PEb{x}~, \qquad
Z_F (x) = 1+x = \frac{1-x^2}{1-x} = \PEb{x - x^2}~,
\ee
where we have defined the {\bf Plethystic Exponential} that satisfies the usual rules of exponents\footnote{
Plethystic exponential quietly depends on what are ring variables, i.e. what are variables and what are coefficients.
For example, $\PEb{x} = \frac{1}{1-x}$ and thus $\PEb{-x} = 1-x$, but not $\PEb{-x} = \frac{1}{1-(-x)}$.
It is because $x$ is implicitly assumed to be the variable, not $-x$.
\label{footnote:PEvariable}}
\be
\PEb{x+y} = \PEb{x} \cdot \PEb{y}~, \qquad
\PEb{a \cdot x} = \left( \PEb{x} \right)^a~.
\ee
We can derive the formula for PE as
\be\label{PEasordinary}
\PEb{x} = \frac{1}{1-x} = \expb{-\log{(1-x)}} = \expb{\sum_{n=1}^\infty \frac{x^n}{n}}~,
\ee
and more generally
\be
\PEb{f(x_1, \cdots, x_k)} = \expb{\sum_{n=1}^\infty \frac{1}{n} f(x_1^n, \cdots, x_k^n)}~.
\ee

The plethysm becomes more natural if the partition function \emph{grades} fermions with a sign:
\be
Z(x) = \tr{(-1)^F x^H}~,
\ee
where $F$ is the fermion number; odd for fermions and even for bosons.
Then, a fermionic mode yields $Z_F (x) = 1-x = \PEb{-x}$, so in total 
\be\label{PErule-index}
Z(x) = \PEb{z_B(x) - z_F(x)}~,
\ee
where $z_B(x)$ and $z_F(x)$ refer to bosonic/fermionic partition functions over modes.
They are called the {\bf single particle partition functions},
in a sense that they only count a single excitation ($\leftrightarrow$ single particle number)
of each excitation mode.

\subsection{The Index in $\cN=4$ SYM}

We now turn to the main business, the 4d $\cN=4$ SYM theory.
We all know by now that this theory has the $\psu{2,2|4}$ superconformal algebra,
whose bosonic subalgebra is the 4d conformal algebra $\su{2,2} = \so{4,2}$ and the R-symmetry $\su{4}$.
Six quantum numbers can be simultaneously diagonalized:
the scaling dimension $\Delta$, Lorentz weights $j$, $\jbar$ and three Cartans of the R-symmetry $R_{1,2,3}$.
We have been using Dynkin labels for constructing multiplets in the previous lecture,
but for doing physics it is more convenient to use another basis.
We use $J_1$ and $J_2$ instead of $j$ and $\jbar$, and three R-charges $Q_{1,2,3}$
(not to be confused with Poincar\'e supercharges) instead of $R_{1,2,3}$. They are all linearly related by
\bea\label{4dN4-chargebasis}
&& J_1 = \frac{j+\jbar}{2}~, \qquad \qquad ~~~~~~~
J_2 = \frac{j-\jbar}{2}~, \nn\\
&& Q_1 = R_2 + \frac{R_1+R_3}{2}~, \qquad
Q_2 = \frac{R_1+R_3}{2}~, \qquad
Q_3 = \frac{R_1-R_3}{2}~.
\eea
One physical explanation is that $Q_{1,2,3}$ are the charges with respect to rotations on
three orthogonal 2-planes $\bR^2 \subset \bR^6$ of the 6-plane for $\so{6}$.

Our interest throughout these lectures is on supersymmetric states in the 4d $\cN=4$ SYM,
those that are annihilated by (at least one pair of) supercharges.
Without loss of generality, we will choose $Q \equiv Q^4_{-}$ out of \eqref{4dN4-Qweights},
which actually refers to the one with weights $[-1 ; 0]_{1/2}^{[1 \, 0 \, 0]}$.\footnote{The fourth
($I=4$) component of $Q_-^I$, although it appeared first inside \eqref{4dN4-Qweights}.}
From \eqref{4dN4-chargebasis}, one can read that its weights are translated into
\be\label{charge-of-Q}
Q \equiv Q^4_{-} :~~~
(\D, J_1,J_2,Q_1,Q_2,Q_3) = \left( \tfrac12, -\tfrac12, -\tfrac12, \tfrac12, \tfrac12, \tfrac12 \right)~.
\ee
Its anti-commutation relation with its conjugate $S = Q^\dagger$ gives
\be
2 \{ Q, Q^\dagger \} = \D - (J_1 + J_2 + Q_1 + Q_2 + Q_3)~.
\ee
The usual argument of non-negative norms then dictates that, for \emph{any state}
$\ket{\psi}$ in the Hilbert space,
$\norm{Q\ket{\psi}} + \norm{Q^\dagger \ket{\psi}} = \langle \psi | \{ Q, Q^\dagger \} | \psi \rangle \geq 0$,
thus\footnote{Had we chosen different component of the supercharge,
we would have arrived at \eqref{u-bound} but with some of the five signs flipped on the RHS;
in fact with an odd number of $+$ and an even number of $-$.
Note that there are 16 possibilities. \label{footnote:otherBPS}}
\be\label{u-bound}
\D \geq J_1 + J_2 + Q_1 + Q_2 + Q_3~.
\ee
This is the {\bf unitarity bound}, let me emphasize that it applies to \emph{any} single state in the Hilbert space,
not just to primaries as in Table \ref{tab:shortening4dN4}.
Note that $\frac12 (3R_1 + 2R_2 + R_3) = Q_1 + Q_2 + Q_3$.
The unitarity bounds in the $Q$-shortening condition (top of Table \ref{tab:shortening4dN4})
are all parallel to \eqref{u-bound}.

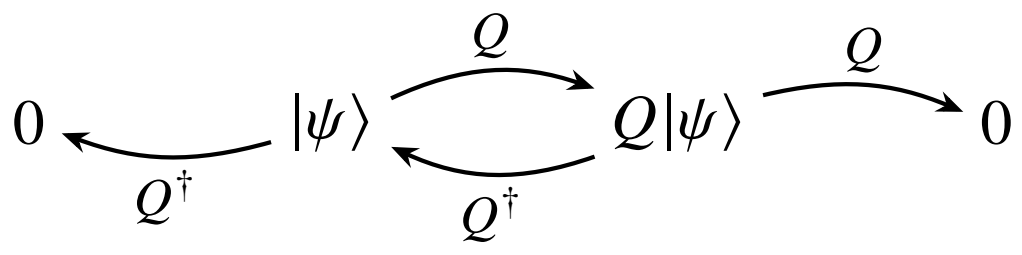
\begin{figure}
\begin{center}
\begin{tikzpicture}[x=1cm,y=1cm,lbl/.append style={font=\small}]
  \node[mth] (Z1) at (0   ,0) {$0$};
  \node[mth] (P)  at (2.0 ,0) {$\lvert\psi\rangle$};
  \node[mth] (QP) at (4.3 ,0) {$Q\lvert\psi\rangle$};
  \node[mth] (Z2) at (6.4 ,0) {$0$};
  \draw[ar] (P)  to[bend left=18] node[lbl,below]{$Q^\dagger$} (Z1);
  \draw[ar] (P)  to[bend left=22] node[lbl,above]{$Q$}         (QP);
  \draw[ar] (QP) to[bend left=22] node[lbl,below]{$Q^\dagger$} (P);
  \draw[ar] (QP) to[bend left=18] node[lbl,above]{$Q$}         (Z2);
\end{tikzpicture}
\end{center}
\caption{\label{fig:Qpair} Non-BPS states come in superpartner pairs.}
\end{figure}

If a state $\ket{\psi}$ is annihilated by the chosen supercharge $Q$ and its conjugate $S = Q^\dagger$,
$\langle \psi | \{ Q, Q^\dagger \} | \psi \rangle = 0$ so its quantum numbers must
\emph{saturate} \eqref{u-bound}.
Such a state is said to be {\bf $\frac{1}{16}$-BPS}, in that it is annihilated by, or it preserves,
one out of 16 Poincar\'e supercharges (and one out of 16 conformal supercharges).
What if it is not annihilated by both?
Since $Q$ and $S$ are both nilpotent, i.e. they cannot act twice,
such non-BPS states come in pairs, related back and forth by $Q$ and $Q^\dagger$,
and terminating in both directions beyond the pair, see Figure \ref{fig:Qpair}.
The superpartner pair structure is universal in supersymmetric theories.
These states must \emph{not} saturate \eqref{u-bound}.
Here comes the key statement.
\begin{center}
\textit{A state that does not saturate \eqref{u-bound} necessarily appears in a superpartner pair.}
\end{center}

The same statement can be repeated for any of 16 pairs of Poincar\'e and conjugate conformal supercharges.
When a state is $\frac{1}{16}$-BPS with respect to multiple pairs of supercharges,
its supersymmetry is enhanced into $\frac18$-BPS, $\frac14$-BPS or $\frac12$-BPS.
All inclusive, they are the {\bf BPS states} or supersymmetric states.

Here comes the main business.

Since we have 6 simultaneously diagonalizable quantum numbers, let us define a 6-variate partition function
\be\label{def-Z6var}
Z(\beta, x,y,z,p,q) = \trb{e^{-\beta (\Delta - J_1 - J_2 - Q_1 - Q_2 - Q_3)}
x^{2Q_1} y^{2Q_2} z^{2Q_3} p^{2J_1} q^{2J_2}}~.
\ee
Note how we used the \emph{excess over the unitarity bound} $\Delta - J_1 - J_2 - Q_1 - Q_2 - Q_3$
instead of $\D$ for an analogue of the energy,
and how we doubled all the charges to avoid fractional powers.\footnote{It is not strictly necessary;
one just needs to be careful with branches. But it is simpler to not have the issue at all.}
What would happen if we tune the fugacities so that $\ket{\psi}$ and $Q\ket{\psi}$ in the pair
(Figure \ref{fig:Qpair}) contribute {\bf equally but oppositely}?
Recalling from \eqref{charge-of-Q} the charges carried by $Q$, this means setting
\be\label{index-condition}
\frac{xyz}{pq} = -1~.
\ee
The partition function \eqref{def-Z6var} under the condition \eqref{index-condition}
is called the {\bf index}, or sometimes the superconformal index to specify the context.
Then, any non-BPS states that do not saturate \eqref{u-bound} will not contribute to the index,
because the contribution from a pair exactly cancels within themselves.
Only BPS states that saturate \eqref{u-bound} may contribute.
It is still not guaranteed that a BPS state contributes.
If two separate BPS states happen to have quantum numbers that differ exactly
by that \eqref{charge-of-Q} carried by $Q$, their contributions to the index also cancel,
even if they had no intention to pair up.
The index never sees if the two states are actually connected in the same multiplet.
It only sees the quantum numbers.
However, when there are two such BPS states, they are precisely the ones that \emph{may},
in kinematic principle, recombine into a long multiplet.
That is, under a continuous deformation of the theory, both BPS states may gain same anomalous
dimensions to $\Delta$, and thus lift to non-BPS because \eqref{u-bound} is no longer saturated.
The index is designed precisely such that it does not count states, even BPS states,
that may potentially recombine into non-BPS states.
This leads to the most important property of the index, namely that
\begin{center}
\textit{the index is invariant under continuous deformation of the theory.}
\end{center}

The idea of canceling the contributions from a superpartner pair goes back to Witten \cite{Witten:1982df}.
It was refined into the elliptic genus which found profound applications in 2d CFT's
\cite{Witten:1986bf,Schellekens:1986xh,Kawai:1993jk}
and into helicity supertraces $B_{2n}$ used for counting BPS states in 4d string compactifications
\cite{Bachas:1996bp,Gregori:1997hi}.
The index in the context of superconformal theories was first developed in
\cite{Romelsberger:2005eg,Kinney:2005ej}.

We also note that, since the index gets contribution only from states that saturate \eqref{u-bound},
it no longer depends on $\beta$,
so it is now a function of 4 variables even though we have only imposed one constraint on 6 variables.
In a more historical viewpoint, we can also approach the 4-variate index as follows.
The original form of the index \cite{Witten:1982df} is simply $\tr{(-1)^F}$,
thus counting the number of all bosons minus the number of all fermions, without any weights.
The supercharge $Q$ is a fermionic generator, so the pair certainly has the opposite statistics.
Then, consider refining the index by introducing fugacities with respect to quantum numbers.
In order to preserve cancellations from the $Q$-pairs, one can add fugacities conjugate only to
charges that commute with $Q$.
Charges, or generators of the superconformal algebra that commute with $Q$ form
a commuting subalgebra $\psu{1,2|3} \subset \psu{2,2|4}$.
We will shortly discuss this in more detail below \eqref{fvm-all}.

In preparation of the following subsections, we slightly modify the definition of the index.
From \eqref{def-Z6var}, simply substitute $p \to -p$.
The $(-1)^{2J_1}$ factor induced is precisely a $(-1)^F$, so the index is written as
\be\label{def-Z}
Z(x,y,z,p,q) = \trb{(-1)^F x^{2Q_1} y^{2Q_2} z^{2Q_3} p^{2J_1} q^{2J_2}}~,
\quad \text{subject to} \quad \frac{xyz}{pq} = 1~.
\ee
Here, I omitted the $e^{-\beta (\Delta - J_1 - J_2 - Q_1 - Q_2 - Q_3)}$ factor
which will not contribute anyway.
The advantage of having $(-1)^F$ explicitly in the trace is that the index will be
a plain plethystic exponential of the single particle index \eqref{PErule-index}
\be\label{PErule-index-rep}
Z(x,y,z,p,q) = \PEb{z_B - z_F}~.
\ee
Moreover, the minus sign in $\frac{xyz}{pq}=-1$ can cause confusion on which ring variables
to use for the Plethystic exponential, related to footnote \ref{footnote:PEvariable}.
That is, whether $\PEb{xyz} = \PEb{-pq}$ equals $\frac{1}{1-xyz} = \frac{1}{1+pq}$
or $1-pq = 1+xyz$. $\frac{xyz}{pq}=+1$ avoids such confusion.

\subsection{Computing the Index -- Part I}\label{sec:index1}

The coupling independence of the index is an enormous motivation to compute it.
It bridges the weakly coupled regime of the Yang-Mills theory where the index can be reliably computed,
and the strongly coupled regime where it is holographically dual to supergravity in AdS.
Index is thus a microscopic tunnel to gravity.

The weakly coupled, perturbative regime of the 4d $\cN=4$ SYM is described by its field content,
namely the free vector multiplet $B_1 \overline{B}_1 [0;0]_1^{[0 \, 1 \, 0]}$
that we have worked out in Section \ref{sec:fvm}.
This multiplet consists of superconformal primary and descendants that are conformal primaries,
\eqref{fvm-level0}, \eqref{fvm-level1} and \eqref{fvm-level2}:
\be\label{fvm-all}
[0;0]_1^{[0 \, 1 \, 0]} ~,~~
[1;0]_{\frac32}^{[0 \, 0 \, 1]} ~,~~ [0;1]_{\frac32}^{[1 \, 0 \, 0]}~,~~
[2;0]_{2}^{[0 \, 0 \, 0]}~, ~~ [0;2]_{2}^{[0 \, 0 \, 0]}~.
\ee
Some of these operators, or weights, saturate the unitarity bound \eqref{u-bound}
and thus are $\frac{1}{16}$-BPS with respect to the chosen supercharge $Q$.
These weights form a multiplet with respect to $\psu{1,2|3} \subset \psu{2,2|4}$,
the {\bf commuting subalgebra} of the full $\cN=4$ superconformal algebra that commutes with $Q$.
$Q$ chooses one of the four directions of the $\su{4}$ R-symmetry algebra,
thus only $\su{3}$ survives. Specifically, notice from \eqref{4dN4-chargebasis}-\eqref{charge-of-Q}
that the supercharge $Q$ is neutral in two of the R-charges, namely
$R_2 = Q_1-Q_2$ and $R_3 = Q_2-Q_3$.
Thus, the commuting $\su{3}$ R-symmetry algebra is labeled by two Dynkin labels $[R_2, R_3]$
that are two of the three Dynkin labels $[R_1, R_2, R_3]$ for the original $\su{4}$.
Similarly, only $\bar{j}$ but not $j$ commutes with $Q$, and finally
$3(J_1+J_2) + 2(Q_1+Q_2+Q_3) = 3j + 3R_1 + 2R_2 + R_3$ also commutes with $Q$.
Combined, the bosonic subalgebra of the commuting subalgebra $\psu{1,2|3}$
has four Cartans: 2 for $\su{1,2}$ and 2 for $\su{3}$.
It contains 9 out of 16 Poincar\'e supercharges, namely $Q^m_+$ and $\overline{Q}_{\dot\pm m}$
where $m=1,2,3$ is the fundamental index for the $\su{3}$ R-symmetry subalgebra.

A multiplet of a subalgebra is a subset of a multiplet of the bigger algebra.
The $\frac{1}{16}$-BPS contents among the free vector multiplet \eqref{fvm-all} of $\psu{2,2|4}$,
which form a multiplet on their own under the commuting $\psu{1,2|3}$, are laid out in Table \ref{tab:fvm}.
First, there are superconformal primary and descendants (but conformal primaries) that are free fields.
The five items are parts of the 5 entries in \eqref{fvm-all} in that order.
\begin{itemize}
\item As a part of the 6 scalars $[0;0]_1^{[0 \, 1 \, 0]}$, there are 3 scalar components $\phi^m$.
Here $m$ is the fundamental $\su{3}$ index,
the commutant of the R-symmetry $\su{4}$ with the supercharge $Q$.
\item Then there are 3 components of fermions $\psi_m$.
These are superpartners of the scalars, often called the chiralinos.
They are the 4d left-handed Weyl spinor, but only the top component (with $j=1$, $\bar{j} = 0$)
is $\frac{1}{16}$-BPS.
They also carry the anti-fundamental $\su{3}$ index, again under the commuting R-symmetry.
\item There are 2 more fermionic components, often called the gauginos $\lambda_\alpha = \lambda_{\dot\alpha}$.
These are the 4d right-handed Weyl spinor (we will often drop the dot in $\dot\alpha$ for convenience).
Now both components of the spinor are $\frac{1}{16}$-BPS,
but instead, it is a singlet in the $\su{3}$ R-symmetry.
\item Finally, there is a single bosonic component: the self-dual part $f$ of the field strength.
\item The last primary $[0;2]_{2}^{[0 \, 0 \, 0]}$ of the $\psu{2,2|4}$ multiplet does not contain a BPS component.
\end{itemize}
To each of these fields which are conformal primaries,
we can act derivatives to obtain conformal descendants. Out of 4 components of
the 4d derivatives, only 2, say $\dd_\pm \equiv \dd_{+ \dot\pm}$ are $\frac{1}{16}$-BPS.
So any numbers of both derivatives can act on $\phi^m, \psi_m, \lambda_\alpha$ and $f$.
As all four types of fields are free fields, they all satisfy their own equations of motion.
However, only gaugino equation of motion is $\frac{1}{16}$-BPS,
in that other equations of motion involve derivatives other than the two allowed.
The gaugino equation of motion is (temporarily reviving the dot for the right-handed spinor index)
\be
\dd^{\alpha \dot\alpha} \lambda_{\dot\alpha} = 0~,
\ee
and for counting purposes it is the most convenient to think of the equation of motion itself
as a ghost field with weights as displayed in Table \ref{tab:fvm} that counts negatively.
Note that each field transforms as adjoint in the gauge group,
which we now take to be $\UU{N}$\footnote{For certain purposes it is preferable
to take $\SU{N}$ for the gauge group. The difference between the two groups is under control,
but it will not matter in these lectures.} where we shall take $N$\footnote{We use normal $N$
for the gauge group parameter, calligraphic $\cN = 4$ for the number of supersymmetries.}
to be large.

\renewcommand{\arraystretch}{1.2}
\renewcommand\tabcolsep{5pt}
\begin{table}\catcode`\-=12
\begin{center}
\begin{tabular}{| c | c | c | c c c c c | c c c c c |}
\hline
& Bosonic Rep. & $\D$ & $j$ & $\bar{j}$ & $R_1$ & $R_2$ & $R_3$ &
$J_1$ & $J_2$ & $Q_1$ & $Q_2$ & $Q_3$ \\
\hline
\hline
\multirow{9}{*}{Free fields} & \multirow{3}{*}{$\phi^m \subset [0;0]^{[0,1,0]}_1$}
   & 1 & 0 & 0 & 0 & 1 & 0 & 0 & 0 & 1 & 0 & 0 \\
& & 1 & 0 & 0 & 1 & $-1$ & 1 & 0 & 0 & 0 & 1 & 0 \\
& & 1 & 0 & 0 & 1 & 0 & $-1$ & 0 & 0 & 0 & 0 & 1 \\
\cline{2-13}
& \multirow{3}{*}{$\psi_m \subset [1;0]^{[0,0,1]}_\frac32$} & $\frac32$ & 1 & 0 & 0 & 0 & 1 &
$\frac12$ & $\frac12$ & $\frac12$ & $\frac12$ & $-\frac12$ \\
& & $\frac32$ & 1 & 0 & 0 & 1 & $-1$ &
$\frac12$ & $\frac12$ & $\frac12$ & $-\frac12$ & $\frac12$ \\
& & $\frac32$ & 1 & 0 & 1 & $-1$ & 0 &
$\frac12$ & $\frac12$ & $-\frac12$ & $\frac12$ & $\frac12$ \\
\cline{2-13}
& \multirow{2}{*}{$\lambda_\alpha \subset [0;1]^{[1,0,0]}_\frac32$} & $\frac32$ & 0 & 1 & 1 & 0 & 0 &
$\frac12$ & $-\frac12$ & $\frac12$ & $\frac12$ & $\frac12$ \\
& & $\frac32$ & 0 & $-1$ & 1 & 0 & 0 &
$-\frac12$ & $\frac12$ & $\frac12$ & $\frac12$ & $\frac12$ \\
\cline{2-13}
& $f \subset [2;0]^{[0,0,0]}_2$ & 2 & 2 & 0 & 0 & 0 & 0 &
1 & 1 &0 & 0 & 0 \\
\hline
\hline
Eq. of motion & $\dd^{\alpha \dot\alpha} \lambda_{\dot\alpha}\subset[1;0]^{[1,0,0]}_\frac52$ & $\frac52$ & 1 & 0 & 1 & 0 & 0 &
$\frac12$ & $\frac12$ & $\frac12$ & $\frac12$ & $\frac12$ \\
\hline
\hline
\multirow{2}{*}{Derivatives} & \multirow{2}{*}{$\dd_\alpha \subset [1;1]^{[0,0,0]}_1$} & 1 & 1 & 1 & 0 & 0 & 0 & 1 & 0 & 0 & 0 & 0 \\
& & 1 & 1 & $-1$ & 0 & 0 & 0 & 0 & 1 & 0 & 0 & 0 \\
\hline
\end{tabular}
\caption{\label{tab:fvm} $\frac{1}{16}$-BPS components in the free vector multiplet
$B_1 \bar{B}_1 [0;0]^{[0,1,0]}_1$. The first $9$ rows are the components of free fields that satisfy
the BPS condition. Below the first double horizontal lines is an equation of motion that effectively
removes one of the $9$. The last two rows are derivatives that act on the $9-1=8$ operators,
and so create $8$ towers of single particle operators.}
\end{center}
\end{table}

In the free Yang-Mills theory, each of the fields described in Table \ref{tab:fvm},
including all (infinitely many) possible derivatives, is a mode waiting to be excited.
The quantum number of an excited state is simply a sum over that of all excited modes.
Thus, there are an infinite number of bosonic and fermionic harmonic oscillators.
For example, the first component of the scalar $\phi^1$ alone,
with charges $(J_1,J_2,Q_1,Q_2,Q_3) = (0,0,1,0,0)$,
leads to an infinite number of harmonic oscillators by derivatives that add a unit of either $J_1$ or $J_2$.
The single particle partition function from this component alone, would be
\be\label{sppf-example}
z_B = \frac{x^2}{(1-p^2)(1-q^2)}~,
\ee
and the partition function from these excitations will be $Z = \PE{[z_B]}$.

However, we need to take care of the gauge group before counting.
For example, the first component of the scalar $\phi^1$ that we just considered,
is secretly a collection of $N^2$ gauge modes, $(\phi^1)^i_j$,
where $i,j = 1, \cdots, N$ together represent the gauge adjoint indices.\footnote{For the $\SU{N}$
gauge group instead of $\UU{N}$, it needs to be traceless,
i.e. the contraction $(\phi^1)^i_i = 0$.}
So every field in Table \ref{tab:fvm} carries $N$ additional `gauge charges'
with respect to the $N$ Cartans of $\UU{N}$,
the partition function depends on $N$ additional fugacities,\footnote{The $N-1$ Cartans
of $\SU{N}$ and the $\UU{1}$ charge naturally combine to $N$ charges of $\UU{N}$.}
and the single particle partition function \eqref{sppf-example} needs to be multiplied by
the {\bf character} of the adjoint representation:\footnote{The character is basically
a finite dimensional partition function for an irrep.}
\be\label{adj-char}
\chi_{\rm adj.}(\alpha_i) = \sum_{i,j=1}^N e^{i(\alpha_i - \alpha_j)}~. 
\ee
But the gauge charges are unphysical. After having obtained the partition function
depending on both physical and unphysical (gauge) fugacities, we must project it
onto gauge singlets to obtain the partition function over physical (gauge-invariant) states/operators.
The projection can be done by integrating over the gauge fugacities
(here, the chemical potentials $\alpha_i$) with a {\bf Haar measure}.

We use the definition \eqref{def-Z} for the index, which contains the $(-1)^F$ factor explicitly
so that it is generated by a direct Plethystic exponentiation of the single particle index $z_B-z_F$.
Thus, the index for the 4d $\cN=4$ SYM, with $\UU{N}$ gauge group, is given by
\be\label{The-Index-0}
Z(x,y,z,p,q) = \int [dU] \cdot \PEb{(z_B-z_F) \cdot \chi_{\rm adj.}(\alpha_i)}~.
\ee
Here, $z_B$ and $z_F$, both functions of $(x,y,z,p,q)$, are the single particle partition functions
that can be read directly from Table \ref{tab:fvm}:
\bea\label{zBandzF}
z_B &=& \frac{x^2+y^2+z^2+p^2q^2}{(1-p^2)(1-q^2)}~, \nn\\
z_F &=& \frac{xyzpq \left( x^{-2} + y^{-2} + z^{-2} + p^{-2} + q^{-2} - 1 \right)}{(1-p^2)(1-q^2)}~, \nn\\
f ~\equiv~ z_B-z_F &=& 1 - \frac{(1-x^2)(1-y^2)(1-z^2)}{(1-p^2)(1-q^2)}~,
\eea
where we used $xyz=pq$ in writing the single particle index $f \equiv z_B-z_F$.
The gauge adjoint character $\chi_{\rm adj.}(\alpha_i)$ is as defined in \eqref{adj-char},
and we integrate the gauge chemical potentials\footnote{Because $e^{i\alpha_i}$ live on the unit circle,
they are often called the gauge holonomies.} over the Haar measure:
(we abbreviate $\alpha_{ij} \equiv \alpha_i - \alpha_j$)
\bea
\int [dU] &=& \frac{1}{N!} \int_0^{2\pi} \left[ \prod_{i=1}^N \frac{d\alpha_i}{2\pi} \right]
\left[ \prod_{i \neq j} (1-e^{i\alpha_{ij}}) \right] \nn\\
&=& \frac{1}{N!} \int_0^{2\pi} \left[ \prod_{i=1}^N \frac{d\alpha_i}{2\pi} \right]
\PEb{- \chi_{\rm adj.}(\alpha_i) + N}~.
\eea
All pieces combine elegantly into\footnote{Haar measure should multiply
factors $(1-e^{i\alpha_{ij}})$ only over $i \neq j$,
whereas the field enumeration part multiplies $f$ with full $\chi_{\rm adj.}$
that involves $\sum_{i,j}$.
$N$ inside the exponent compensates for this discrepancy.
\label{footnote:+N}}
\be\label{The-Index}
Z(x,y,z,p,q) = \frac{1}{N!} \int_0^{2\pi} \left[ \prod_{i=1}^N \frac{d\alpha_i}{2\pi} \right]
\PEb{- \frac{(1-x^2)(1-y^2)(1-z^2)}{(1-p^2)(1-q^2)} \cdot \chi_{\rm adj.}(\alpha_i) + N}~.
\ee

For large $N$, it does not sound like a good idea to perform $N$ integrals in \eqref{The-Index}.
The path taken in \cite{Kinney:2005ej} was to convert the large number $N$
of variables $\alpha_i$ into a continuous distribution $\rho(\alpha)$,
then thinking of the integral as a functional integral over $\rho(\alpha)$.\footnote{$\rho$
must satisfy certain sensible conditions such as $\int d\alpha \rho(\alpha) = 1$,
$\rho(0) = \rho(2\pi)$ and $\rho(\alpha) \geq 0$.}
The (plethystic) exponent scales as $N^2$ in large $N$, so the functional integral will be
overwhelmingly dominated by the configuration where the exponent is maximized.
This is the idea of saddle point approximation, which is a standard tool in large-$N$ matrix models,
see e.g. \cite{Gross:1980he,Wadia:1980cp,Jurkiewicz:1982iz,Aharony:2003sx}.

Also converting the plethystic to ordinary exponential using \eqref{PEasordinary},
we can write the path integral in terms of an effective action:\footnote{From here,
we drop the $N$ part discussed in footnote \ref{footnote:+N},
as its effect is subleading in large $N$.}
\bea
Z &=& \int [d\rho] e^{-S[\rho]}~, \nn\\
S[\rho] &=& \sum_{n=1}^\infty \sum_{i,j}^N
\left[ \frac1n (1-f(x^n,y^n,z^n,p^n,q^n)) \cdot e^{in\alpha_{ij}} \right] \nn\\
&=& N^2 \cdot \sum_{n=1}^\infty \int d\alpha_i d\alpha_j \rho(\alpha_i) \rho(\alpha_j)
\left[ \frac1n (1-f(x^n,y^n,z^n,p^n,q^n)) \cdot e^{in \alpha_{ij}} \right] \nn\\
&=& N^2 \cdot \sum_{n=1}^\infty 
\left[ \frac1n (1-f(x^n,y^n,z^n,p^n,q^n)) \cdot |\rho_n|^2 \right]~.
\eea
For the second equality (for $S[\rho]$) we converted
\be
\frac{1}{N} \sum_i g(\alpha_i) ~\to~ \int d\alpha \rho(\alpha) g(\alpha)~,
\ee
and for the last equality we defined discrete Fourier modes of the periodic function $\rho$
\be
\rho_n \equiv \int d\alpha \rho(\alpha) e^{i n \alpha}~.
\ee

For convergence of the partition function or the index defined as in \eqref{def-Z},
we need each of $(x,y,z,p,q)$ to satisfy $|x| < 1$ and so on,
because the corresponding quantum numbers of states in the Hilbert space can grow unbounded.
It follows that for every $n$,
\be
1-f(x^n,y^n,z^n,p^n,q^n) = \frac{(1-x^{2n})(1-y^{2n})(1-z^{2n})}{(1-p^{2n})(1-q^{2n})}
\ee
is positive.
Then the saddle where the effective action $S[\rho]$ is minimized, is obviously when
all the Fourier modes ($n \geq 1$) vanish, which is only possible when $\rho$ is constant:
\be\label{confined-saddle}
\text{the saddle:}~\rho_1 = \rho_2 = \cdots = 0
\quad \Rightarrow \quad \rho(\alpha) = \frac{1}{2\pi}~.
\ee
The effective action evaluated at this saddle is clearly $S_0 [\rho] = 0$,
so we do not obtain any \emph{classical} contribution to the index in the saddle point approximation.
In general, the uniform gauge holonomy distribution is a hallmark of {\bf confined} saddles.

Then the leading contribution to the index should be the one-loop determinants.
That is, the exponent of the functional integral is extremely ($\sim N^2$) steep with exactly zero extremum,
so its value will be well approximated by a Gaussian integral around the small part around the extremum.
Performing the Gaussian integral for each complex mode $\rho_n$, we arrive at
\be\label{index-weak}
Z(x,y,z,p,q) = \prod_{n=1}^\infty \frac{1}{1 - f(x^n,y^n,z^n,p^n,q^n)}
\ee
This is the result of Section 4.1 of \cite{Kinney:2005ej}.

At the time, it was a disappointing result in that it does not account for the black hole entropy.
It would require turning the grand-canonical partition function into a microcanonical one
to obtain the black hole entropy as the number of microstates given charges,
but the fact that the index does not scale as $e^{\# N^2}$, is already a sign of mismatch.
It is now understood in what sense this result \eqref{index-weak} was limited;
for a correct transformation into the microcanonical entropy,
one should have considered the index as an analytic function of complex fugacities.
Note that the positivity of $1 - f(x^n,y^n,z^n,p^n,q^n)$ manifestly relied on the fugacities being real.

While we will be pursuing this issue in the following subsections,
there is still valuable information we can extract from \eqref{index-weak}.
Let's massage \eqref{index-weak} into a Plethystic exponential:\footnote{We might say
that we take the Plethystic logarithm of $Z$.}
\bea\label{KMMR-index}
Z(x,y,z,p,q) &=& \prod_{n=1}^\infty \frac{(1-p^{2n})(1-q^{2n})}{(1-x^{2n})(1-y^{2n})(1-z^{2n})} \nn\\
&=& \PE{\sum_{n=1}^\infty \left[ x^{2n} + y^{2n} + z^{2n} - p^{2n} - q^{2n} \right]} \nn\\
&=& \PEb{ \frac{x^{2}}{1-x^{2}} + \frac{y^{2}}{1-y^{2}} + \frac{z^{2}}{1-z^{2}}
- \frac{p^{2}}{1-p^{2}} - \frac{q^{2}}{1-q^{2}}}~.
\eea
Then we put this aside for a while, and turn to the strongly coupled regime of the Yang-Mills theory,
where the index must stay the same.

In the strongly coupled regime, field theory observables cannot be reliably computed.
What we can do instead is to turn to the holographic dual, the type IIB theory on AdS$_5 \times S^5$.
With strong ('t Hooft) coupling, the strings decouple and only the massless 10d gravity multiplet survives.
Expanding the 10d fields into $S^5$ spherical harmonics \cite{Gunaydin:1984fk,Kim:1985ez},
we obtain modes with $\D = n$ (related to mass in AdS$_5$ gravity)
and representation $[0,n,0]$ in the $\SO{6}$ isometry of the $S^5$.
These modes are naturally dual to CFT multiplets $B_1 \overline{B}_1 [0;0]_n^{[0 \, n \, 0]}$ ($n \geq 1$)
of $\psu{2,2|4}$.

In the large $N$ limit, $G_5 \sim \frac{1}{N^2}$ is small, so we neglect interactions between these
{\bf AdS$_5$ supergraviton} particles.
The contents of the $B_1 \overline{B}_1 [0;0]_n^{[0 \, n \, 0]}$ multiplets freely generate
the graviton spectrum, so we can construct the single particle index in an analogous way
to how we wrote \eqref{zBandzF} by reading Table \ref{tab:fvm}.
For the $\frac{1}{16}$-BPS supergraviton spectrum, we take the $\frac{1}{16}$-BPS contents
of $B_1 \overline{B}_1 [0;0]_n^{[0 \, n \, 0]}$ for each $n$,
which constitute a multiplet (called $S_n$ in \cite{Kinney:2005ej}) of the commuting subalgebra
$\psu{1,2|3}$ that share the same primary $[0;0]_n^{[0 \, n \, 0]}$.
So we would write down the contents of the multiplet $S_n$ for each $n$,
as we did in Table \ref{tab:fvm} for $n=1$,
then convert the table into the single particle index as we did in \eqref{zBandzF}.

The multiplet structure for $n \geq 2$ is generic, only $n=1$ was special,
so this only involves a finite amount of work.
The single particle index from contents of $\oplus_k S_k$ evaluates to\footnote{
Here, we are including the $n=1$ contribution.
It should be excluded for the $\SU{N}$ instead of $\UU{N}$ gauge group.
Accordingly, these modes are pure gauges and decouple in AdS$_5$ supergravity.}
\be\label{KMMR-grav}
(z_B-z_F)_{\rm grav.} =
\frac{x^{2}}{1-x^{2}} + \frac{y^{2}}{1-y^{2}} + \frac{z^{2}}{1-z^{2}}
- \frac{p^{2}}{1-p^{2}} - \frac{q^{2}}{1-q^{2}}~,
\ee
whose Plethystic exponential gives the full index.

To wrap up this subsection, the index \eqref{index-weak} computed from the weakly coupled SYM
in the large $N$ limit and assuming that the fugacities are real,
corresponds precisely to the supergraviton spectrum in the dual AdS$_5$ supergravity
which adds up to (PE of) \eqref{KMMR-grav}.

\subsection{Computing the Index -- Part II}

A few years after \cite{Kinney:2005ej}, another useful tool in supersymmetric field theories
was developed and began to be utilized, namely supersymmetric localization,
\cite{Pestun:2007rz,Kapustin:2009kz,Jafferis:2010un} and see \cite{Pestun:2016zxk} for a review.
It enabled exact computation of certain supersymmetric observables in a variety of
supersymmetric field theories.
Among others, the topologically twisted index of 3d SCFT's has been invented \cite{Benini:2015noa}
and used to bring success to microscopic accounting of AdS$_4$ black hole entropy
\cite{Benini:2015eyy,Benini:2016rke}.
Based on observations in this program, \cite{Hosseini:2017mds} proposed a deceptively simple
`entropy function', a form of the index that would successfully lead to the AdS$_5$ black hole entropy.
Actual derivation of the proposed entropy function is usually attributed to three groups
\cite{Cabo-Bizet:2018ehj,Choi:2018hmj,Benini:2018ywd}.
The three take their own approach and have their own limitations.
\cite{Cabo-Bizet:2018ehj} makes sense of the complex
chemical potentials in the supergravity point of view and derives the index from the on-shell action
for the gravity path integral.
\cite{Choi:2018hmj} derives the proposed entropy function from the weakly coupled SYM that we
have just studied, in the Cardy-like limit corresponding to the AdS$_5$ black holes with large charges.
\cite{Benini:2018ywd} used a Bethe Ansatz formulation to compute the large-$N$ index for two equal 
angular momenta with certain assumptions,
whose successful entropy matching extends down to some finite charges.
These results were further supplemented and complemented in various directions,
e.g. \cite{Honda:2019cio,ArabiArdehali:2019tdm,Kim:2019yrz,Cabo-Bizet:2019osg,
Larsen:2019oll,Murthy:2020scj,Agarwal:2020zwm,GonzalezLezcano:2020yeb,
Choi:2021lbk,Colombo:2021kbb,Choi:2021rxi,Aharony:2024ntg}.
In this subsection, we review the original computation of \cite{Choi:2018hmj},
which provides the shortest path to the entropy from the index.

\eqref{The-Index} is a correct formula for the index regardless. Let us restart from there.
We first rewrite the Plethystic exponential there using the ordinary one,
\be\label{cardy-1}
\PEb{- \frac{(1-x^2)(1-y^2)(1-z^2)}{(1-p^2)(1-q^2)} \cdot \chi_{\rm adj.}(\alpha_i)}
= \exp{} \sum_{n=1}^\infty \sum_{i,j}
\left[ - \frac{e^{in\alpha_{ij}}}{n} \frac{(1-x^{2n})(1-y^{2n})(1-z^{2n})}{(1-p^{2n})(1-q^{2n})} \right]~.
\ee
This frees us from the ring variable dependence discussed in footnote \ref{footnote:PEvariable},
so we may substitute $p \to -p$. This does not change anything in \eqref{cardy-1},
however we are back to the original definition of the index \eqref{def-Z6var}
that had the $(-1)^F$ sign implicitly between the fugacities:
\be\label{def-Z2}
Z(x,y,z,p,q) = \trb{x^{2Q_1} y^{2Q_2} z^{2Q_3} p^{2J_1} q^{2J_2}}~,
\quad \text{subject to} \quad \frac{xyz}{pq} = -1~.
\ee
Using the last relation, we further rewrite \eqref{cardy-1} as
\bea\label{cardy-2}
&=& \exp{} \sum_{n=1}^\infty \sum_{i,j}
\left[ - \frac{e^{in\alpha_{ij}}}{n} \cdot \left( \frac{xyz}{pq} \right)^n \cdot
\frac{(x^{-n}-x^{n})(y^{-n}-y^{n})(z^{-n}-z^{n})}{(p^{-n} - p^{n})(q^{-n}-q^{n})} \right] \nn\\
&=& \exp{} \sum_{n=1}^\infty \sum_{i,j}
\left[ - \frac{e^{in\alpha_{ij}}}{n} \cdot ( -1)^n \cdot
\frac{(x^{-n}-x^{n})(y^{-n}-y^{n})(z^{-n}-z^{n})}{(p^{-n} - p^{n})(q^{-n}-q^{n})} \right]~.
\eea

From here, let us take the limit where $p,q \to 1$.
It means that states with higher $J_1$ and $J_2$ are weakly damped in \eqref{def-Z2},
making the grand canonical partition function relevant to the large charge regime.
It is similar to the high temperature limit of ordinary partition function by taking $\beta \to 0$,
except that $J_{1,2}$ are not exactly energies. This limit is called the {\bf Cardy limit}
borrowing the name from a similar limit of 2d CFT partition functions \cite{Cardy:1986ie}.
For taking this limit, it is convenient to convert to chemical potentials as opposed to the fugacities:
\be
p = e^{-\w_1/2}~,~~
q = e^{-\w_2/2}~,~~
x = e^{-\g_1/2}~,~~
y = e^{-\g_2/2}~,~~
z = e^{-\g_3/2}~,
\ee
in terms of which the constraint $\frac{xyz}{pq} = -1$ is expressed as
\be\label{pot-relation}
\g_1 + \g_2 + \g_3 - \w_1 - \w_2 = 2 \pi i \quad ({\rm mod}~4\pi i)~.
\ee
The index is manifestly invariant under shift of any of the potentials by $4\pi i$,
because we carefully avoided fractional powers of $(x,y,z,p,q)$.
Cardy limit corresponds to\footnote{More generally, $\w_1 \to 2\pi i k_1$ and
$\w_2 \to 2\pi i k_2$ for any integers $k_{1,2}$ should be counted as the same limit.
If $k_1 + k_2$ is even, the small parameters $\w_{1,2} - 2\pi i k_{1,2}$ play the role of $\w_{1,2}$
in all arguments to follow.
If $k_1 + k_2$ is odd, that produces an extra $(-1)^n$ in the exponent,
which can be cancelled by also shifting all three $\g$'s by $2\pi i$ in all arguments to follow.}
\be
\text{Cardy:}~~~|\w_1|, \, |\w_2| \to 0~,
\ee
which allows us to approximate $p^{-n} - p^n = n \w_1$, $q^{-n} - q^n = n \w_2$.\footnote{This
approximation is valid only for not-so-large $n$ where $n|\w| \ll 1$. See \cite{Choi:2018hmj}
for a more careful argument on how such large $n$'s are negligible anyway.}
This approximation, along with replacing $x,y,z$ by $\gamma$'s, transforms \eqref{cardy-2} into
\bea\label{cardy-3}
&=& \exp{} \sum_{n=1}^\infty \sum_{i,j}
\left[ - \frac{e^{in\alpha_{ij}}}{n^3 \w_1 \w_2} \cdot ( -1)^n \cdot
\sum_{s_{1,2,3} = \pm} s_1s_2s_3 e^{\frac{n}{2} (s_1 \g_1 + s_2 \g_2 + s_3 \g_3)} \right] \nn\\
&=& \exp{} \sum_{n=1}^\infty \sum_{i,j} \sum_{s_{1,2,3} = \pm}
\left[ - \frac{s_1s_2s_3}{n^3 \w_1 \w_2} \cdot
\left( -e^{i\alpha_{ij} + \frac12 \vec{s} \cdot \vec{\g}}\right)^n \right] \nn\\
&=& \exp \sum_{i,j} \sum_{s_{1,2,3} = \pm}
\left[ - \frac{s_1s_2s_3}{\w_1 \w_2} \cdot
\Li_3{\left( -e^{i\alpha_{ij} + \frac12 \vec{s} \cdot \vec{\g}}\right)} \right]~.
\eea
We introduced a sum over three signs $s_{1,2,3}$ to represent the 8 terms in
$(x^{-n}-x^{n})(y^{-n}-y^{n})(z^{-n}-z^{n})$,
and abbreviated $\vec{s} \cdot \vec{\g} \equiv s_1 \g_1 + s_2 \g_2 + s_3 \g_3$.
For the last expression, we introduced the {\bf polylogarithm}.
A polylogarithm can be understood as a generalization of $\log{(1-z)}$, in that
\bea
- \log{(1-z)} = \sum_{n=1}^\infty \frac{z^n}{n}~, \qquad
\Li_k{(z)} = \sum_{n=1}^\infty \frac{z^n}{n^k}~.
\eea
The series definition is valid for $|z| < 1$ (for any complex $k$)
but it can be analytically continued to all $z \in \mathbb{C}$.
Polylog inherits the branch cut of $\log{(1-z)}$ on the $z \geq 1$ part of the real axis,
and it is clear from definition that
\be
\frac{d}{dz} \Li_k{(e^z)} = \Li_{k-1}{(e^z)}~.
\ee

Now, recall that \eqref{cardy-3} started from the integrand of \eqref{The-Index},
to be integrated over $N$ gauge holonomies $\alpha_i$.
In a similar saddle point spirit to before, as the exponent in \eqref{cardy-3} generically scales as $N^2$
(because of the double sum $\sum_{i,j}$),
we should find an extremum of the exponent with respect to $\alpha_i$.
Differentiating the exponent in the last expression of \eqref{cardy-3} by $\alpha_k$, we get
\be
\sum_{j} \sum_{s_{1,2,3} = \pm}
\left[ - \frac{s_1s_2s_3}{\w_1 \w_2} \cdot i \cdot 
\left( \Li_2{\left( -e^{i\alpha_{kj} + \frac12 \vec{s} \cdot \vec{\g}}\right)} 
- \Li_2{\left( -e^{i\alpha_{jk} + \frac12 \vec{s} \cdot \vec{\g}}\right)}  \right) \right]~.
\ee
The two $\Li_2$ terms arise because the derivative can act either on the $\alpha_i$ or $\alpha_j$
part of $\alpha_{ij} = \alpha_i - \alpha_j$.
We see a very simple way that the derivative vanishes. Namely,
\be
\alpha_{ij} = 0 \quad \Leftrightarrow \quad
\alpha_1 = \cdots = \alpha_N~.
\ee
The delta function distribution, in the opposite extreme of the uniform distribution \eqref{confined-saddle},
is a hallmark of {\bf deconfined} saddles.
Whether this local saddle is indeed a global one,
or if there could be other (possibly more dominant) saddles, is a complicated question. 
We simply assume the dominance of this saddle, following \cite{DiPietro:2014bca,Choi:2018hmj}.

The next step is to evaluate the exponent in the saddle assumed,
leading to the classical, leading contribution in saddle point approximation.
An identity satisfied by a polylog of order $k=3$, is
\be\label{Li3-identity}
\Li_3{(-e^x)} - \Li_3{(-e^{-x})} = - \frac{x^3}{6} - \frac{\pi^2 x}{6}~.
\ee
The identity is valid provided we take the principal branch for $x$: $-\pi < {\rm Im}(x) < \pi$.
When ${\rm Im}(x) = \pm \pi$, either of the two $\Li_3$ on the LHS sits on its branch cut.
We use this identity to rewrite \eqref{cardy-3}, at the deconfined saddle $\alpha_{ij} = 0$,
in its final form.
Note that by assuming the saddle, the sum $\sum_{i,j}$ becomes a simple factor $N^2$.
\bea\label{cardy-4}
&=& \exp N^2 \sum_{\substack{s_{1,2,3} = \pm \\ s_1s_2s_3 = +} }
\left[ - \frac{1}{\w_1 \w_2} \cdot \left(
\Li_3{\left( -e^{\frac12 \vec{s} \cdot \vec{\g}}\right)} -
\Li_3{\left( -e^{- \frac12 \vec{s} \cdot \vec{\g}}\right)}
\right) \right] \nn\\
&=& \exp N^2 \sum_{\substack{s_{1,2,3} = \pm \\ s_1s_2s_3 = +} }
\left[ - \frac{1}{\w_1 \w_2} \cdot \left(
- \frac16 \left( \frac12 \vec{s} \cdot \vec{\g} \right)^3
- \frac{\pi^2}{6} \left( \frac12 \vec{s} \cdot \vec{\g} \right)
\right) \right] \nn\\
&=& \exp N^2 \sum_{\substack{s_{1,2,3} = \pm \\ s_1s_2s_3 = +} }
\left[ \frac{1}{\w_1 \w_2} \cdot \left(
\frac{1}{48} \left( \vec{s} \cdot \vec{\g} \right)^3
+ \frac{\pi^2}{12} \left( \vec{s} \cdot \vec{\g} \right) \right) \right]~.
\eea
We first separated the sum over three signs into two parts,
according to whether the product $s_1s_2s_3$ is $\pm 1$.
For the second line we assumed that
\be\label{Im-assume}
-\pi < {\rm Im}\left( \frac12 \vec{s} \cdot \vec{\g} \right) < \pi
\ee
for all choices of $s_{1,2,3}$, to use the identity \eqref{Li3-identity}.
This is not a trivial assumption at all. In fact, from \eqref{pot-relation}
and in the Cardy limit $|\w_{1,2}| \to 0$, we immediately see that
${\rm Im}\, \frac12 (\g_1 + \g_2 + \g_3) = \pi + {\rm Im}\, \frac12 (\w_1 + \w_2) \approx \pi$
(mod $2\pi$). For example, if $\omega_{1,2}$ are such that
${\rm Im}\, \frac12 (\g_1 + \g_2 + \g_3)$ is slightly above $\pi$,
we should shift one of the $\g$'s by $-4 \pi i$ to bring it slightly above $-\pi$.
We assume that, by appropriate such shifts, \eqref{Im-assume} has been fulfilled.

Finally, the sum over 4 possible sign choices is such that
\bea
\sum_{\substack{s_{1,2,3} = \pm \\ s_1s_2s_3 = +} } \vec{s} \cdot \vec{\g} &=& 0~, \nn\\
\sum_{\substack{s_{1,2,3} = \pm \\ s_1s_2s_3 = +} } \left( \vec{s} \cdot \vec{\g} \right)^3 &=& 24 \g_1\g_2\g_3~,
\eea
so we arrive at
\bea\label{cardy-final}
Z &=& \expb{\frac{N^2}{2} \frac{\g_1\g_2\g_3}{\w_1 \w_2}}~.
\eea
This form of partition function is universal for many field theories dual to supersymmetric,
electrically charged and rotating AdS black holes across dimensions.
The $\log{Z}$ goes as $\frac{\sqrt{\g_1\g_2\g_3\g_4}}{\w_1}$ for AdS$_4 \times S^7$ \cite{Choi:2018fdc,Choi:2019zpz},
$\frac{(\g_1 \g_2)^2}{\w_1\w_2\w_3}$ for AdS$_7 \times S^4$ \cite{Hosseini:2018dob,Choi:2018hmj},
$\frac{(\g_1 \g_2)^{\frac32}}{\w_1\w_2}$ for AdS$_6 \times_{W} S^4$ \cite{Choi:2018fdc,Choi:2019miv},
and $\frac{\g_1\g_2}{\w_1}$ for AdS$_3 \times S^3$ \cite{Larsen:2021wnu}.
See also \cite{Bobev:2015kza} for how these functions arose earlier as anomaly polynomials.

Now, let's see how this formula leads to the AdS$_5$ black hole entropy.

\subsection{AdS$_5$ Black Hole Entropy}

What we have computed in \eqref{cardy-final} is a {\bf grand canonical partition function};
it is a partition function as a function of \emph{chemical potentials} (that are subject to one relation, but still).
On the other hand, the entropy refers to the number of microstates for given \emph{charges}.
Thus, we need to convert the grand canonical to the microcanonical ensemble.

Take for example a simple system with a single quantized charge $j$,
suppose $d(j)$ is the microcanonical degeneracy at each $j$.
A canonical partition function in terms of the microcanonical degeneracies is
\be
Z(q) = \sum_{j=0}^\infty d(j) \, q^j~.
\ee
Going the other direction, i.e. to extract $d(j)$ at a specific $j$ from $Z(q)$, one can perform an inverse Laplace transform
which is a contour integral
\be\label{inverseLaplace}
d(j) = \oint \frac{dq}{2\pi i q} Z(q) q^{-j}
= \frac{1}{2\pi i} \int_{-\pi i}^{\pi i} d\w \expb{\log{Z(e^{-\w})} + \w j}~,
\ee
where we used both the fugacity and the chemical potential, $q = e^{-\w}$.
Treating the integral once again with saddle point approximation, as the exponent scales as $N^2$,
we would extremize $\log Z + \omega j$ for given $j$, with respect to $\omega$,
and evaluate its extremal value.\footnote{This saddle point approximated version is known as
the Legendre transform.}

In our problem, we are using the definition \eqref{def-Z2} of the index:
\be\label{def-Z2-rep}
Z = \tr{\expb{-\g_I Q_I - \w_a J_a}}~,
\quad \text{subject to} \quad
\g_1 + \g_2 + \g_3 - \w_1 - \w_2 = 2 \pi i~, \quad ({\rm mod}~4\pi i)
\ee
so the `entropy function' we need to maximize is
\be\label{entropy-fn}
S_\pm \equiv \log{Z} + \g_I Q_I + \w_a J_a + \La \left( \g_1 + \g_2 + \g_3 - \w_1 - \w_2 \pm 2 \pi i \right)~.
\ee
We introduced the Lagrange multiplier $\La$ for the constraint, which comes with a sign choice.

Recall $\log Z = \frac{N^2}{2} \frac{\g_1\g_2\g_3}{\w_1 \w_2}$.
The entropy function \eqref{entropy-fn} is homogeneous with degree 1 in the five potentials,
only except for the last term $\pm 2 \pi i \La$. That means
\be
\left( \g_I \frac{d}{d\g_I} + \w_a \frac{d}{d\w_a} \right) (S_\pm \mp 2\pi i \La)
= S_\pm \mp 2\pi i \La~,
\ee
but the LHS vanishes at the extremum of $S_\pm$. So,
\be
S_\pm = \pm 2 \pi i \La~.
\ee
The extremization equations give
\bea\label{cubicforLa}
0 &=& \frac{d}{d\g_I} S_\pm ~=~
\frac{N^2}{2} \frac{\g_1\g_2\g_3}{\w_1 \w_2} \cdot \frac{1}{\g_I} +(Q_I + \La)~, \nn\\
0 &=& \frac{d}{d\w_a} S_\pm ~=~
- \frac{N^2}{2} \frac{\g_1\g_2\g_3}{\w_1 \w_2} \cdot \frac{1}{\w_a} +(J_a - \La)~, \nn\\
\Rightarrow \quad 0 &=& \prod_I \, (Q_I + \La) + \frac{N^2}{2} \prod_a \, (J_a - \La)~.
\eea
The last equation is a cubic equation on $\La$, so given the charges
there should be 3 solutions, in general complex, for $\La$.

Recall that supersymmetric AdS$_5$ black holes, whose entropy we are trying to account for,
are known only when the five charges satisfy a non-linear constraint \eqref{5dcc}
\cite{Kim:2006he,Choi:2018hmj,Larsen:2019oll}
\be\label{5dcc-rep}
\left( Q_1Q_2Q_3 + \frac{N^2}{2}J_1J_2 \right)
- \left( Q_1+Q_2+Q_3 + \frac{N^2}{2}\right)
\left( Q_1Q_2 + Q_2Q_3 + Q_3Q_1 - \frac{N^2}{2}(J_1+J_2) \right) = 0~.
\ee
Precisely under this constraint, the cubic equation \eqref{cubicforLa}
takes a form $(\La + p_1)(\La^2 + p_2) = 0$
with $p_1 = Q_1+Q_2+Q_3 + \frac{N^2}{2}$ and
$p_2 = Q_1Q_2 + Q_2Q_3 + Q_3Q_1 - \frac{N^2}{2}(J_1+J_2)$,
which manifestly has one real and two purely imaginary solutions
(assuming reasonably that charges are real)
\be
\La = - \left(Q_1+Q_2+Q_3 + \frac{N^2}{2} \right)~,~~
\pm i \sqrt{Q_1Q_2 + Q_2Q_3 + Q_3Q_1 - \frac{N^2}{2}(J_1+J_2)}~.
\ee
We have assumed $Q_1Q_2 + Q_2Q_3 + Q_3Q_1 - \frac{N^2}{2}(J_1+J_2) \geq 0$.
The black hole does not exist otherwise,
as the charge constraint \eqref{5dcc} cannot be satisfied.
Of these three, what gives the dominant contribution for the microscopic degeneracy
is the global maximum of $e^{S_\pm}$ (recall \eqref{inverseLaplace}),
namely the extremum with the largest ${\rm Re} \, S_\pm$,
equivalently with the largest $\mp {\rm Im} \, \La$. Thus,
\be\label{BHentropy-derived}
\log{|d(J_1,J_2,Q_1,Q_2,Q_3)|} = 2 \pi \sqrt{Q_1Q_2 + Q_2Q_3 + Q_3Q_1 - \frac{N^2}{2}(J_1+J_2)}~,
\ee
matching the supersymmetric AdS$_5$ black hole entropy \eqref{BHentropy}.
Take a moment to embrace the glory.

\subsection{What is Done and What is Not}\label{sec:donenot}

It should be emphasized that the index is a function of four fugacities, or chemical potentials.
Recall that it counts $\frac{1}{16}$-BPS states that saturate \eqref{u-bound},
thus satisfy $\D = J_1 + J_2 + Q_1 + Q_2 + Q_3$.
They are distributed all around the five-dimensional charge space, or rather, lattice given the quantization.
However, the index is not able to distinguish along one direction in the charge space.
Namely, along a straight line in the charge space in the direction of
$(J_1,J_2,Q_1,Q_2,Q_3) = \left( -\tfrac12, -\tfrac12, \tfrac12, \tfrac12, \tfrac12 \right)$
which are the charges carried by the supercharge $Q$ we chose to preserve,
the index always counts everything with same weight (but with alternating sign).
So it never tells you \emph{where} along that line.
This was the sacrifice we had to make to give the index its profound property, the coupling independence.

For this reason, the index is \emph{fundamentally incapable} of accounting for the black hole
charge constraint \eqref{5dcc-rep}.
Note that the charge constraint is precisely about where along the line;
only one point (or a few points given the non-linearity) along the line will satisfy the charge constraint.
It is a very curious coincidence that precisely on this charge constraint,
$\La$ has a pair of purely imaginary solutions and the entropy function $S_\pm = \pm 2 \pi i \La$
at those saddles becomes real.\footnote{See \cite{Larsen:2024fmp} for another coincidental
and curious way the charge constraint arises,
this time from a partition function that does detect the position along the $Q$-direction.}
In the early days, it was sometimes said that the charge constraint is `derived' this way,
but it is not true.

For one thing, there is no reason that the maximum of the entropy function should be real.
The saddle point approximation is based on the idea that the integral in
$d(j) = \frac{1}{2\pi i} \int_{-\pi i}^{\pi i} d\w \expb{S(\w)}$ is dominated by
where ${\rm Re} \, S(\w)$ and thus $|\expb{S(\w)}|$ is maximized (by far).
However, the complex phase of the integral evaluated from the saddle where
the magnitude of the integrand is maximized, is not simply\footnote{Even this is not so simple,
because it will be sensitive to its subleading $O(N^0)$ part.} ${\rm Im} \, S(\w)$.
Rather, it also depends on the phase of $d\w$, i.e. the direction of the steepest descent contour
of $\w$ that passes through the saddle $\w_\star$ where ${\rm Re} \, S(\w)$ is maximized.
Therefore, the degeneracy $d(j)$ being real is not so correlated with ${\rm Im} \, S(\w)$ vanishing
where its real part is maximized.
Instead, what makes $d(j)$ real is that wherever $|\expb{S(\w)}|$ is maximized, say $\w_\star$,
there should be a complex conjugate saddle.
Sum of both saddles' contribution will give \cite{Agarwal:2020zwm}
\be\label{conjugate-saddles}
d(j) \sim \expb{{\rm Re} \, S(\w_\star)} \cdot 2 \cos{\left({\rm Im} \, S(\w_\star) + \eta \right)}~,
\ee
where $\eta$ is an $O(1)$ number that contains phases I mentioned a few lines earlier.
This is why I deliberately included $S_\pm$ with both signs:
the conjugate saddle comes from the other sign.
The upshot is that the physical expectation that the entropy and the degeneracy would be real,
is derived from the presence of complex conjugate saddles for the saddle point approximation
for the Laplace transform;
not by manually imposing that the entropy function is real at the saddle.

We can take another viewpoint on the same issue.
Suppose performing the entropy extremization on an arbitrary set of five charges
$(J_1,J_2,Q_1,Q_2,Q_3)$. Unless the charges satisfy \eqref{5dcc-rep},
$\La$ will generally have three complex solutions 
leading to some complex saddle point values for $S_+$ and to the conjugate values for $S_-$.
Then, suppose repeating the procedure for slightly different charges in the $Q$ direction, namely
$(J_1,J_2,Q_1,Q_2,Q_3) + \left( -\tfrac12, -\tfrac12, \tfrac12, \tfrac12, \tfrac12 \right)$.
Putting the shifted values into \eqref{entropy-fn},
we see that we are now extremizing nothing other than
\be\label{entropy-fn-shifted}
S_\pm = \frac{N^2}{2} \frac{\g_1\g_2\g_3}{\w_1 \w_2}
+ \g_I Q_I + \w_a J_a + \left( \La + \frac12 \right) \left( \g_1 + \g_2 + \g_3 - \w_1 - \w_2 \pm 2 \pi i \right)
\mp \pi i~.
\ee
It is the same extremization problem as before; it does not change anything that $\La$,
which we extremize over, has shifted by a constant.
The last shift $\pi i$ flips the sign of the final result for $d(j)$,
which will come back if we make another step along the same direction.
Whether we try to obtain the microscopic degeneracies at some charges $(J_1,J_2,Q_1,Q_2,Q_3)$
that satisfy the charge constraint \eqref{5dcc-rep} or at anywhere else,
say $(J_1,J_2,Q_1,Q_2,Q_3) + n \left( -\tfrac12, -\tfrac12, \tfrac12, \tfrac12, \tfrac12 \right)$
on the straight line from that point towards the $Q$'s direction,
we are computing exactly the same quantity and we will indeed get the same answer.
That same answer is the total number of BPS states along that line, counted with alternating signs.
Therefore, the result \eqref{BHentropy-derived} for the black hole entropy should be taken
to be derived from the index \emph{up to} projection along the $Q$-direction.

In short, the index provides the number of bosonic BPS states minus the fermionic ones,
along a one-dimensional straight line in the 5d charge space.
That number turned out to agree with (exponential of) the entropy of a supergravity black hole
whose charges are somewhere on that line.
Whether the distribution of the actual BPS states along that line is in any way related to
the black hole's charges, is unknown.
We will come back to this point in Lecture \ref{sec:fortuity}.

\subsection{Finite $N$ and a Microcanonical Picture}\label{sec:microcanonical}

The derivation of the black hole entropy, both the Cardy limit derivation of the
partition function \eqref{cardy-final} and of the microcanonical entropy \eqref{BHentropy-derived},
relied on the large $N$ limit and saddle point approximations.
The index at finite $N$, however, provides insights complementary to what
large $N$ analytic results offer.
Especially, it will be a useful intermezzo to have our minds prepared for the upcoming lectures.

Once again we are back to \eqref{The-Index}, which is a correct and exact formula for the index
even for finite $N$:
\be\label{The-Index-rep}
Z(x,y,z,p,q) = \frac{1}{N!} \int_0^{2\pi} \left[ \prod_{i=1}^N \frac{d\alpha_i}{2\pi} \right]
\PEb{- \frac{(1-x^2)(1-y^2)(1-z^2)}{(1-p^2)(1-q^2)} \cdot \chi_{\rm adj.}(\alpha_i) + N}~.
\ee
For simplicity, we unrefine the five fugacities into one.
Recall that \eqref{The-Index} was based on the convention \eqref{def-Z},
so $\frac{xyz}{pq} = 1$. A natural unrefinement that respects this relation is
\be
x=y=z=t~, \qquad p=q=t^{\frac32}~.
\ee
This does not cause any fractional powers of $t$,
because if $2J_1$ conjugate to $p$ is odd, $2J_2$ conjugate to $q$ is also odd.
By this unrefinement, we are defining the index as 
\be\label{def-unrefZ}
Z(t) = \trb{(-1)^F t^j}~, \quad \text{where} \quad
j \equiv 2(Q_1+Q_2+Q_3)+3(J_1+J_2)~.
\ee
We just defined an overall combination of charges $j$ that we will use frequently later,
not to be confused with one of the old Dynkin labels.\footnote{Which won't be used any more.}
The formula \eqref{The-Index-rep} reduces to
\bea\label{index-series}
Z_N(t) &=& \frac{1}{N!} \int_0^{2\pi} \left[ \prod_{i=1}^N \frac{d\alpha_i}{2\pi} \right]
\PEb{- \frac{(1-t^2)^3}{(1-t^3)^2} \cdot \chi_{\rm adj.}(\alpha_i) + N} \nn\\
&=& \sum_{j=0}^\infty d_N(j) t^j~.
\eea
It can be put in a computer to obtain the index $Z_N$ at some finite value of $N$
as a series expansion in $t$, as \cite{Murthy:2020scj,Agarwal:2020zwm} did.

One crucial result is that the coefficients for any finite $N$ are identical to the corresponding
coefficients for any larger $N$, for $j \leq 2N+1$. That is,
\be
d_N(j) = d_{N+1} (j) = \cdots = d_\infty(j) \quad \text{if}~j \leq 2N+1~.
\ee
See Table \ref{tab:gravdncomp} below for specific coefficients for small values of $N$ and $j$.

\begin{table}[h!]
\centering
{\small
\begin{tabular}{|c|cccccccccccccccc|} 
\hline
$j$ & 2 & 3 & 4 & 5 & 6 & 7 & 8 & 9 & 10 & 11 & 12 & 13 & 14 & 15  & 16 & 17 \\ [0.5ex] 
 \hline  
 \hline  
 $d_2$ & \blue{3}& \blue{-2}& \blue{9}& \blue{-6}& {11}& {-6}& {9}& {14}& {-21}& {36}& {-17}& {-18}& {114}
	& {-194}& {258}& {-168}  \\ [0.5ex] 
\hline  
 $d_3$ & \blue{3}& \blue{-2}& \blue{9}& \blue{-6}& \blue{21}& \blue{-18}& {33}& {-22}& {36}& {6}
 	& {-19}& {90}& {-99}& {138}& {-9}& {-210}\\ [0.5ex] 
 \hline  
 $d_4$ & \blue{3}& \blue{-2}& \blue{9}& \blue{-6}& \blue{21}& \blue{-18}& \blue{48}& \blue{-42}& {78}& {-66}
 	& {107}& {-36}& {30}& {114}& {-165}& {390}  \\ [0.5ex] 
\hline  
 $d_5$  & \blue{3}& \blue{-2}& \blue{9}& \blue{-6}& \blue{21}& \blue{-18}& \blue{48}& \blue{-42}& \blue{99}
 	& \blue{-96}& {172}& {-156}& {252}& {-160}& {195}& {48} \\ [0.5ex] 
\hline
 $d_6$  & \blue{3}& \blue{-2}& \blue{9}& \blue{-6}& \blue{21}& \blue{-18}& \blue{48}& \blue{-42} & \blue{99}
 	& \blue{-96}& \blue{200}& \blue{-198}& {345}& {-340}& {540}& {-426} \\ [0.5ex] 
\hline
\hline
$d_\text{grav}$  & \blue{3}& \blue{-2}& \blue{9}& \blue{-6}& \blue{21}& \blue{-18}& \blue{48}& \blue{-42}& \blue{99}& \blue{-96}& \blue{200}& \blue{-198}& \blue{381}& \blue{-396}& \blue{711}& \blue{-750}  \\ [0.5ex] 
\hline
\end{tabular}
}
\caption{The $U(N)$ SYM index $d_N(j)$ equals $d_\infty (j)$ for $j < 2N+2$,
and then starts to differ. Brought from Table 1 of \cite{Murthy:2020scj}.}
\label{tab:gravdncomp}
\end{table}

\begin{figure}
\begin{center}
\includegraphics[height=0.17\textheight]{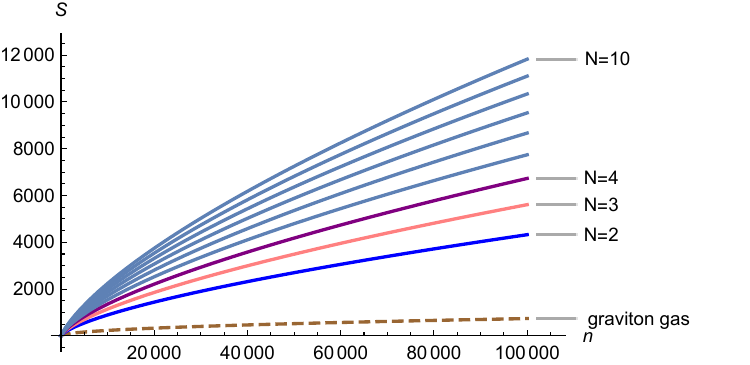} 
\includegraphics[height=0.17\textheight]{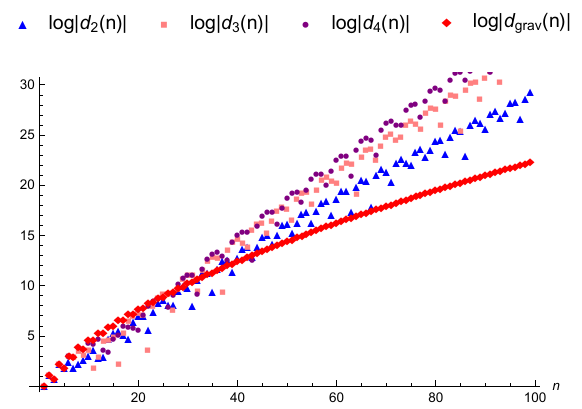}
\caption{\label{fig:Murthy} Coefficient growths of the gas of graviton index $Z_\infty$
and the finite-$N$ index, expectation (left) and series computation (right).
Brought from Fig. 2 and 4 of \cite{Murthy:2020scj}.}
\end{center}
\end{figure}

At any finite $j$, $d_\infty (j)$ in the regime $N \gg j$ is where the free supergraviton,
or {\bf gas of gravitons} counting \eqref{KMMR-grav} is perfectly valid.
The gravity is extremely weak ($G_5 \sim \frac{1}{N^2}$) so the gravitons can be
considered as a non-interacting ideal gas.
Indeed, for any $j \leq 2N+1$, $d_N (j) = d_\infty(j)$ is precisely the integer coefficient at order $t^j$
of the index \eqref{KMMR-index} computed by \cite{Kinney:2005ej}:
\be\label{KMMR-index-rep}
Z_\infty (t) = \PEb{ \frac{3 t^{2}}{1-t^{2}} - \frac{2t^{3}}{1-t^{3}}}~.
\ee
The asymptotic growth of this series can be easily computed as it does not involve any
gauge integral, and it is far smaller than what is expected for the black hole entropy.
Figure \ref{fig:Murthy} compares the growth of the gas of graviton index \eqref{KMMR-index-rep}
with the full finite-$N$ index, using analytic expectation for the latter (left)
or the actual series computation (right).

The diagnosis is clear. The gas of graviton counting \cite{Kinney:2005ej},
which matches the large-$N$ index computed with real chemical potentials,
is valid in the regime $j \leq 2N+1$.
We will see in later lectures what appears beyond this regime,
but for now let's simply see what happens with the index.

\begin{figure}
\begin{center}
\includegraphics[height=0.16\textheight]{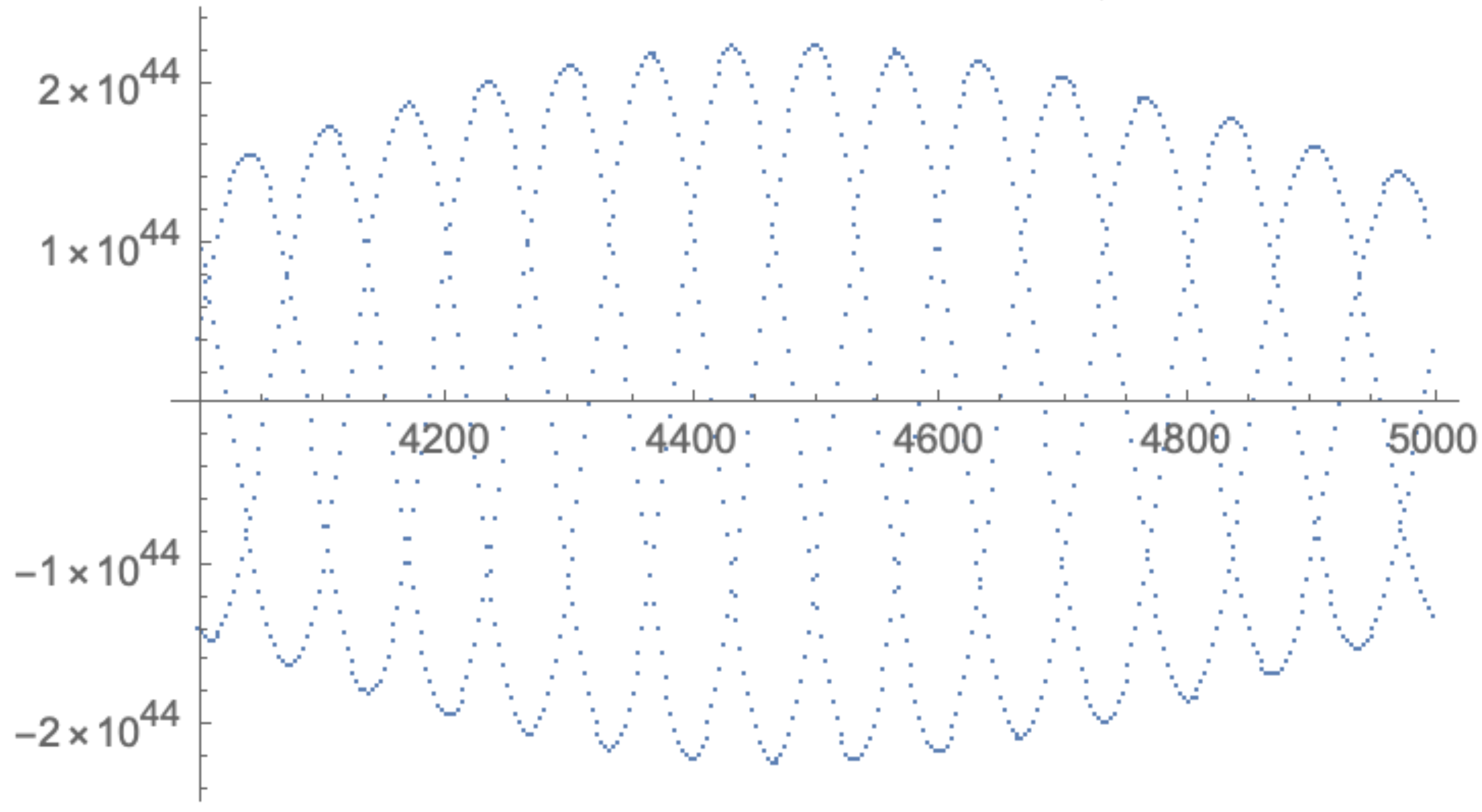} 
\includegraphics[height=0.16\textheight]{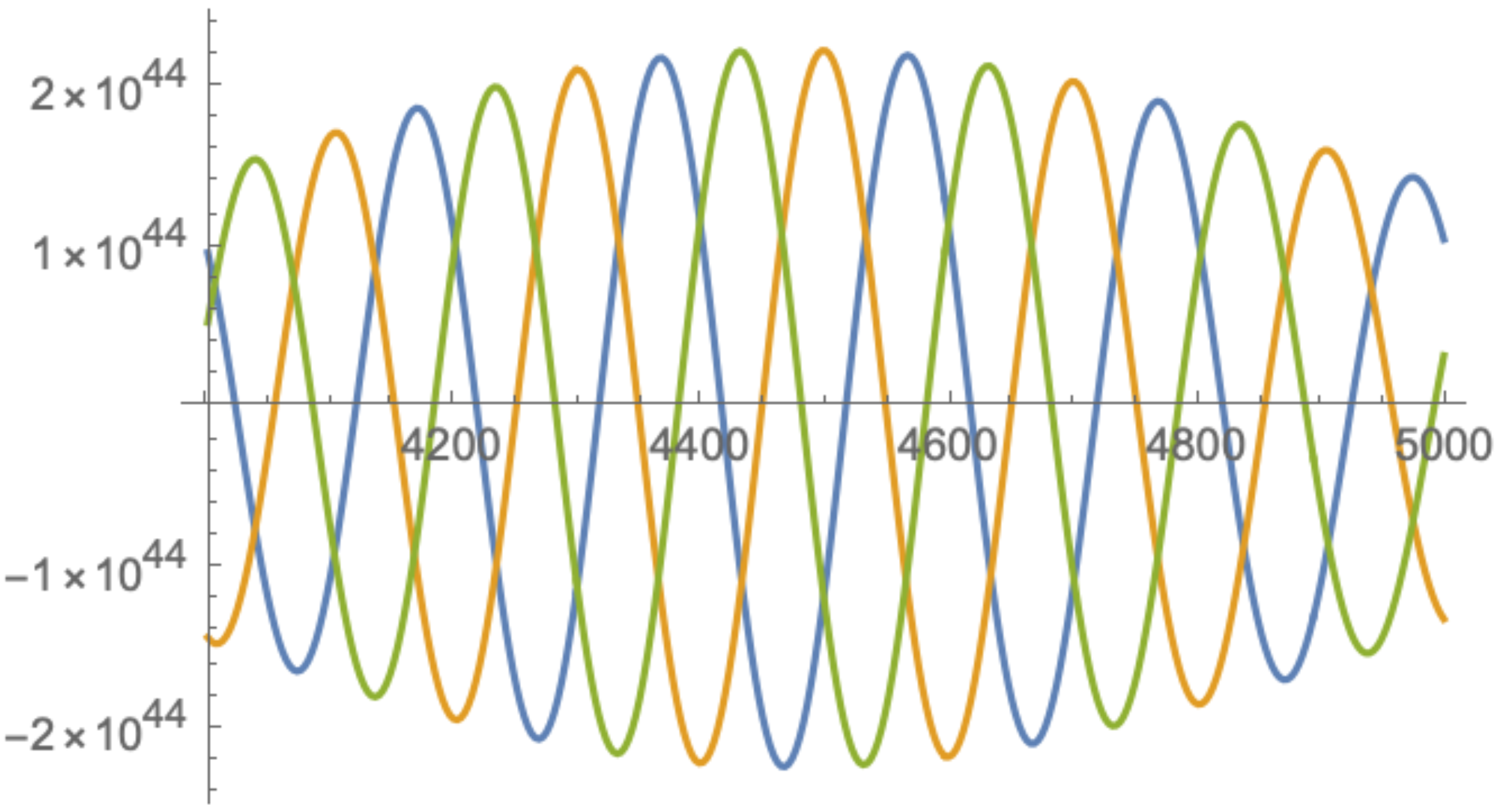}
\caption{\label{fig:U1index} Coefficients of the $U(1)$ index $d_1(j)$ as a function of $j$.
Plain dots (left), color-coded according to $j$ mod $3$ (right).
Brought from Fig. 3.3 of \cite{Lee:2024jui}.}
\end{center}
\end{figure}

In the extreme case $N=1$, the finite-$N$ index can be computed without any integral,
so the computation can easily reach very high $j$.
The coefficients $d_1(j)$ grow subexponentially in $j$,
so by taking for $t$ some value smaller but close to 1,
size of the individual terms $|d_1(j) \, t^j|$ peaks at some $j$ then decreases.
Dots in Figure \ref{fig:U1index} (left) show the value of $d_1(j) \cdot 0.95^j$ as a function of $j$.
To decode the pattern, it is color-coded according to $j$ mod $3$ on the right.
The pattern of alternating between three equally spaced semi-continuous lines indicates that
the integer coefficients $d_1(j)$ at sufficiently large $j$, oscillate evenly with a period of $3$.
Specifically, real values $d_1(j) \cdot 0.95^j$ are like the projection onto the real axis of points that rotate
in the complex plane as points on a regular triangle.
Then it comes as no surprise that if you try to evaluate the index at a real value of the fugacity $t=0.95$,
the three adjacent terms will nearly cancel each other and you will get a much smaller answer
compared to the individual coefficients.
It is simple to cancel this cancellation; give a phase $\frac{2\pi}{3}$ to $t$.
Then the three adjacent terms and beyond, will add up constructively,
and give you the index that well represents the magnitude of individual coefficients.

This oscillation pattern is what was predicted by the conjugate saddle argument around
\eqref{conjugate-saddles}. Also, it is a property related to the $(1-t^3)$ factor in the denominator
in \eqref{index-series}, so it is independent of $N$.
Indeed, similar pattern was observed for smaller $j$ but larger $N$ up to 6 in \cite{Agarwal:2020zwm}.
There, the expansion was performed in $(-t)$ instead, making the periodicity 6 instead of 3.

\newpage

\section{Giant Gravitons}

In this and the next lecture, we will now turn our attention to what are being counted by the index.
The modern index computation has indeed matched the number of $\frac{1}{16}$-BPS states
in the field theory to the black hole entropy in its holographic dual,
but much less is known about which local operators they correspond to,
and what their holographic duals are.
This question of converting the abstract number of operators into a tangible form
is only practical in finite $N$, although some extrapolations can be made.

\subsection{\texorpdfstring{$\frac12$}{1/2}-BPS Spectrum of Operators}\label{sec:halfBPS}

We start with the simplest possible targets, namely $\frac12$-BPS operators.
Recall the discussion about other supercharges around \eqref{u-bound} and footnote \ref{footnote:otherBPS}.
For $\frac12$-BPS operators that are annihilated by 8 out of 16 Poincar\'e supercharges,
its charges should saturate not only $\D = J_1 + J_2 + Q_1 + Q_2 + Q_3$, but also 7 others.
Those are $\D = \pm J_1 \pm J_2 \pm Q_1 \pm Q_2 + Q_3$ where an even number of
the four $\pm$ signs are positive.\footnote{Other choices can be made,
but they are ultimately all equivalent.}
It follows that $J_1 = J_2 = Q_1 = Q_2 = 0$ and $\D = Q_3$.
In the weakly coupled, perturbative regime of the $\cN=4$ SYM, which is built on the fields in the
free vector multiplet $B_1 \bar{B}_1 [0;0]^{[0,1,0]}_1$ (Table \ref{tab:fvm}),
we can easily see that the only $\frac12$-BPS field is the third component of the scalar, that we call $Z$.
Thus, the spectrum of $\frac12$-BPS operators is equivalent to the set of all gauge-invariant
local operators one can build out of the letter $Z$.

There are only so many ways to build a gauge-invariant operator out of $Z$.
Since it is a $U(N)$-adjoint matrix, obvious choices are the {\bf single-trace operators} $\tr{Z^k}$.
Then of course, one can freely multiply these single-trace operators to obtain {\bf multi-trace operators}.
The single-trace operators freely generate the Fock space of $\frac12$-BPS operators.
At some charge $Q_3$, the multi-trace and single-trace options to construct gauge invariant operators
are in one-to-one correspondence with integer partition of $Q_3$.
For example, all integer partitions of 4 are (4), (3,1), (2,2), (2,1,1) and (1,1,1,1),
and they correspond to five operators
\be
\tr [Z^4]~,~~
\tr [Z^3] \, \tr [Z]~,~~
\tr [Z^2] \, \tr [Z^2]~,~~
\tr [Z^2] \, \tr [Z] \, \tr [Z]~,~~
\tr [Z] \, \tr [Z] \, \tr [Z] \, \tr [Z]~.
\ee

But there is an important restriction on this spectrum.
When $k > N$, $\tr{Z^k}$ can be rewritten as a multi-trace operator involving the single-trace operators
only up to $k \leq N$. That is, $\tr{Z^k}$ for $k > N$ no longer generates new, independent operators.
Such mathematical identities are known as {\bf trace relations}.
Thus, the $\frac12$-BPS operator spectrum is freely generated by
{\bf chiral primaries} $\tr{Z^k}$ with $1 \leq k \leq N$.
Since each letter $Z$ carries a charge $2 Q_3 = 2$, the $\frac12$-BPS partition function is
\be\label{2BPS-Z}
Z_{\frac12} (z) = \PEb{z^2+ z^4 + \cdots + z^{2N}} = \PEb{\frac{z^2 - z^{2N+2}}{1-z^2}}~.
\ee
There is no supercharge $Q$, nor derivatives in the $\frac12$-BPS sector,
so each member (with charge $Q_3$) in the spectrum is a lone $\frac12$-BPS content of a
multiplet $B_1 \overline{B}_1 [0;0]^{[0 \, Q_3 \, 0]}_{Q_3}$, which is absolutely protected.
So although \eqref{2BPS-Z} is a partition function, not an index,
not only this function but also the entire operator spectrum is all protected under coupling variation.

Given the coupling independence, recall the strong coupling computation,
namely the gas of graviton counting of the $\frac{1}{16}$-BPS index around \eqref{KMMR-grav}.
Since $\frac12$-BPS states are characterized by $J_1 = J_2 = Q_1 = Q_2 = 0$,
the $\frac12$-BPS partition function is reduced from the $\frac{1}{16}$-BPS index by simply taking
the limit $x=y=p=q=0$. From \eqref{KMMR-grav} we can read that the single particle partition function is
simply $\frac{z^2}{1-z^2}$ and the full partition function would be its Plethystic exponential:
\be\label{2BPS-grav}
Z_{\frac12,{\rm grav}} (z) = \PEb{\frac{z^2}{1-z^2}}~.
\ee
The excitation mode at $z^{2Q_3}$ comes from the $Q_3$'th spherical harmonics on $S^5$
of the AdS$_5 \times S^5$ background, and there seems to be no reason to impose a bound on that.

This apparent mismatch in the $\frac12$-BPS spectrum,
that the restriction on the single-trace generators imposed by trace relations in the field theory side
is not visible in the supergravity side,
was called the stringy exclusion principle \cite{Maldacena:1998bw,Jevicki:1998rr,Ho:1999bn}.

It must be that the principle behind the gas of graviton counting is invalidated when the charge,
in this case a particle's angular momentum along $S^5$, is as large as $N$.
It was soon realized how \cite{McGreevy:2000cw}.
Essentially, a BPS particle with so large angular momentum around the $S^5$ can be thought to
``puff up'' and be realized as a D3-brane, akin to the Myers effect in string theory \cite{Myers:1999ps}.
Then the size of the D3-brane bounds the angular momentum by $N$.
This is the invasion of the {\bf giant gravitons}.\footnote{In case I sound silly,
I suggest opening \cite{McGreevy:2000cw}.}

\begin{figure}
\begin{center}
\includegraphics[width=0.45\textwidth]{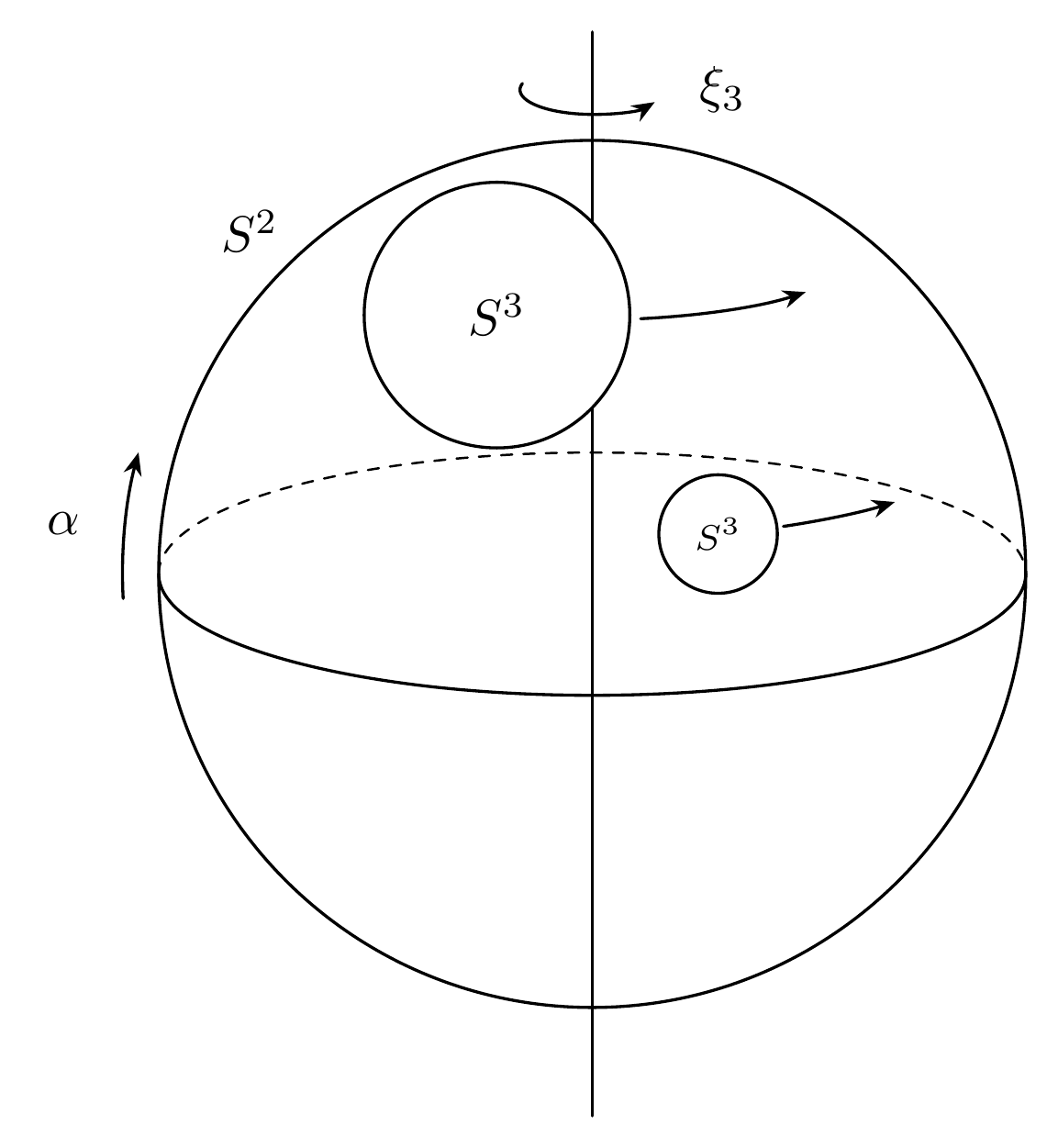}
\end{center}
\caption{\label{fig:gg} A sketch of the motion of giant gravitons. $S^3$ orbiting inside $S^5$
can be imagined as a point (hiding $S^3$ inside) orbiting around an $S^2$.}
\end{figure}

Concretely, \cite{McGreevy:2000cw} constructed a family of $\frac12$-BPS configurations of D3-branes,
i.e. an $1+3$d worldvolume, inside an AdS$_5 \times S^5$ background.
Let us write the background as
\bea\label{AdS5S5metric}
ds^2_{S^5}  &=& \cos^2 \alpha d\xi_3^2 + d\alpha^2
+ \sin^2 \alpha \left( d\beta^2 + \sin^2 \beta d\xi_1^2 +\cos^2 \beta d\xi_2^2 \right)~, \nn\\
ds^2_{\rm AdS} &=& - \cosh^2 \rho d\phi_0^2 + d\rho^2
+ \sinh^2 \rho \left( d\theta^2 + \cos^2 \theta d\phi_1^2 + \sin^2 \theta d\phi_2^2\right)~.
\eea
Then, consider the following configuration of an $1+3$d worldvolume.
\begin{itemize}
\item It sits at the center of the AdS$_5$, namely $\rho=0$.
\item There, the internal $S^3 \subset {\rm AdS}_5$ shrinks to a point so $\theta$, $\phi_1$ and $\phi_2$ are meaningless.
\item The timelike coordinate $\phi_0$ is free.
\item On the $S^5$ side, $\alpha$ is fixed to a constant, $\xi_3$ is a linear function of the time $\phi_0$.
\item The rest of the coordinates, namely $\beta$ and $\xi_{1,2}$, are left free.
\end{itemize}
So overall, at any instance of time $\phi_0$,
the rest of the AdS$_5$ coordinates are fixed (thus it is a fixed point, namely the center, in the AdS$_5$).
In the $S^5$, it is extended over an $S^3$,
and it is rotating with a constant rate in the $\xi_3$-direction circle of radius $\cos\alpha$.
To imagine the motion of $S^3$ in the $S^5$, it is practical to reduce three dimensions
and think of a point (say, an airplane) rotating around an $S^2$ (say, the Earth)
at constant latitude $\alpha$,\footnote{The Modave School happens at
latitude $50.44^\circ$ (or $50^\circ ~ 27'$), whose radius is $\cos (50.44^\circ) = 0.637$.}
see Figure \ref{fig:gg}.
Because it is pointlike in AdS$_5$ but extends in the $S^5$,
it is also referred to as the {\bf sphere giant}.
As opposed to them, there is a very analogous class of giant gravitons that extends in the
$S^3 \subset {\rm AdS}_5$ but pointlike in $S^5$ \cite{Grisaru:2000zn,Hashimoto:2000zp}.
These are referred to as the {\bf dual giant gravitons}, or the AdS giant.

The action of a probe brane in the type IIB background is given by a sum over two terms:
the Dirac-Born-Infeld (DBI) action and the Wess-Zumino (WZ) action.
The former is proportional to the worldvolume, and the latter is proportional to the integral of the
4-form potential over the worldvolume, and both proportionality constants are the tension of the D3-brane
\be
T_3 = \frac{1}{(2\pi)^3 \alpha'^2 g_s} = \frac{N}{2\pi^2 \ell^4}~,
\ee
where $\ell$ is the AdS$_5$ \& $S^5$ radius that we are setting 1.
A takeaway message is that the tension is proportional to $N$ in the gauge theory dual.
This is already making sense that the discrepancy between \eqref{2BPS-Z} and \eqref{2BPS-grav}
started to happen at order (of $z$) proportional to $N$.

On the worldvolume that we discussed, the Lagrangian evaluates to 
\be\label{gg-Lag}
\mathcal{L} = \mathcal{L}_{\rm DBI} + \mathcal{L}_{\rm WZ}
= N \sin^3 \alpha \left[ - \sqrt{1- \dot{\xi_3}^2 \cos^2\alpha} + \dot{\xi_3} \cdot \sin\alpha \right]~.
\ee
It is the right instinct to solve the equation of motion when you are shown a Lagrangian,
but it is already done.
That is, one can consider certain variations of the worldvolume from what we described,
and show that it is where the action is extremized.\footnote{For example, consider promoting $\alpha$ to a
time($\phi_0$)-dependent function and solving the Euler-Lagrange equation.}

Now, the Lagrangian \eqref{gg-Lag} is a simple classical mechanics problem on
the observable $\xi_3$, we can follow the standard procedure.
The Lagrangian does not depend on $\xi_3$ but only on $\dot{\xi_3}$,
so the conjugate momentum
\bea
Q_3 \equiv \frac{\partial \mathcal{L}}{\partial \dot{\xi_3}}
= N \sin^3 \alpha \left[ \frac{\dot{\xi_3} \cos^2\alpha}{\sqrt{1- \dot{\xi_3}^2 \cos^2\alpha}} + \sin\alpha \right]~,
\eea
is a conserved quantity. Then we define the Hamiltonian:
\bea
H = Q_3 \dot{\xi_3} - \mathcal{L}
&=& N \sin^3 \alpha \left[ \frac{\dot{\xi_3}^2 \cos^2\alpha}{\sqrt{1- \dot{\xi_3}^2 \cos^2\alpha}} +\sqrt{1- \dot{\xi_3}^2 \cos^2\alpha} \right] \nn\\
&=& N \sin^3 \alpha \left[ \frac{1}{\sqrt{1- \dot{\xi_3}^2 \cos^2\alpha}}\right]~.
\eea
From these, we can see that
\bea
\frac{Q_3}{H} &=& \dot{\xi_3} \cos^2\alpha + \sqrt{1- \dot{\xi_3}^2 \cos^2\alpha} \cdot \sin\alpha \nn\\
&=& (\cos \alpha~,~ \sin\alpha) \cdot \left( \dot{\xi_3} \cos\alpha ~,~ \sqrt{1 - (\dot{\xi_3} \cos\alpha)^2} \, \right)~.
\eea
This is an inner product between two unit vectors in $\mathbb{R}^2$, so it cannot be larger than 1.
Note that $\dot{\xi_3} \cos\alpha$ cannot exceed $1$ because that is the linear velocity of
the rotation in the $\xi_3$-direction, so it cannot be faster than the speed of light.
Thus, (also considering that $H \geq 0$)
\be
H \geq Q_3~,
\ee
and the inequality is saturated when $\dot{\xi_3} = 1$.
Note that the other charges $J_1$, $J_2$, $Q_1$ and $Q_2$,
conjugate to isometries in the $\phi_1$, $\phi_2$, $\xi_1$ and $\xi_2$ directions respectively,
are trivially zero since there is no motion in those directions. Thus,
\be
H \geq J_1 + J_2 + Q_1 + Q_2 + Q_3~,
\ee
dual to the familiar unitarity bound \eqref{u-bound}.
The particular configuration with $\dot{\xi_3} = 1$ is precisely when the inequality is saturated,
thus $\frac12$-BPS.\footnote{There is actually a more proper way to show that
a D-brane preserves supersymmetries,
namely the kappa projection analysis, but this suffices for our purpose.}
\be
\frac12\text{-BPS:} \quad \dot{\xi_3} = 1
\quad \Leftrightarrow \quad
H = Q_3 = N \sin^2\alpha~.
\ee

An important consequence is that $H$ and $Q_3$ of the giant graviton are bounded by $N$.
The $S^5$ angular momentum $Q_3$ of a giant graviton is proportional to $\sin^2\alpha$
where $\sin\alpha$ is the radius of the $S^3 \subset S^5$ that the D3-brane is wrapping.
The $\frac12$-BPS giant graviton at $\alpha = \frac{\pi}{2}$ is the one with largest possible $H = Q_3 = N$,
and it is called the maximal giant graviton.

We now turn to the holographic dual of these $\frac12$-BPS giant gravitons.
The holographic duals of the maximal and near-maximal giant gravitons were understood
shortly after their appearance \cite{Balasubramanian:2001nh}.
Dual to the maximal giant with $H = Q_3 = N$, which consists of $N$ letters $Z$,
is the {\bf determinant} operator
\be\label{det-def}
{\rm det}(Z) = \frac{1}{N!} \eps_{i_1 \cdots i_N} \eps^{j_1 \cdots j_N} Z^{i_1}_{j_1} \cdots Z^{i_N}_{j_N}~.
\ee
Then the dual for the near-maximal giant, say with $H = Q_3 = k \approx N$, are {\bf subdeterminants},
\be\label{subdet-def}
{\rm det}_k (Z) = \frac{1}{k! (N-k)!} \eps_{i_1 \cdots i_k a_1 \cdots a_{N-k}} \eps^{j_1 \cdots j_k a_1 \cdots a_{N-k}}
Z^{i_1}_{j_1} \cdots Z^{i_k}_{j_k}~.
\ee
Subdeterminants are well defined for all integer $k \leq N$, so it didn't actually have to be near-maximal.
Given the single letter $Z$, there is a unique subdeterminant operator ${\rm det}_k (Z)$ at every $1 \leq k \leq N$.
These are not new operators. Rather, each ${\rm det}_k (Z)$ can be written in the basis of,
i.e. as a linear combination of, multi-trace operators with $k$ factors of $Z$.
So the set of subdeterminant operators $\{ {\rm det}_k (Z) \}$ can be seen as another choice of basis
for generating the space of gauge-invariant operators built out of $Z$,
besides the earlier basis $\{ \tr{Z^k} \}$.

The two bases play complementary roles.
First, consider the regime $k \ll N$.
There, the supergravity description of the spectrum as generated by free gravitons is accurate,
so it is reasonable to use the single-trace basis $\{ \tr{Z^k} \}$ which are dual to the Kaluza-Klein modes of the gravitons.
As we noticed from the discrepancy between \eqref{2BPS-Z} and \eqref{2BPS-grav},
it is when $k$ gets close to $N$, that this description becomes hazy.
In the regime $k \approx N$, it becomes more physical to use the subdeterminant basis $\{ {\rm det}_k (Z) \}$.
The two bases are smoothly interpolated in the range $1 \leq k \leq N$ \cite{Aprile:2020uxk}.

\begin{figure}
\begin{center}
\includegraphics[width=0.55\textwidth]{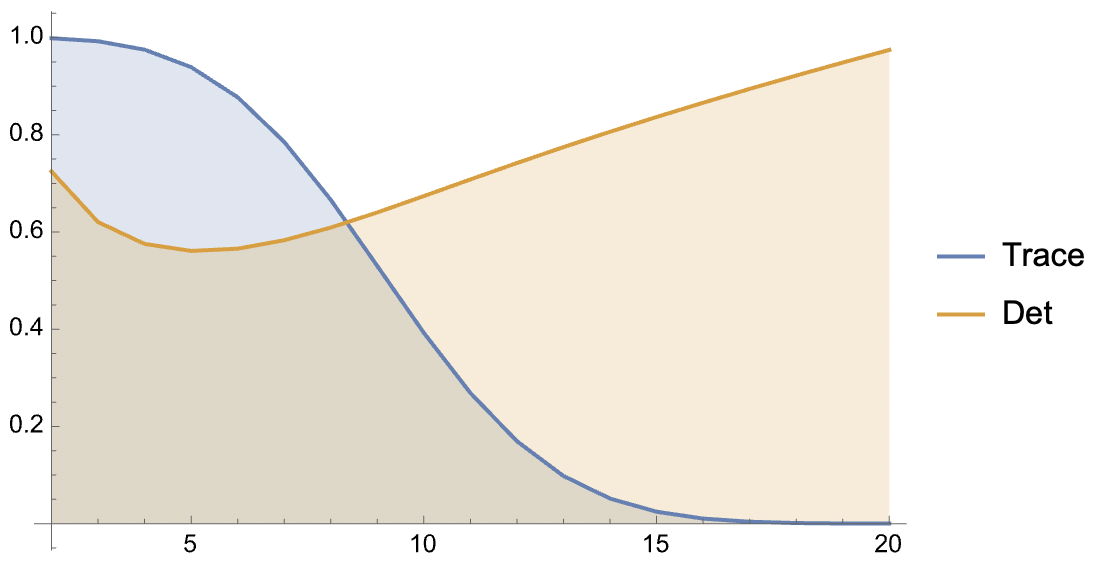}
\end{center}
\caption{\label{fig:tracedet} Overlaps of the orthogonal basis (described in the text)
with the single-trace $\{ \tr{Z^k} \}$ and the subdeterminant $\{ {\rm det}_k (Z) \}$ basis,
for each $2 \leq k \leq N=20$.
The orthogonal basis coincides with the single-trace basis for small $k$,
but with the subdeterminant basis for $k \sim N$.}
\end{figure}

Start from $\tr{Z}$ at $k=1$, which is the unique choice at this level.
Then at the next level $k=2$, there will be a multi-trace operator generated by the already existing basis $(\tr{Z})^2$.
But the space of operators at $k=2$ is spanned by two operators, so there must be another operator.
In the spirit of finding a genuinely new operator in the spectrum,
let's specify that operator by requiring that it is orthogonal to $(\tr{Z})^2$.
That gives
\be
\tr{Z^2} - \frac{1}{N} (\tr{Z})^2~,
\ee
which is close to $\tr{Z^2}$ if $N$ is large.
Then at the next level $k=3$, we can find a unique operator that is orthogonal to both
$\tr{Z^2} \cdot \tr{Z}$ and $(\tr{Z})^3$.
The recursion can be continued up to $k=N$, after which the earlier operators generate
the entire operator space so no new operator arises.
A series of operators obtained in this way, one for each $1 \leq k \leq N$,
overlaps with the single-trace basis $\{ \tr{Z^k} \}$ for small $k$,
but as $k$ grows it deviates from the single-trace basis,
and instead converges to the subdeterminant basis $\{ {\rm det}_k (Z) \}$, see Figure \ref{fig:tracedet}.

The ``overlap'' is measured by correlation functions between operators,
in this case the 2-point functions. To compute these,
it suffices to know that {\bf Schur polynomial operators} defined based on group theory properties of
$\UU{N}$ and the permutation group $S_k$,
form an orthogonal basis of the space of $\frac12$-BPS operators at each $k$ \cite{Corley:2001zk}. 
Study of such correlation functions (particularly 4-point functions),
involving both light (BPS graviton particles) and heavy (giant graviton) operators,
continues to be an active research topic, e.g. \cite{DHoker:1999kzh,deMelloKoch:2004crq,
Bissi:2011dc,Eden:2011we,Caputa:2012yj,Chicherin:2018avq,Jiang:2019xdz,
Jiang:2019zig,Jiang:2023uut,He:2026ios,Chen:2026fnf}.

\subsection{Less Supersymmetric Giants and Quantization}

What we have discussed in the previous subsection is a class of $\frac12$-BPS configurations
of D3-branes.
Not surprisingly, there are versions that preserve a smaller amount of supersymmetries.
To introduce them coherently, let us first introduce a different coordinate system for AdS$_5 \times S^5$.

An $S^5 \subset \mathbb{R}^6 = \mathbb{C}^3$ is famously parametrized by
three complex coordinates $Z_{1,2,3}$ satisfying $|Z_1|^2 + |Z_2|^2 + |Z_3|^2 = 1$.
A choice of 5 real coordinates
\bea\label{defZ}
Z_1 = \sin \alpha \sin \beta \, e^{i \xi_1}~, \qquad
Z_2 = \sin \alpha \cos \beta \, e^{i\xi_2}~, \qquad
Z_3 = \cos \alpha \, e^{i \xi_3}~,
\eea
reproduces the coordinates used in \eqref{AdS5S5metric}.
Similarly, an AdS$_5$ spacetime is parametrized by another three complex coordinates
$\Phi_{0,1,2}$ satisfying $-|\Phi_0|^2 + |\Phi_1|^2 + |\Phi_2|^2 = -1$.
A choice of 5 real coordinates
\bea\label{defPhi}
\Phi_0 = \cosh \rho \, e^{-i \phi_0}~, \qquad
\Phi_1 = \sinh \rho \cos \theta \, e^{-i \phi_1}~, \qquad
\Phi_2 = \sinh \rho \sin \theta \, e^{-i\phi_2}~,
\eea
reproduces \eqref{AdS5S5metric}.

\cite{Mikhailov:2000ya} constructed a class of $\frac18$-BPS giant gravitons.
They sit as a point at the center of the $AdS_5$ like the $\frac12$-BPS class
(i.e. $\rho=0$, which means $|\Phi_0| = 1$ and $\Phi_1=\Phi_2=0$)
but they expand in 3 dimensions inside $S^5$ defined by a holomorphic function of $Z_{1,2,3}$.
That is, given any holomorphic function $f(Z_1,Z_2,Z_3)$,
a 3d worldvolume defined as the intersection of
\be\label{Mikhailovgg}
f(Z_1,Z_2,Z_3) = 0~, \quad \text{and} \quad |Z_1|^2 + |Z_2|^2 + |Z_3|^2 = 1~,
\ee
hosts an $\frac18$-BPS giant graviton.\footnote{More precisely, this defines the 3d worldvolume
at a given time, and $\xi_{1,2,3}$ should all rotate with $\dot{\xi}_{1,2,3}=1$ in time.
Since $\Phi_0 = e^{-i \phi_0}$, this condition can be more elegantly described as
$f(\Phi_0 Z_1, \Phi_0  Z_2,\Phi_0  Z_3) = 0$.}
A constant rescaling $f \to \lambda f$ does not change the geometry.

Note that the original $\frac12$-BPS giant graviton described below \eqref{AdS5S5metric}
can be understood as a special case parametrized by a complex number $c_0$
whose magnitude corresponds to $\cos\alpha$ in the real coordinates:
\be\label{halfBPSgg}
\text{$\frac12$-BPS:}~~
f(Z_1,Z_2,Z_3) = Z_3 - c_0~, \quad \text{where}~~|c_0| = \cos\alpha~.
\ee
It is implied that $|c_0| \leq 1$. Its charges are given by
\be\label{halfBPSgg-charge}
H = Q_3 = N \sin^2\alpha = N ( 1 - |c_0|^2 )~.
\ee

Given a continuous class of giant gravitons, one can quantize their moduli space.
Under some variation $\delta c$ of the moduli space coordinates,
one can compute corresponding variations in the 10 coordinates $\delta x^\mu$ and their
conjugate momentum densities $\delta p_\mu$, at every point on the worldvolume.
Then the integral over the worldvolume,
\be
\omega \equiv \int d^3\sigma \, \delta p_\mu (\s) \wedge \delta x^\mu (\s)~,
\ee
defines the symplectic form with which one can quantize the moduli space into a phase space.
This procedure is called {\bf geometric quantization}.
\cite{Biswas:2006tj} quantized in this way the family of $\frac18$-BPS giant gravitons 
of \cite{Mikhailov:2000ya}, and concluded that the spectrum of this family is
that of $N$ identical bosons in a 3-dimensional harmonic oscillator,
proving an earlier conjecture of \cite{Beasley:2002xv}.
The corresponding partition function is given by a generating function in $N$:
\be
\sum_{N=0}^\infty Z_{\frac18,N}(x,y,z) t^N = \PEb{\frac{t}{(1-x^2)(1-y^2)(1-z^2)}}~.
\ee
This matches the $\frac18$-BPS chiral ring generated by three scalars $X,Y,Z$ \cite{Kinney:2005ej,Berenstein:2005aa}.

Once more bringing the discussion to the special case of $\frac12$-BPS giant gravitons \eqref{halfBPSgg},
let us discuss quantization of their moduli space
which is the unit circle in the complex plane parametrized by $c_0$.
This moduli space is quantized with the symplectic form
\be
\omega = -i N d\bar{c}_0 \wedge dc_0 = 2N d({\rm Re}\,c_0) \wedge d({\rm Im}\,c_0)~,
\ee
which basically means that a chamber of area $\frac{\pi}{N}$ in the unit circle (whose area is $\pi$)
hosts one quantized mode of $\frac12$-BPS giant graviton.\footnote{If this picture
reminded you of the LLM geometry \cite{Lin:2004nb}, that is a great instinct.
The giant graviton corresponds to poking a hole at radius $|c_0|$ inside the unit circle that
corresponds to the empty AdS$_5 \times S^5$, then bringing it to the surface.}
If we draw concentric circles at every radius $|c_0| = 0, \sqrt{\frac{1}{N}}, \cdots , \sqrt{\frac{N-1}{N}}$,
then each circle will represent one quantized giant graviton with charges \eqref{halfBPSgg-charge}
\be
H = Q_3 = N, \, N-1, \, \cdots, 1~,
\ee
in perfect agreement with the $\frac12$-BPS spectrum we studied in the previous subsection.

There is another class of $\frac18$-BPS ``dual'' giant gravitons that are pointlike in $S^5$
but extend all of their dimensions within AdS$_5$, found and quantized in \cite{Mandal:2006tk}.
It was shortly generalized to a more general class of $\frac{1}{16}$-BPS giant gravitons
that extends to dimensions both in AdS$_5$ and in $S^5$ \cite{Kim:2006he}.
They are described by three holomorphic and homogeneous functions in the six complex coordinates.
That is, the intersection of
\bea
F_1(Z_1,Z_2,Z_3,\Phi_0,\Phi_1,\Phi_2) &=& 0~, \nn\\
F_2(Z_1,Z_2,Z_3,\Phi_0,\Phi_1,\Phi_2) &=& 0~, \nn\\
F_3(Z_1,Z_2,Z_3,\Phi_0,\Phi_1,\Phi_2) &=& 0~,
\eea
where all three functions are holomorphic and homogeneous in the sense that
\be
\left( Z_1 \frac{\dd}{\dd Z_1} + Z_2 \frac{\dd}{\dd Z_2} + Z_3 \frac{\dd}{\dd Z_3}
- \Phi_0 \frac{\dd}{\dd \Phi_0} - \Phi_1 \frac{\dd}{\dd \Phi_1} - \Phi_2 \frac{\dd}{\dd \Phi_2} - m_I \right) F_I = 0,
\ee
for some $m_I \in \mathbb{Z}$,
defines a 4d worldvolume for a D3-brane, that is (at least) $\frac{1}{16}$-BPS.
Note that the $\frac12$-BPS class described below \eqref{AdS5S5metric}
to which we have kept coming back, can now be understood as the volume defined by
three holomorphic equations $\Phi_1 = 0$, $\Phi_2 = 0$ and $\Phi_0 Z_3 - c_0 = 0$.

\newpage

\section{The Fortuity Program}\label{sec:fortuity}

In this final lecture, we collect all the tools and experiences from the earlier lectures to
reach an exciting active research topic.

The superconformal index overcomes the difficulty of strongly coupled gauge theory
by counting the supersymmetric states only up to a sign $(-1)^F$.
In effect, it just does not count any two states that might kinematically lift to non-BPS together.
Despite this underestimation, the index discovered sufficient number of supersymmetric states
to account for black hole entropy statistically.
This convinces us that, there really are BPS operators of the super-Yang-Mills theory that may be
thought of as black hole microstates, and they deserve a closer look.

The fortuity program, broadly speaking, has already started in \cite{Kinney:2005ej}.
The authors (correctly) believed that the failure of the index to reproduce black hole entropy
is because of the $(-1)^F$ cancellations,
and initiated the study of individual BPS states as $Q$-cohomologies.
It was \cite{Grant:2008sk,Chang:2013fba}, however, that shaped the program.
\cite{Grant:2008sk} formulated the search for $\frac{1}{16}$-BPS states in the $\cN=4$ SYM
as a well-defined problem of finding the $Q$-cohomologies with respect to the
classical (tree-level) action of the supercharge in perturbation theory.
\cite{Chang:2013fba} established the class of graviton cohomologies that correspond to the
supergraviton spectrum \eqref{KMMR-index},
all that was expected from the index at the time.

After a while, \cite{Chang:2022mjp,Choi:2022caq} revived the program by finding
the first example of `black hole-like' $Q$-cohomology.
Since then, progress has been made in many directions.
Many more examples with new methods have been found in the $\cN=4$ SYM
\cite{Choi:2023znd,Choi:2023vdm,deMelloKoch:2024pcs,Gaikwad:2025ugk}.
The program has been formulated in a more precise language \cite{Chang:2024zqi}
and applied to different theories \cite{Chang:2025rqy,Hughes:2025tdy,Kim:2025vup,
Chang:2025wgo,Belin:2025hsg,Choi:2025pqr,Behan:2025hbx,Giusto:2026rpl},
even including non-holographic theories that do not have black holes as holographic duals
\cite{Chang:2024lxt,deMelloKoch:2025cec,Chen:2025sum,Fliss:2026rad,
Chryssanthacopoulos:2026mni}.
Quantum corrections to the classical $Q$-cohomologies have been investigated
\cite{Gadde:2025yoa,Chang:2025mqp,Choi:2025bhi,Budzik:2025zvu,Kim:2026rnx}.
It is a quickly expanding field of research with many puzzles and potential applications.
With a concern and a hope that it will be quickly outdated,\footnote{Indeed,
considerable progress and corrections were made after the Modave School
and before publication of these notes, including \cite{Behan:2026her,Choi:2026faq,Kim:2026mch,
Github:2026,deMelloKoch:2026sbd,Kibe:2026qid,deMelloKoch:2026cvn,Chen:2026brc,Li:2026eub,myWIP}.
These notes have been updated accordingly.}
I attempt to review some foundational aspects of the fortuity program and key progress
particularly within the $\cN=4$ SYM theory.

\subsection{$Q$-Cohomologies for BPS Operators}

Although we have been studying $\frac{1}{16}$-BPS states,
which are annihilated by the chosen supercharges $Q$ and $Q^\dagger$,
we never have actually acted $Q$ (let alone $Q^\dagger$) on any operator.
Instead, we have been using the vanishing of
\be\label{QQdagger}
2 \{ Q, Q^\dagger \} = \D - (J_1 + J_2 + Q_1 + Q_2 + Q_3)~,
\ee
as the criterion for $\frac{1}{16}$-BPS states.
This provides an extremely useful approach in the free ($\gYM = 0$) theory,
where the scaling dimensions ($\Delta$) of operators as well as the charges
simply add up inside a composite operator.
That is, since the simple harmonic oscillators do not talk to each other,
the energy of multiple excitations is simply the sum over individual excitation energies.
Since the criterion \eqref{QQdagger} is linear in all charges,
and in addition every operator satisfies the inequality
$\D \geq J_1 + J_2 + Q_1 + Q_2 + Q_3$ \eqref{u-bound},
a composite operator is BPS if and only if its every single constituent is BPS.

We have already made the exhaustive list of BPS fields in $\cN=4$ SYM
in Table \ref{tab:fvm}.
There are
\begin{itemize}
\item 3 scalars $\phi^m$,
\item 3 fermions (chiralinos) $\psi_m$,
\item 2 more fermions (gauginos) $\lambda_\alpha = \lambda_{\dot\alpha}$\footnote{We drop the dot
for the right-handed spinor for convenience, because the left-handed spinor index does not appear
for BPS fields.}
subject to an equation of motion
$\dd^{\alpha \dot\alpha} \lambda_{\dot\alpha} = 0$,
\item and 1 boson $f$ from the gauge field strength.
\item Then, each of the fields above can be acted on by 2 derivatives $\dd_\alpha$.
\end{itemize}
%
These elementary fields, namely the $4+5-1$ fields with any (non-negative) numbers
of both derivatives, are called the {\bf BPS letters}.
Then, any gauge-invariant structure that is constructed out of these letters
(sometimes called a BPS word), is a BPS local operator in the free theory.
Note that each letter in this pure Yang-Mills theory transforms as an adjoint in the gauge group, say $\SU{N}$.
Let each letter carry an upper fundamental and a lower anti-fundamental gauge index.
For a gauge-invariant combination, all upper indices should be pairwise contracted with
all lower indices in some permutation.\footnote{One might want to use an $\eps$ tensor
to contract. Because there is an equal number of upper and lower indices to be contracted,
one would then need an equal number of $\eps$ tensors with $N$ upper and lower indices.
But a product of an upper-$\eps$ and a lower-$\eps$ is just a sum of products of
Kronecker-$\delta$'s.} 
Then each cycle in the permutation is written as a matrix trace.
Thus, the gauge-invariant structure is synonymous with multi-trace structure,
inclusive of single-traces.

This is what made the enumeration in the free theory extremely simple.
We only needed to list the BPS letters,
the infinite set of them because derivatives can be applied indefinitely,
as well as all their $N^2-1$ gauge components.
They act as simple harmonic oscillator modes.
Then take the simple Plethystic exponential for the spectrum of their excitations.
A matrix integral projects the excitations onto gauge singlets.
The result of this process is literally \eqref{The-Index}.\footnote{Up to the decoupled $\UU{1}$,
since we are switching to the $\SU{N}$ gauge instead of $\UU{N}$ in this section.}
Then, coupling independence of the index took us from the free theory
to regimes with arbitrary coupling constant.

However, we are no longer relying on the convenience offered by the index.
Instead, we want to be able to distinguish between and examine
individual BPS operators that the index cannot resolve.
Then, even in the weakly coupled regime, the criterion \eqref{QQdagger}
for BPS-ness is no longer useful.
Operators will in general gain anomalous dimensions unless they are absolutely protected,
and if you have taken a course on QFT, you know that it is rarely practical to
actually compute anomalous dimensions of operators in the perturbative theory.

\begin{figure}[h]
\begin{center}
\begin{tikzpicture}[x=1cm,y=1cm,lbl/.append style={font=\small}]
  \node[mth] (Z1) at (0   ,0) {$0$};
  \node[mth] (P)  at (2.0 ,0) {$\lvert\psi\rangle$};
  \node[mth] (QP) at (4.3 ,0) {$Q\lvert\psi\rangle$};
  \node[mth] (Z2) at (6.4 ,0) {$0$};
  \draw[ar] (P)  to[bend left=18] node[lbl,below]{$Q^\dagger$} (Z1);
  \draw[ar] (P)  to[bend left=22] node[lbl,above]{$Q$}         (QP);
  \draw[ar] (QP) to[bend left=22] node[lbl,below]{$Q^\dagger$} (P);
  \draw[ar] (QP) to[bend left=18] node[lbl,above]{$Q$}         (Z2);
\end{tikzpicture}
\end{center}
\end{figure}
\vspace{-4mm}

Instead, we come back to the key concept that all non-BPS states are paired up
with their superpartners, see the graphic above which reproduces Figure \ref{fig:Qpair}.
In contrast, for the $\frac{1}{16}$-BPS states with respect to the chosen supercharge $Q$,
namely those annihilated by $Q$ and its conjugate $S = Q^\dagger$,
the bridge is broken and such a pair does not form.
We can reformulate this characterization of $\frac{1}{16}$-BPS operators
in terms of the action of $Q$, but without reference to $Q^\dagger$, as follows.

As a necessary condition, it is obvious that a BPS operator must be $Q$-closed.
In addition, a BPS operator must not be $Q$-exact, because if it is $Q$ of \emph{something},
it is the superpartner of that \emph{something}, being the one on the right hand side
of the superpartner pair in Figure \ref{fig:Qpair}.
More precisely, if a linear combination of $Q$-closed operators is $Q$-exact,
that combination belongs to a superpartner pair with some other operator
(which is not $Q$-closed) and thus not BPS.
Only the other independent combinations qualify as BPS operators.
These all lead to the conclusion that, BPS operators are in one-to-one correspondence
with {\bf $Q$-cohomology classes}.

An alternative and perhaps more precise argument \cite{Kinney:2005ej}
for the same conclusion that is often cited,
is that $Q$ may be thought of as an exterior derivative $d$, $S$ as $d^*$,
and BPS operators as harmonic forms of the Laplacian $dd^* + d^*d$
since they are annihilated by $\{ Q, Q^\dagger \}$.
Then the conclusion follows by Hodge theorem.

Either way, one may try to find a set of operators that are $Q$-closed
and not linearly related by $Q$-exact operators,
instead of finding the set of actual BPS operators.
The operators in the former set will not necessarily be the same as the BPS operators
in the latter set, but they belong to the same $Q$-cohomology classes as the latter.
In this sense, the $Q$-cohomologies faithfully represent the actual BPS operators.
The advantage is, of course, that it is easier to consider the action of $Q$
rather than those of both $Q$ and $Q^\dagger$.
So the cohomologies are practical tools with which one can investigate
individual BPS operators beyond the up-to-$(-1)^F$ count that the index offers.
I will often use the terms operators and cohomologies interchangeably,
with the understanding that a (non-$Q$-exact and $Q$-closed) operator
may serve as the name, or representative, of a cohomology class.

\subsection{Monotone vs. Fortuitous}

Let us now look for the $Q$-cohomologies in the interacting $\cN=4$ SYM.
For this, we need to know how $Q$ acts on the operators.
We work in the weakly coupled, perturbative regime, and only consider
the {\bf leading non-trivial order of $\gYM$}.
The rules on the BPS letters are
\begin{align}\label{Q0action}
[Q, \phi^m] &= 0~, & 
\{Q, \psi_m\} &= \blue{-i \gYM} \cdot \frac12 \epsilon_{mnl}[\phi^n, \phi^l]~, \nn \\
\{Q, \lambda_\alpha \} &= 0~, & 
[Q, f] &= \blue{-i \gYM} [\phi^m, \psi_m]~, \nn \\
&& [Q, D_{\alpha}] &= \blue{-i \gYM} [\lambda_{\alpha}, ~~ \}~.
\end{align}
On the right hand sides, $O(\gYM^2)$ terms have been neglected,
and the absence of $\gYM^0$ terms implies that the BPS letters are indeed BPS
at the free level: all RHS are manifestly zero when $\gYM = 0$.
The $\gYM^1$ order displayed is the leading interacting order, also referred to as
the {\bf classical level}, the tree-level, or the half-loop order because its square leads to the
so-called one-loop dilatation operator $\{ Q, Q^\dagger \} \sim \gYM^2$ \cite{Beisert:2004ry}.
It is a practical advantage of the cohomological approach that the free theory trivializes
and the one-loop quantity is governed by the local classical action of $Q$. 
Keeping in mind that we will be consistently looking at this order
$\gYM^1$ of the supercharge (at least before Section \ref{sec:qfortuity}),
we can now rescale all fields uniformly by $\blue{-i \gYM}$
and get rid of the \blue{same factors} in all of \eqref{Q0action}.
Then \eqref{Q0action} takes simple forms, such as $\{ Q, \psi_1 \} = [\phi^2, \phi^3]$,
ideal for computer implementations.
For composite operators, $Q$ follows the usual Leibniz rule,
with signs caused by Grassmann-oddness of $Q$ and some of the letters.\footnote{Leibniz rule
is implied by the (anti-)commutator form of \eqref{Q0action}.}
For example,
\be
[Q, \tr[\psi_1 \psi_2] ] = \tr\left[ \{Q, \psi_1 \} \psi_2 \right] - \tr\left[ \psi_1 \{Q, \psi_2 \} \right]
=  \tr\left[ [\phi^2, \phi^3] \psi_2 \right] - \tr\left[ \psi_1 [\phi^3, \phi^1] \right]~.
\ee

With these rules, it is straightforward to argue that the operator\footnote{These can be thought of as
the $\frac18$-BPS generalizations of the $\frac12$-BPS chiral primaries from Section \ref{sec:halfBPS}.}
\be\label{def-uk}
(u_k)^{(i_1 \cdots i_k)} \equiv \trb{ \phi^{(i_1} \cdots \phi^{i_k)} }~,
\ee
for any $k$, is a $Q$-cohomology.
It is obviously $Q$-closed since $Q$ annihilates scalars,
but more robustly, $u_k$ is the primary of an absolutely protected multiplet
$B_1 \overline{B}_1 [0;0]_{k}^{[0 \, k \, 0]}$ of $\psu{2,2|4}$,
so it is a BPS operator at any $\gYM$.

Then it follows that descendants of $u_k$ in the multiplet with respect to the
commuting subalgebra $\psu{1,2|3}$ are all $Q$-cohomologies as well,
because they belong to the same absolutely protected multiplet.
The commuting subalgebra refers to the subalgebra of the superconformal
algebra $\psu{1,2|3} \subset \psu{2,2|4}$ that commutes with the chosen supercharge $Q$,
recall the discussion around \eqref{fvm-all}.
This $\psu{1,2|3}$ multiplet was named $S_k$ in \cite{Kinney:2005ej}.
Since these multiplets are by definition generated by generators that commute with $Q$,
the $Q$-closed and $Q$-exact properties are all preserved throughout the multiplet $S_k$,
thus every descendant is a $Q$-cohomology.
In another perspective, $S_k$ refers to the $\frac{1}{16}$-BPS contents of the
$\cN = 4$ superconformal multiplet $B_1 \overline{B}_1 [0;0]_{k}^{[0 \, k \, 0]}$.
To imagine what the descendants would look like, recall that
it was precisely the generators that commute with $Q$ that gave birth to
$\psi_m$, $\lambda_\alpha$ and $f$ starting from the primary $\phi^m$;
that was precisely the free vector multiplet $S_1 \subset B_1 \overline{B}_1 [0;0]_{1}^{[0 \, 1 \, 0]}$.
So the superconformal descendants of $u_k$ are obtained by systematically evolving $\phi^m$
into $\psi_m$, $\lambda_\alpha$ and $f$,
and conformal descendants are obtained by taking derivatives.
For instance, the multiplet $S_2$ consists of the following $Q$-cohomologies:
(more examples to follow in \eqref{def-uvw})
\bea\label{grav-S2}
  && \trb{\phi^{(m} \phi^{n)}}~, \qquad
  \trb{\phi^m \lambda_{\alpha}}~, \qquad
  \trb{\lambda_{{+}} \lambda_{{-}}}~, \nn \\
  && \trb{\phi^m \psi_{n}- \frac13 \delta^m_n \phi^p\cdot\psi_{p}}~, \qquad
  \trb{\lambda_{\alpha} \psi_{m}- \frac{1}{2}\epsilon_{mnp}\phi^n D_{\alpha}\phi^p}~,\nn \\
  && \trb{{\phi}^m f+ \frac12 \epsilon^{mnp}\psi_n \psi_p}~, \qquad
  \trb{\lambda_{\alpha} f+ \frac23  \psi_{m} D_{\alpha}\phi^m
  - \frac13 \phi^m D_{\alpha}\psi_{m}}~,
\eea
as well as any of their derivatives with respect to $\dd_\pm$.

Recall, from Section \ref{sec:index1}, that $\oplus_k S_k$
is precisely the spectrum of supergraviton modes.
For this reason, the $Q$-cohomologies \eqref{def-uk} and their descendants,
such as those in \eqref{grav-S2}, are called the single graviton operators.
Then the entire Fock space generated by (components of) the single gravitons are the graviton operators,
also referred to as {\bf graviton polynomials},
in the sense that variables `generate' polynomials.
They consist of single- as well as multi-trace operators.
All graviton polynomials are $Q$-closed. Then, after modding out by $Q$-exact operators,
all cohomology classes of the graviton operators are the {\bf graviton cohomologies}.
For the $\SU{N}$ gauge theory, the sum $\oplus_k S_k$ for the single gravitons
should only run from $2 \leq k \leq N$.
$S_1$ is void because $\SU{N}$-adjoint matrices are traceless,
and $S_k$ with $k > N$ is duplicate because $u_{k > N}$ can always be written
in terms of $u_{k \leq N}$, due to {\bf trace relations} between matrices.
It is for the exact same reason that the $\frac12$-BPS chiral primaries terminated at $\tr{Z^k}$
in Section \ref{sec:halfBPS}, but this time generalized into
totally symmetrized matrix products \eqref{def-uk}.

This is not the only consequence of trace relations.
Even if one starts with
\be\label{single-gravitons}
\text{single graviton cohomologies:}~~ \bigoplus_{k=2}^N S_k~,
\ee
to generate all (multi-)graviton cohomologies,
there will be trace relations between the multi-trace operators.
Trace relations are plain mathematical identities involving multi-trace structures of a set of
more than $N$ matrices, where each matrix is $N \times N$.
An example is
\be
2 \trb{X_{(1} \cdots X_{4)}} = \trb{X_1 X_{(2}} \cdot \trb{X_3 X_{4)}}~,
\ee
that holds between any four traceless $N \times N$ ($N \leq 3$) matrices $X_{1,2,3,4}$.
It is trivial to show the identity by writing down all matrices in terms of their components.
Trace relations can involve fermionic matrices as well,
provided that signs are adjusted appropriately.
So the graviton cohomologies at finite $N$ must be de-duplicated modulo trace relations.
That is, linear combinations of graviton cohomologies that become $Q$-exact due to
trace relations, should be projected away.
Such de-duplication is conceptually a straightforward algebraic procedure:
one can simply expand the graviton operators as well as the basis of $Q$-exact operators in the
same charge sector into polynomials of the matrix components
and find linear dependences between the polynomials.
However, it quickly becomes extremely costly computationally.\footnote{See e.g.
\cite{Caputa:2025ikn,deMelloKoch:2026plq} for some up-to-date discussions on trace relations.}

\begin{figure}
\begin{center}
\includegraphics[height=0.2\textheight]{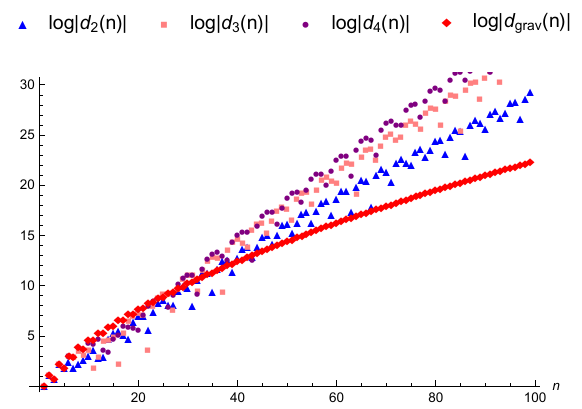}
\caption{\label{fig:Murthy2} Series coefficients of the index $Z_N$ for $N=2,3,4$ and for $N=\infty$.
Brought from Fig. 4 of \cite{Murthy:2020scj}.}
\end{center}
\vspace{-3mm}
\end{figure}

At any rate, trace relations linearly relate some graviton cohomologies that are generated by
single gravitons $S_k$, reducing the number of independent graviton cohomologies
compared to the corresponding number in a world without trace relations.
The latter world is not so fictitious. For cohomologies made of finite numbers of letters,
there are no trace relations if $N$ is taken to be sufficiently large.
The effect of trace relations is clearly visible in the finite-$N$ computation of the index \cite{Murthy:2020scj,Agarwal:2020zwm},
in particular in Figure \ref{fig:Murthy2} which repeats Figure \ref{fig:Murthy} to spare scrolling.
It shows in log scale (absolute values of) the series coefficients of the index
when expanded in the universal fugacity $t$
conjugate to the overall charge $j = 2(Q_1+Q_2+Q_3)+3(J_1+J_2)$ (see \eqref{def-unrefZ}),
for finite values of $N=2,3,4$ and for $N=\infty$.
In the latter case, the coefficients at finite charges (or, orders)
are identical to that of the gas of graviton index \eqref{KMMR-index-rep}.
Coefficients of finite-$N$ indices start to deviate from the $N\to\infty$ numbers at order $j = 2N+2$,
because that is where the trace relations between $N+1$ scalars come in.
At small charges (along the horizontal axis) after this point,
the finite-$N$ coefficients become smaller compared to the $N \to \infty$ limit shown in red dots,
indicating de-duplications by trace relations.\footnote{This is only a schematic argument,
because the index coefficients tell the number of bosons minus the number of fermions
at each microcanonical charge, and a de-duplication at the other statistics
may increase the series coefficient.
This does not affect the essential picture, as the $N=\infty$ graviton cohomologies
before de-duplications are already insufficient for black hole entropy regardless of the signs.}
However, the finite-$N$ coefficients start to increase fast, and soon enough they far exceed
the $N \to \infty$ coefficients at larger charges.
This is indeed expected from the modern computation of indices,
which tells that the series coefficients of indices grow fast enough to account for black hole entropy
in the regime $j \gtrsim N^2$.

%

This could only mean one thing: there must be another class of $Q$-cohomologies.

Let us first observe a property of the graviton cohomologies.
Nowhere in arguing that $u_k$ in \eqref{def-uk} and its descendants are $Q$-cohomologies,
had we imposed the size of the matrices.
They are $Q$-closed regardless of the value of $N$, although multi-gravitons (either each operator alone
or some linear combinations thereof) may become $Q$-exact due to trace relations.
In other words, given a graviton cohomology at some value of $N$,
the series of operators at increasingly larger values of $N$ that keep the same multi-trace structure,
will always represent $Q$-cohomologies in the respective theories.
This is the defining property of {\bf monotone cohomologies} \cite{Chang:2024zqi}.

The other class of $Q$-cohomologies should not have this property.
If they do, they must contribute to the index at all values of $N$ at the fixed order $j$,\footnote{Unless
they always come in pairs such that they cancel within the index, in which case it would rather be
more reasonable to believe that they will lift anyway.}
but that part of the indices are already saturated by the graviton cohomologies.
A holographic dual and thus somewhat heuristic argument would be that in the
extremely weakly interacting gravity theory (i.e. very small Newton constant $G_N$),
non-interacting gas of supergravitons should be an accurate description of the spectrum.
Therefore, the new class of cohomologies must stop being a $Q$-cohomology
when $N$ is sufficiently increased (because $G_5 \sim \frac{1}{N^2}$).
Such cohomologies are called most honestly {\bf non-graviton} cohomologies,
or {\bf black hole} cohomologies with a caveat that non-gravitons should typically be black holes.
More recently, they have been named {\bf fortuitous} cohomologies \cite{Chang:2024zqi}.

How can an operator be fortuitous?
Trace relations are examples of multi-trace operators vanishing for small matrix sizes,
thus reducing the number of independent cohomologies for smaller $N$.
For fortuity we seem to need vanishing in the opposite direction,
i.e. cohomologies that vanish for larger $N$.
The resolution is simple. It's not that the operator $\cO$ vanishes at large $N$.
Instead, it's the $Q \cO$ that vanishes at small $N$.
That is, if the $Q$-image $Q \cO$ is itself a trace relation so that it vanishes for some $N \leq N_*$,
then its pre-image $\cO$ is $Q$-closed only due to the trace relation.
It is exactly the type of operator that stops being a $Q$-cohomology for $N > N_*$,
where the trace relation no longer holds up.
It was a $Q$-cohomology \emph{by fortune} only for small $N$ where the trace relation
made it $Q$-closed. It was fortuitous.

A bit technical remark.
Note that an operator may belong to a monotone cohomology even though the operator verbatim
stops being $Q$-closed for some higher $N$.
For example, there could be an operator that is cohomologous to one of the graviton polynomials,
only thanks to a trace relation at some finite $N$.
This operator belongs to the monotone cohomology at small $N$, but for larger $N$
it may stop being cohomologous to the graviton polynomial and open its own fortuitous cohomology.
Thus, at a given $N$, one should first define a set of operators that are $Q$-closed for
any higher $N$, and then define monotone cohomologies by their cohomology classes.
Then, fortuitous cohomologies are defined as the cohomology classes that are \emph{not}
monotone cohomologies.
It should \emph{not} be defined as operators that stop being $Q$-closed for large $N$
and their cohomology classes.
It is true that any operator in a fortuitous cohomology will stop being $Q$-closed
if we consider the same multi-trace operator at larger $N$.
However, it is not always the case that any operator in a monotone cohomology will stay $Q$-closed.

\subsection{Fortuity in $\cN=4$ SYM}\label{sec:SYMfortuity}

The precise classification between monotone and fortuitous cohomologies
in a form that is applicable to a variety of theories has been formulated only recently.
However, the goal of finding a cohomology class in the $\cN=4$ SYM apart from
any of the graviton operators, was attempted far earlier \cite{Grant:2008sk,Chang:2013fba}.
Given how crudely the graviton cohomologies are defined,
i.e. simply as cohomologies generated by \eqref{def-uk} and its descendants,
they turned out to be incredibly saturating at low orders.
It was only in 2022 \cite{Chang:2022mjp,Choi:2022caq} that the first non-graviton
cohomology was written down.
Well, having started is already halfway through.\footnote{A Korean proverb.}
Now sitting at 4 years since the first fortuitous cohomology, much progress has piled up.

In this subsection, I give an up-to-date summary of what is known about
fortuitous cohomologies in $\cN=4$ SYM.
I will restrict to the classical cohomologies in this subsection.
That is, I will keep neglecting the higher orders as in \eqref{Q0action}.
Quantum corrections will be the subject of Section \ref{sec:qfortuity}.
After introducing some ingredients needed to understand the methodology,
we present the main results for gauge groups $\SU{2}$, $\SU{3}$ and $\SU{4}$,
mostly in the BMN subsector that will be defined in Section \ref{sec:introBMN}.
Along the way, we introduce a few themes such as the graviton Coulombness assumption
and brane-fused black hole operators.
Finally in Section \ref{sec:hairy} we briefly discuss physical implications of the fortuitous
cohomologies on hairy black holes.

\subsubsection{Quantum Numbers and the BMN Subsector}\label{sec:introBMN}

Before we start discussing the cohomologies, we need shelves to store them,
namely the quantum numbers to label and organize the cohomologies.
These include the Cartans of the $\cN=4$ superconformal algebra
mentioned before (e.g. see Table \ref{tab:fvm}), plus a few.

Bosonic subgroups of the superconformal group are the Lorentz group $\SO{4}$
and the R-symmetry group $\SU{4} \sim \SO{6}$,
leading to two angular momenta $J_{1,2}$ and three R-charges $Q_{1,2,3}$.
We often use the sum over two angular momenta as \emph{the} angular momentum: $J = J_1+J_2$.
As in \eqref{def-unrefZ}, we define the overall charge
\be\label{def-j}
j \equiv 2(Q_1+Q_2+Q_3)+3(J_1+J_2)~.
\ee
This is the only combination (up to scaling) that treats $J_{1,2}$ and $Q_{1,2,3}$ equally
among themselves, that commute with the supercharge so that it can be used in the index.
It is always non-negative, so it serves well as the one number to grade the operators
from the simplest to the more complicated.

The combination $J_1 - J_2$ commutes with the chosen component of the supercharge $Q$.
Thus, $Q$-cohomology that we study will always organize into representations of the
$\SU{2}$ whose Cartan is $J_1 - J_2$.
In addition, the differences $Q_1-Q_2$ and $Q_2 - Q_3$ commute with $Q$.
As a result, all cohomologies organize into representations of an $\SU{3}$
where $[Q_1 - Q_2, Q_2 - Q_3]$ plays the role of Dynkin labels.
This is the commuting subgroup $\SU{3}_R$ of the R-symmetry $\SU{4}$.
It is efficient to always group the cohomologies into irreps of this $\SU{2} \times \SU{3}_R$.
It is (a subgroup of) the bosonic subgroup of the commuting subgroup $\PSU{1,2|3}$
of the superconformal group.
Cohomologies further tie up into representations of this supergroup,
so it is an efficient organizing principle to only think of the superconformal primaries
as the genuine cohomologies, and think of everything else as being implied.

Within the first interacting order that we are focusing on in this subsection,
i.e. as far as we are interested in classical $Q$-cohomologies,
{\bf number of letters} $Y$ inside an operator is a well-defined quantum number.
Each BPS letter ($\phi$, $\psi$, $\lambda$, $f$) as well as its derivatives
contribute $Y=1$ to the operator.
Operators with different $Y$ are never linearly related, including via trace relations,
which is why it can be used to separate charge sectors.
Note from \eqref{Q0action} that the (classical) supercharge $Q$ should also carry $Y=1$.
This charge, that is a valid quantum number only in the classical level, has been known
as the bonus symmetry $\UU{1}_Y$ \cite{Intriligator:1998ig,Chang:2013fba}.

Then, we can define another combination called the {\bf BMN level}
\be\label{def-dBMN}
d_{\rm BMN} \equiv Q_1+Q_2+Q_3 + \frac{J_1 + J_2}{2} - Y~.
\ee
$\phi$, $\psi$ and $f$ carry $d_{\rm BMN} = 0$ while the gaugino $\lambda$ and a
derivative carry $d_{\rm BMN} = \frac12$.\footnote{The half-integer normalization for
$d_{\rm BMN}$ is convenient for quantum corrections in Section \ref{sec:qfortuity}.
Note that a cohomology has a half-integer $d_{\rm BMN}$ if and only if $J_1 - J_2$ is odd.}
\eqref{Q0action} implies that $Q$ is also neutral: it has $d_{\rm BMN} = 0$.
This means that we can consistently define a subset of classical cohomologies that has
$d_{\rm BMN} = 0$, called the {\bf BMN subsector} of the $\cN=4$ SYM
\cite{Berenstein:2002jq,Kim:2003rza}.
$Q$ maps operators within the subsector to operators within the subsector.
As a byproduct, $J_1 = J_2$ always in the subsector.
Because derivatives are not allowed in the BMN subsector,
the set of BPS letters and even the set of single graviton operators are finite.
The BMN single gravitons are the $u_k$ already defined in \eqref{def-uk}
and their descendants $v_k$ and $w_k$: ($k = 2,3, \cdots , N$ for the $\SU{N}$ gauge)
\bea\label{def-uvw}
(u_k)^{i_1 \cdots i_k} &\equiv& \trb{ \phi^{(i_1} \cdots \phi^{i_k)} }~, \\
(v_k)^{i_1 \cdots i_{k-1}}{}_j &\equiv& \trb{ \phi^{(i_1} \cdots \phi^{i_{k-1})} \psi_j }
- \frac{1}{k+1} \sum_{p=1}^{k-1} \delta^{i_p}_j \,
\trb{ \phi^{(i_1} \cdots \phi^{i_{p-1}} \phi^{i_{p+1}} \cdots \phi^{i_{k-1}} \phi^{a)} \psi_a }~, \nn\\
(w_k)^{i_1 \cdots i_{k-1}} &\equiv& \trb{ \phi^{(i_1} \cdots \phi^{i_{k-1})} f }
+ \frac12 \sum_{p=1}^{k-1} \epsilon^{mn(i_p}
\trb{ \phi^{i_1} \cdots \phi^{i_{p-1}} \psi_m \phi^{i_{p+1}} \cdots \phi^{i_{k-1})} \psi_n }~. \nn
\eea
The second term for $v_k$ is simply a trace subtraction to ensure $(v_k)^{j i_1 \cdots i_{k-2}}{}_j = 0$. 
Despite the finiteness of generators, the BMN subsector is still large enough
to contain black holes \cite{Choi:2023vdm} and the smallest fortuitous cohomology
belongs to this subsector anyway.
Thus, most of the progress in the $\cN=4$ SYM
that we will review shortly has been made within this subsector.
Note that quantum corrections to the supercharge will break the bonus symmetry
$\UU{1}_Y$ and hence mix up the BMN levels;
the $n$'th order quantum correction raises $d_{\rm BMN}$ by $n$ \cite{Kim:2026rnx}.
Therefore, it is necessary to look outside of the BMN sector to study quantum corrections.

The basic quantum numbers of BPS letters as well as the derived ones just discussed,
are summarized in Table \ref{tab:fields}.
\begin{table}[t]
\begin{center}
\begin{tabular}{| c || c | c | c | c | c || c | c | c |}
\hline
Letter & \hspace{0.3cm}$Q_{m}$\hspace{0.3cm} & \hspace{0.12cm}$Q_{m+1}$\hspace{0.12cm} & \hspace{0.12cm}$Q_{m+2}$\hspace{0.12cm} & $\! J \!\equiv\! J_1 \!+\! J_2 \!$ & $J_1-J_2$ &
\hspace{0.3cm}$j$\hspace{0.3cm} & \hspace{0.3cm}$Y$\hspace{0.3cm} & \hspace{0.1cm}$d_{\rm BMN}$\hspace{0.1cm} \\
\hline
$\phi^m$ & 1 & 0 & 0 & 0 & 0 & 2 & 1 & 0 \\
$\psi_m$ & $-\frac12$ & $\frac12$ & $\frac12$ & 1 & 0 & 4 & 1 & 0 \\
$f$ &0 & 0 & 0 & 2 & 0 & 6 & 1 & 0 \\
\hline
$\lambda_{\pm}$ & $\frac12$ & $\frac12$ & $\frac12$ & 0 & $\pm 1$ & 3 & 1 & $\frac12$ \\
$\partial_{\pm}$ & 0 & 0 & 0 & 1 & $\pm 1$ & 3 & 0 & $\frac12$ \\
\hline
\end{tabular}
\caption{Quantum numbers of the BPS letters in and outside of the BMN subsector.
The subscripts $m=1,2,3$ for $Q$ are written modulo 3.}\label{tab:fields}
\end{center}
\end{table}

On top of all the continuous symmetries and quantum numbers, there is a discrete
{\bf charge conjugation symmetry} $\cC$ \cite{Beisert:2004ry,Zwiebel:2011wa,Gomis:2025gzb}
valid at all coupling (hence not necessarily within the classical cohomologies).
It acts on the BPS letters simply as
\begin{equation}
    \cC : \phi^m \to -(\phi^m)^T ~, \quad
    \psi_m \to - (\psi_m)^T ~, \quad
    f \to -f^T ~, \quad
    \lambda_{\dot{\alpha}} \to - (\lambda_{\dot{\alpha}})^T~.
\end{equation}
Here, $(\cdot)^T$ denotes the matrix transpose, thus $\cC$ acts on a trace of $Y$ letters as
\begin{equation}
\cC: \tr\left(L_1 L_2 \cdots L_Y\right) ~\to~ (-1)^{Y+n_f(n_f-1)/2} \tr\left(L_Y \cdots L_2 L_1\right)~.
\end{equation}
Note that each letter produced a minus sign (hence $(-1)^Y$ overall),
and the transpose reversed the order within a trace.
If that implies reversing the order between a pair of fermionic letters, another sign is produced.
If there are $n_f$ fermionic letters in the trace, that factor is $(-1)^{n_f(n_f-1)/2}$.
Since $\cC^2$ is the identity, the space of all operators can be divided into
two eigenspaces with eigenvalues $\pm 1$.
Note that the primary graviton $u_k$ \eqref{def-uk} has the $\cC$-parity $(-1)^k$.
Since $\cC$ commutes with the superconformal algebra,
all of its superconformal descendants carry the same $\cC$-parity.
Thus, all graviton cohomologies (including multi-gravitons) carry definite $\cC$-parity $(-1)^Y$,
where $Y$ is the number of letters in its classical level.

It follows that if a cohomology carries the opposite $\cC$-parity to what a graviton cohomology
with same set of charges would carry, then it is necessarily fortuitous.
This makes $\cC$-parity another useful organizing principle for cohomologies.
It is interesting to ask if the converse holds \cite{Kim:2026mch}.
That is, do all fortuitous cohomologies carry $\cC$-parity opposite to gravitons?
There is no definite reason that it should be true, and in fact, counterexamples were found
recently \cite{Li:2026eub}.
We will come back to this point at the end of Section \ref{sec:qfortuity}.

\subsubsection{The Census}

We are finally ready to start counting the monotones and the fortuitous.
To consider a finite number of operators at a time by maximally utilizing selection rules,
we should work by {\bf charge sectors}.
A charge sector is the smallest block of operators that can be kinematically mixed by
the (classical) supercharge $Q$.
That is the space of all operators that share
the same set of five superconformal quantum numbers $Q_{1,2,3}$ and $J_{1,2}$,
as well as the number of letters $Y$ and the parity $\cC$-eigenvalue.
Given a charge sector labeled by these numbers, $Q$ will map the operators to
another charge sector labeled by $Q_{1,2,3} + \frac12$, $J_{1,2} - \frac12$,
$Y+1$ and the same $\cC$-eigenvalue.
Note that the combinations $Q_1 - Q_2$, $Q_2 - Q_3$ and $J_1 - J_2$ have not shifted,
so representations under the $\SU{2} \times \SU{3}_R$ bosonic subgroup are preserved
under the $Q$-action, as they should. So is $j$ \eqref{def-j}.
Any operator in the `target' charge sector cannot be ruled out \emph{kinematically} from being
a $Q$-image of an operator in the `origin' charge sector;
there is no selection rule to further separate the charge sectors.
This is what I mean by the smallest block.

\begin{figure}
\begin{center}
\includegraphics[width=0.95\textwidth]{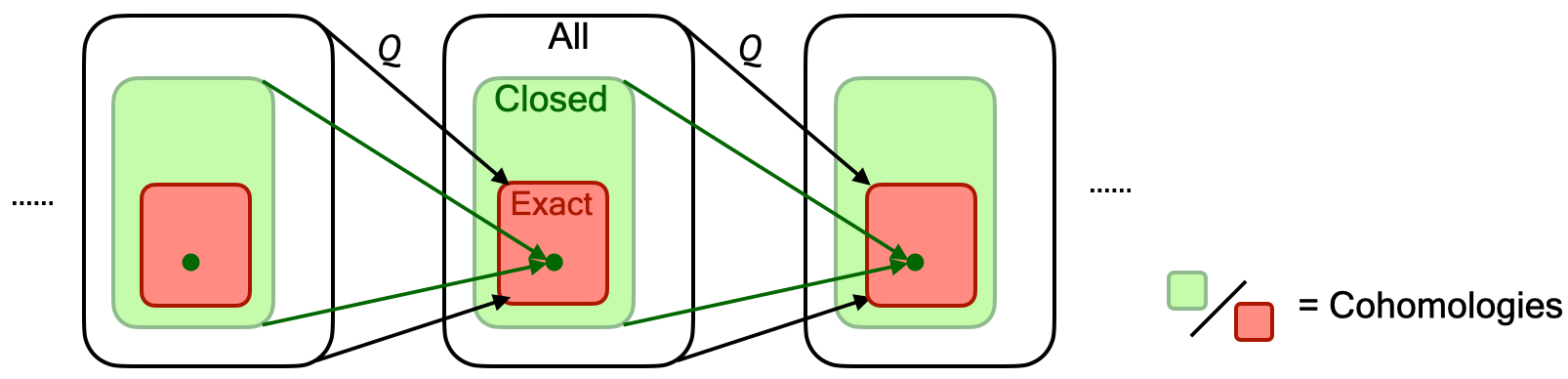} 
\caption{\label{fig:cochain} A co-chain complex, where the map $Q$ at each link
defines $Q$-closed subspace, $Q$-exact subspace and thus $Q$-cohomology space
at each charge sector.}
\end{center}
\vspace{-3mm}
\end{figure}

There will be a series of charge sectors that are chained up under the action of $Q$,
sometimes called the co-chain complex.
The chain is always finite, since all sectors must share a common value of $j$
but the number of letters $Y$ increases every step,
and $Y$ cannot be arbitrarily large for a fixed $j$.
Along the chain, one can write down all combinatorially possible multi-trace operators
in each charge sector.
Then one can act $Q$ on every operator in each charge sector to map to the sector next to it.
The kernel of the map will be the space of $Q$-closed operators in the origin charge sector,
and the image will be the space of $Q$-exact operators in the target charge sector.
Then in each charge sector, one can take the quotient space of the closed mod the exact,
to obtain the space of cohomologies.
Note that the exact space is always a subset of the closed space due to $Q^2 = 0$.
See Figure \ref{fig:cochain}.
Of course, it is practical to build a basis in each sector and work on them.
That is, we build a basis of linearly independent operators in each charge sector.
Then at each link on the chain, $Q$ is written as a matrix,
then one can compute the null space as well as obtain the basis of the image.

Working upwards in the overall charge $j$, one can visit all or selected charge sectors
to count the independent number of cohomologies,
i.e. the rank of the closed space minus the rank of the exact space, at each charge sector.
It is like running a {\bf census}.

Then, one should repeat the same census, but this time only counting graviton operators
(modding out by exact operators should still use all exact operators, not only gravitons).
This will yield analogous numbers of graviton cohomologies in the charge sectors.
Finally, the difference between the number of all cohomologies and that of graviton cohomologies,
will produce the number of fortuitous cohomologies at each charge sector.
This --- how many fortuitous cohomologies at which charge sector --- is the final product of the census.

\subsubsection{$\SU{2}$}\label{sec:SU2}

We now present results in the simplest non-trivial gauge group $\SU{2}$.
Although some results are available outside of the BMN sector \cite{Choi:2023znd},
they are rather chaotic so here we only discuss the BMN sector.

Graviton cohomologies in the BMN sector of the $\SU{2}$ gauge theory have been counted
analytically to all orders. The analytic success is partly due to a graviton Coulombness assumption.
The assumption is that, a graviton operator is $Q$-exact if and only if it vanishes on the Coulomb branch,
i.e. when every gauge-adjoint BPS letter is substituted by a diagonal matrix instead of the full $\SU{N}$ matrix.
For the $\SU{2}$ gauge, it means that each BPS letter is represented by a single eigenvalue,
e.g. $\phi^m = {\rm diag} ( (\phi^m)_1, -(\phi^m)_1)$.
It is an extremely simple diagnosis of $Q$-exactness of graviton operators,
that makes it possible to count the graviton cohomologies at all orders by hand
(Appendix C of \cite{Choi:2023znd}). Note that graviton operators are automatically $Q$-closed,
so the exactness test is the only difficulty in counting graviton cohomologies.
Alas, this assumption was too good to be true.
It has been disproved for the $\SO{7}$ gauge theory in \cite{Chang:2025mqp}
(see also \cite{Choi:2025bhi,Kibe:2026qid}),
and for the $\SU{3}$ and $\SU{4}$ theories in \cite{Kim:2026mch,Github:2026},
ending a long confusion ever since \cite{Kinney:2005ej}.
However, the assumption withstands exceptionally with the $\SU{2}$ gauge,
see Section 3.1 of \cite{Kim:2026mch} for a proof.

Meanwhile, the index that does not distinguish gravitons vs. fortuitous,
can be computed by a matrix integral akin to Section \ref{sec:index1}.
In fact, it can be computed exactly to all orders, because the finiteness of BPS letters
makes it possible to evaluate the matrix integral from a finite number of residues.
Specifically, one would use the formula \eqref{The-Index-0} for the index with
$\chi_{\rm adj.}$ now referring to $\SU{N}$, and the single particle index $z_B - z_F$
corresponding to (the upper, BMN block of) Table \ref{tab:fields}:
\be
Z_{\rm BMN} = \int [dU] \cdot \PEb{\left( 1 - \prod_m (1-t^2 \xi_m ) \right) \cdot \chi_{\rm adj.}}~,
\ee
where $t$ and $\xi_m$ subject to $\xi_1 \xi_2 \xi_3 = 1$ are fugacities conjugate to
the total charge $j$ and three $R$-charges $Q_m$.\footnote{Recall that the
superconformal index may depend on 4 independent fugacities at maximum.
In the BMN sector $J_1 = J_2$, which brings it down to 3.}

Then subtracting the graviton counts, one obtains the {\bf non-graviton index}
\be\label{SU2-BMN-index}
  Z_{\rm BMN}-Z_{\rm grav}=-\frac{t^{24}}{1-t^{12}}
  \cdot \prod_{m=1}^3(1 - t^2 \xi_m) \cdot 
  \prod_{m=1}^3\frac{1}{(1-t^8 \xi_m)}~,
\ee
The three factors, from right to left, imply the followings.
\begin{itemize}
\item The third factor, which is a triple geometric series, suggests that
every fortuitous cohomology can be multiplied by any numbers of the graviton
$(w_2)^m = \trb{ \phi^{m}f + \frac12 \eps^{mnp} \psi_n \psi_p }$ (see \eqref{def-uvw} for the definition)
to produce new fortuitous cohomologies.
Its physical interpretation will be discussed in Section \ref{sec:hairy},
and more about this dressing will appear in \cite{myWIP}.

\item The second factor is the superconformal descendant factor.
Recall that all fortuitous (as well as monotone) cohomologies should organize in representations
of the commuting subgroup $\PSU{1,2|3}$.
A generic multiplet of this group consists of a primary and 7 descendants obtained by
applying three nilpotent supercharges $Q^m_+$ (when restricted to the BMN subsector),
precisely represented by this product.

\item Up to the superconformal descendants and $w_2$ factors, the first factor is the
{\bf core primary fortuitous} cohomologies.
There is one such cohomology at every 12 order starting from 24, and they are all fermionic.

\end{itemize}
The bottom line is that a single infinite tower of core primary fortuitous (black hole) cohomologies,
together with its descendants and versions with $w_2$-dressings,
make up all of fortuity in the $\SU{2}$ gauge theory in the BMN sector.
The first of them was found in \cite{Chang:2022mjp,Choi:2022caq}:
\be\label{theO0}
\cO_{24}^{(2)} = \eps^{a_1 a_2 a_3}
\tr (\phi^m \psi_{a_1}) \tr (\phi^n \psi_{a_2}) \tr (\psi_m \psi_n \psi_{a_3})~,
\ee
and the rest of the tower was written in \cite{Choi:2023znd}:
\begin{eqnarray}
  \mathcal{O}_{24+12n}^{(2)} \!\!&=&\!\!
  \tr [ff]^n \eps^{c_1c_2c_3} \tr [\phi^a \psi_{c_1}] \tr [\phi^b \psi_{c_2}] \tr [\psi_a \psi_b\psi_{c_3}] \nn\\
  &&\!\! +n \tr [ff]^{n-1} \eps^{b_1b_2b_3}\eps^{c_1c_2c_3} \tr [f \psi_{b_1}] \tr [\phi^a \psi_{c_1}] \tr [\psi_{b_2} \psi_{c_2}]
  \tr [\psi_a \psi_{b_3} \psi_{c_3}] \\
  &&\!\! -{(\textstyle\frac{n}{72}+\frac{n^2-n}{108})}
  \tr [ff]^{n-1}\eps^{a_1a_2a_3}\eps^{b_1b_2b_3}\eps^{c_1c_2c_3}
  \tr [\psi_{a_1}\psi_{b_1} \psi_{c_1}] \,\tr [\psi_{a_2} \psi_{b_2} \psi_{c_2}]
  \tr [\psi_{a_3}\psi_{b_3} \psi_{c_3}]~. \nn
\end{eqnarray}
Note that up to some (not so simple) additions, the infinite series $\mathcal{O}_{24+12n}^{(2)}$ is obtained by
multiplying the first $\mathcal{O}_{24}^{(2)}$ by factors of $\tr [ff]$,
although this does not imply anything physical on the nose.

\eqref{SU2-BMN-index} is only an index. Although the aforementioned family
accounts for all cohomologies that are visible in the index,
it does not preclude extra cohomologies that cancel among themselves in the index.
A recent matrix bootstrap approach on $\SU{3}_R$ singlets \cite{Chen:2026brc} slightly favors the
completeness of \eqref{SU2-BMN-index},
and \cite{Li:2026eub} precludes such cancelled cohomologies up to $j=33$.

Outside of the BMN sector, there should first be non-BMN descendants of the BMN primary $\mathcal{O}_{24}^{(2)}$.
Then, two core primaries, at $j=39$ and $j=40$ respectively, were identified \cite{Li:2026eub}.
The latter of the two carries the same $\cC$-parity as gravitons in the same charge sector,
as we will come back to at the end of Section \ref{sec:qfortuity}.

\subsubsection{$\SU{3}$ and Brane-Fused Black Hole Operators}\label{sec:SU3}

For the $\SU{3}$ gauge group, even within the BMN subsector the computational difficulty of the problem surges.
One big disadvantage, among others, is that the graviton Coulombness assumption breaks down
with specific counterexamples such as
$\eps_{a_1a_2a_3} (u_2)^{a_1b}{(v_2)^{a_2}}_b{(v_3)^{a_3c}}_{d}{(v_2)^{d}}_c$
and ${(v_2)^{a}}_b{(v_2)^{b}}_c{(v_2)^{c}}_d{(v_2)^{d}}_e{(v_2)^{e}}_a$ being not $Q$-exact,
even though they vanish if one substitutes the BPS letters by diagonal matrices.
For this reason, the census has been run in \cite{Kim:2026mch} only up to $j=34$
and in selected charge sectors in $j=36$.

The census over the BMN subsector has identified seven primary fortuitous cohomologies,
counting a single $\SU{3}_R$ representation as one and not counting the descendants that are implied.
They can be organized into three classes:\footnote{Four or two instances for the first two classes
might not be enough to claim a tower that will continue for larger $m$.
The tower structure has been suggested by \cite{Choi:2023vdm} which performed the
census up to $j=54$ with the incorrect Coulombness assumption.
Although its results should be taken with care, it is suggestive that fortuitous cohomologies
generally appear in towers with increasing first $\SU{3}_R$ Dynkin label.
Then, both infinite towers of cohomologies were actually constructed \cite{deMelloKoch:2024pcs,Kim:2026mch}
as we will shortly review.}
\begin{enumerate}
\item A fermionic tower $[m,0]$ (under the $\SU{3}_R$ global symmetry) at order $j=24+2m$,
$J=5$ and $Y = 7+m$ for $m=3,4,5,6$, (hence 4 instances starting from $j=30$)

\item A bosonic tower $[m,1]$ at $j=28+2m$, $J=6$, $Y=8+m$ for $m=3,4$, (hence 2 from $j=34$)

\item A fermionic singlet $[0,0]$ at $j=36$, $J=7$, $Y=11$.
\end{enumerate}
This makes the smallest fortuitous cohomology within the BMN subsector, at $j = 30$,
a non-singlet in the global symmetry.
The infinite tower of such fortuitous cohomologies of class 1 has been explicitly constructed in
\cite{deMelloKoch:2024pcs}, and the infinite tower of class 2 in \cite{Kim:2026mch},
with an interesting interpretation as a brane-fused black hole operator as we will shortly review.
The singlet in the class 3 is lifted by quantum corrections, as we will discuss in Section \ref{sec:qfortuity}.

I now review the concept of the {\bf brane-fused black hole operators}
\cite{deMelloKoch:2024pcs,Kim:2026mch},
that was used to construct the fortuitous cohomologies of classes 1 and 2 as well as their infinite extensions.
This will be a version with some technical subtleties removed,
see Section 2.3 of \cite{Kim:2026mch} for a full version.

The key idea is to restrict components of a given operator.
Substituting a diagonal matrix instead of every full $\SU{N}$ matrix, that I mentioned above, is one example.
It amounts to simply turning off the off-diagonal components of gauge-adjoint matrices.
What we will do here, is to restrict every $\SU{N}$ matrix into an $\SU{N-1} \times \UU{1}$,
i.e. a block-diagonal form with one $(N-1) \times (N-1)$ block and one $1 \times 1$ block.
If two operators $\cO_1$ and $\cO_2$ satisfy $Q \cO_1 = \cO_2$, the same relation must hold 
even if we make such a restriction; we are simply turning off the same set of terms on both sides.
This provides a shortcut for proving or disproving $Q$-exactness of an operator.
If an operator $\cO_2$ does not satisfy $Q \cO_1 = \cO_2$ for any $\cO_1$ with restricted components,
turning on all components will not create such an operator $\cO_1$.
This would prove that $\cO_2$ is \emph{not} $Q$-exact.\footnote{Different types of restrictions
can be made. For example, \cite{Kibe:2026qid} utilized restricting to non-Cartan components;
the positive and negative roots in the Lie algebra sense.
It is also possible to restrict global symmetry components.
I thank Tanay Kibe, Sam van Leuven and Kayleigh Mathieson for related discussion.}
The converse does not hold, so this does not provide a shortcut for proving that an operator is $Q$-exact.

Specifically, we restrict a generic $\SU{3}$-adjoint field $\phi$ into the $\SU{2} \times \UU{1}$ subgroup
\be\label{3-2-1-decompose}
\phi = \sum_{A=1}^8 \phi^A T^A
~\xrightarrow{~\SU{2} \times \UU{1}~}~
\sum_{A=1}^3 \phi^A T^A + \sqrt{3} \, \hat\phi \, T^8~,
\ee
where $T^A$ are the Gell-Mann matrices, or in matrix form,
\be\label{3-2-1-decompose-mat}
    \phi ~\xrightarrow{~\SU{2} \times \UU{1}~}~
    \begin{pmatrix} \phi |_{\SU{2}} & 0 \\ 0 & 0 \end{pmatrix} +
    \hat\phi \begin{pmatrix} 1 & 0 & 0 \\ 0 & 1 & 0 \\ 0 & 0 & -2 \end{pmatrix}~,
\ee
and denote the lone $\UU{1}$ component with a hat.
For definiteness we focus on the $\SU{3}$ gauge, but it is completely straightforward
to extend to any $\SU{N} \to \SU{N-1} \times \UU{1}$,
or even $\SU{4} \to \SU{2} \times \UU{1} \times \UU{1}$.
To make further simplifications, it is practical to set $\hat{f} = 0$,
i.e. restrict the gauge field strength $f$ into $\SU{2} \subset \SU{3}$.
Sometimes we also set $\hat{\psi} = 0$, allowing $\UU{1}$ components only for the scalars.

Upon the restriction, an operator will become a sum of many terms,
each corresponding to a tuple of choices between which part ($\SU{2}$ or $\UU{1}$),
i.e. which of the two terms in \eqref{3-2-1-decompose} or \eqref{3-2-1-decompose-mat},
to take for each field.
Since the abelian $\UU{1}$ components evade the traces, the $\SU{3}$ operator will now
become a combination of $\SU{2}$ operators with $\UU{1}$ components acting as
numerical coefficients.
For instance, (note that $\tr{[\phi^{k}]}_{\SU{2}} = 0$ and
$ \tr{[\phi^{(i}\phi^j\phi^{k)}]}_{\SU{2}} = 0$)
\begin{align}\label{u2u3decompose}
\begin{split}
 \tr{[\phi^{(i}\phi^{j)}]}
 &~\xrightarrow{~\SU{2} \times \UU{1}~}~
 \tr{[\phi^{(i}\phi^{j)}]}_{\SU{2}} + 6 \hat\phi^{i} \hat\phi^{j}~, \\
 \tr{[\phi^{(i}\phi^j\phi^{k)}]}
 &~\xrightarrow{~ \SU{2} \times \UU{1}~}~
 3\hat\phi^{(i} \tr{[\phi^j\phi^{k)}]}_{\SU{2}}
 - 6\hat\phi^{(i} \hat\phi^{j} \hat\phi^{k)}~.
\end{split}
\end{align}

The restriction is entirely about the gauge group, which commutes with the global symmetry
group $\SU{3}_R$. Thus, the operator after the restriction should behave as the same
representation under the global symmetry as the original operator.
Schematically, for an operator with a definite irreducible representation $R$,
\begin{equation}\label{SU2U1-intoRs}
  \cO^{(3)} [R] ~\xrightarrow{~\SU{2} \times \UU{1}~}~
  \sum_{R_1 \otimes R_2 \supset R} \hat\cO [R_1] \, \cO^{(2)} [R_2]~,
\end{equation}
where each summand on the right-hand side is a product between
a $\UU{1}$ operator with some representation $R_1$ and an $\SU{2}$ operator with $R_2$,
appropriately tensor producted into the representation $R$.
Of course, that is only possible if the product representation $R_1 \otimes R_2$ contains $R$.

Importantly, the restriction preserves the $Q$-exactness property.
Therefore, if the original $\SU{3}$ operator is $Q$-exact, i.e.
$\cO^{(3)} [R] = Q {\scriptstyle\cO}^3 [R]$,
then the entire right-hand side of \eqref{SU2U1-intoRs} must also be a $Q$-exact operator.
Since $Q$ commutes with the global symmetry, and since it does not act on $\UU{1}$ components,
it follows that each and every $\SU{2}$ operator $\cO^{(2)} [R_2]$ that appears in the sum is $Q$-exact.
Conversely, if one finds one operator $\cO^{(2)} [R_2]$ in the summation that is not $Q$-exact,
it proves that the original operator $\cO^{(3)} [R]$ cannot be $Q$-exact.
Furthermore, fortuity of the $\cO^{(2)} [R_2]$ guarantees that the original $\cO^{(3)} [R]$ is also fortuitous.

In practice, after turning off the off-block-diagonal components
from the algebraic form of the $\SU{3}$ operator,
we collect the terms with certain powers of $\UU{1}$ components.
For example, once we have an $\SU{3}$ operator on the LHS with $R = [3,0]$,
we can collect terms with cubic powers of $\hat\phi^m$ but no $\hat\psi_m$ nor $\hat{f}$
(anticipating this, we could have turned them off from the beginning).
This corresponds to restricting $R_1 = [3,0]$ since the product between bosonic variables
$\hat\phi^m$ is necessarily symmetric:
the $\hat\cO$ part will be $\hat\phi^{(a} \hat\phi^{b} \hat\phi^{c)}$.
As a result, one obtains an $\SU{2}$ operator $\tilde\cT^{(ijk)}_{(abc)}$ with 3 upper and 3 lower indices:
\be\label{decompose30-1}
(\cO^{(3)})^{ijk} ~\xrightarrow{~\SU{2} \times \UU{1}~}~
\hat\phi^{a} \hat\phi^{b} \hat\phi^{c} \tilde\cT^{(ijk)}_{(abc)}
+ \text{(other powers of $\hat\phi$)}~.
\ee
$\tilde\cT^{(ijk)}_{(abc)}$ transforms under
$[3,0] \otimes [0,3] = [3,3] \oplus [2,2] \oplus [1,1] \oplus [0,0]$,
a collection of representations that may appear as $R_2$ in \eqref{SU2U1-intoRs}.
The reducible tensor $\tilde\cT$ can be written in terms of the irreducible ones.
Algebraically,
\be\label{30x03}
\tilde\cT^{(ijk)}_{(abc)} = \cT^{(ijk)}_{(abc)} + \delta^i_a \cT^{(jk)}_{(bc)}
+ \delta^{(ij)}_{(ab)} \cT^{k}_{c}  + \delta^{(ijk)}_{(abc)} \cT~,
\ee
where $\cT$'s without tildes represent irreducible representations, thus they are traceless.
For example, $\delta^a_j \cT^{(ijk)}_{(abc)} = 0$.
The four pieces of $\cT$ on the RHS correspond to the $\SU{2}$ operators $\cO^{(2)} [R_2]$
in \eqref{SU2U1-intoRs}, each with appropriate $R_2$.
To prove the non-$Q$-exactness of $\cO^{(3)}$, one only needs a single summand of
\eqref{SU2U1-intoRs} that is not $Q$-exact.
Let us choose $R_2 = [0,0]$, i.e. extract the last term $\cT$ of \eqref{30x03}, which is a singlet,
from the reducible tensor $\tilde\cT^{(ijk)}_{(abc)}$.
The only covariant and equivalent way to write a singlet with the latter tensor is,
of course, the full contraction $\cT = \tilde\cT^{(ijk)}_{(ijk)}$.
If this $\SU{2}$ operator is not $Q$-exact, it proves that
the original $\SU{3}$ operator $(\cO^{(3)})^{ijk}$ is also not $Q$-exact.

This idea was generalized in \cite{Kim:2026mch} to incorporate $\hat\psi_m$.
When we have $R = [3,1]$, we can collect terms with cubic powers of $\hat\phi^m$
and one factor of $\hat\psi_m$ (in this case we could have turned off only $\hat{f}$).
This corresponds to restricting $R_1 = [3,1]$.\footnote{This is not entirely true because
the tensor $\hat\phi^{(m_1} \hat\phi^{m_2} \hat\phi^{m_3)} \hat\psi_n$ is $[3,1] \oplus [2,0]$
before trace subtraction, and similarly $\hat\phi^{(m_1} \hat\phi^{m_2} \hat\phi^{m_3} \hat\phi^{m_4)}
\hat\psi_{n_1} \hat\psi_{n_2}$ also includes $[3,1]$.
This is the subtlety that I am skipping here and instead referring to \cite{Kim:2026mch}.}
As a result, one obtains an $\SU{2}$ operator $\tilde\cT^{b,(i_1 i_2 i_3)}_{(a_1 a_2 a_3),j}$
that transforms as $[3,1] \otimes [1,3]$,
\be\label{decomposen1-1}
(\cO^{(3)})^{i_1 i_2 i_3}_j ~\xrightarrow{~\SU{2} \times \UU{1}~}~
\hat\phi^{a_1} \hat\phi^{a_2} \hat\phi^{a_3} \hat\psi_b \tilde\cT^{b,(i_1 i_2 i_3)}_{(a_1 a_2 a_3),j}
+ \text{(other powers of $\hat\phi$, $\hat\psi$)}~.
\ee
This includes a singlet part, which can be extracted by nothing other than
$\cT = \tilde\cT^{j,(i_1 i_2 i_3)}_{(i_1 i_2 i_3),j}$.
Again, if this singlet $\SU{2}$ operator is not $Q$-exact, it proves that
the original $\SU{3}$ operator $(\cO^{(3)})^{i_1 i_2 i_3}_j$ is also not $Q$-exact.

Although we will come back to this point in Section \ref{sec:hairy},
let me quickly justify the name `brane-fused'.
For certain $\SU{3}$ operators, the $\SU{2} \times \UU{1}$ restriction technique discussed so far
results in the $\SU{2}$ singlet operator $\cT$ that is precisely the threshold fortuitous operator
in the $\SU{2}$ gauge theory, namely $\cO_{24}^{(2)}$ of \eqref{theO0}.
This completes the proof that the $\SU{3}$ operator is a fortuitous cohomology.
On the other hand, the scalar $\uu{1}$ part can be interpreted as the dual giant gravitons
\cite{Grisaru:2000zn,Hashimoto:2000zp} introduced in Section \ref{sec:halfBPS}:
whereas the gauge theory dual of the original giant graviton is the totally antisymmetric product
of the scalars (thus terminating when the number of scalars exceeds $N$),
the dual of the dual giant graviton is the totally \emph{symmetric} product.
Thus, such an $\SU{3}$ operator can be interpreted as the black hole operator in the $\SU{2}$ theory,
into which the dual giant graviton is \emph{fused}:
because the original $\SU{3}$ operator is not a simple product but some kind of a fusion product of the two,
it is only after a certain extraction process that the operator becomes a simple product of the two.

Coming back to the census result, both the infinite fermionic tower $[m,0]$ at $j=24+2m$
and the infinite bosonic tower $[m,1]$ at $j=28+2m$, both with $m \geq 3$,
were constructed as brane-fused operators.
That is, by performing the $\SU{3} \to \SU{2} \times \UU{1}$ gauge group restrictions
to a set of explicit $Q$-closed operators with corresponding charges,
they were found to contain the $\SU{2}$-gauge, global symmetry singlet part $\cT$
that are non-zero multiples of the threshold $\SU{2}$ fortuitous cohomology \eqref{theO0},
i.e. $\cT \propto \cO_{24}^{(2)}$.
To be more precise, the idea of brane-fused operators was not used to \emph{construct}
an operator, but it only provided a way to prove the non-$Q$-exactness and fortuity
of an already constructed operator.
Instead for the construction part, some systematic process was employed to write down ans\"atze
for $Q$-closed operators that are $Q$-closed only due to trace relations,
see \cite{Choi:2023vdm,deMelloKoch:2024pcs} or Section 2.2 of \cite{Kim:2026mch} for a review.
Then they were proved to be not $Q$-exact using the technique described above.

For both towers, the first two instances with $m=3$ and $m=4$ were explicitly constructed,
i.e. $\cO_{30}^{(3)}$ and $\cO_{32}^{(3)}$ for $[m,0]$ and
$\cO_{34}^{(3)}$ and $\cO_{36}^{(3)}$ for $[m,1]$.
Then, it can be shown that totally symmetric products between any of these instances
and an arbitrary number of the scalar gravitons, namely $u_2$ and $u_3$ \eqref{def-uk},
are (automatically $Q$-closed and) not $Q$-exact due to the exact same restriction process.
This allows us to explicitly construct the infinite tower of fortuitous cohomologies
$\cO_{24+2m}^{(3)}$ for $[m,0]$ and $\cO_{28+2m}^{(3)}$ for $[m,1]$ with finite effort.
On the other hand, the analogous operators with $m \leq 2$ either could not be constructed,
or could not be proved non-$Q$-exact following the above procedure.
This is well anticipated from the census, where the $m \leq 2$ instances of the towers
were not found in the complete scan of the corresponding charge sectors.

Outside of the BMN sector, the first fortuitous cohomology of the $\SU{3}$ theory
was found in \cite{Li:2026eub}. It has the total charge $j=24$, making it
the `threshold' fortuitous cohomology in the $\SU{3}$ theory throughout both BMN and non-BMN sectors.
It is arguably aesthetic that the smallest black hole operator is a singlet under the
global symmetry $\SU{3}_R$.
It has the odd $\cC$-parity, which is the same as gravitons in the same charge sector
$(J_1,J_2,Q_1,Q_2,Q_3,Y,d_{\rm BMN}) = (\frac32,\frac32,\frac52,\frac52,\frac52,7,2)$.

\subsubsection{$\SU{4}$}\label{sec:SU4}

We move on to the gauge group $\SU{4}$.
The census, i.e. scanning over and counting all cohomologies, monotone or fortuitous,
has been performed for all charge sectors within $j \leq 32$
and in selected charge sectors in $32 < j \leq 40$, see Section 3.3 of \cite{Kim:2026mch}.
It revealed four primary fortuitous cohomologies, again counting a single $\SU{3}_R$ representation
as one and not counting the descendants that are implied.
They all belong to a single class:
\begin{enumerate}
\item A fermionic tower $[m,0]$ (under the $\SU{3}_R$ global symmetry) at order $j=24+2m$,
$J=5$ and $Y=7+m$ for $m=6,7,8$ and $8$,
hence 4 instances starting from $j=36$, two at $j=40$.
\end{enumerate}

All four fortuitous cohomologies have been found as {\bf double brane-fused} type \cite{Kim:2026mch}.
The first two: a $[6,0]$ at $j=36$ and a $[7,0]$ at $j=38$, are explicitly written down
(with long expressions that are not suitable for printing on papers).
Upon a gauge restriction $\SU{4} \to \SU{3} \times \UU{1}$ and collecting terms with
cubic (for $[6,0]$, quartic for $[7,0]$) powers of the $\UU{1}$ scalar components,
one obtains the $\SU{3}$ operator $\tilde\cT$ in a $[6,0] \otimes [0,3]$ (or $[7,0] \otimes [0,4]$)
representation. From this, a $[3,0]$ part is extracted.
It turns out that this $[3,0]$ part is (cohomologous to) the smallest brane-fused black hole operator
in the $\SU{3}$ theory at $j=30$, namely $\cO_{30}^{(3)}$.
Then, one can take totally symmetric products with arbitrary numbers of the scalar gravitons
$u_2$ and $u_3$ to produce an operator with any $[m \geq 8,0]$ at $j = 24 + 2m$.

According to the census, there are two copies of fortuitous cohomologies that are $[8,0]$ at $j=40$.
Indeed, two operators $\cO_{40a}^{(4)}$ and $\cO_{40b}^{(4)}$ were written such that
\begin{itemize}
\item
$\cO^{(4)}_{40a}$ contains the $\SU{3}$ threshold fortuitous cohomology $\cO^{(3)}_{30}$
as the $[3,0]$ part from the $(\hat\phi)^5$ term.
On the other hand, its $[4,0]$ part from the $(\hat\phi)^4$ term is $Q$-exact.

\item 
$\cO^{(4)}_{40b}$ contains the $\SU{3}$ fortuitous cohomology $\cO^{(3)}_{32}$
as the $[4,0]$ part from the $(\hat\phi)^4$ term.
On the other hand, its $[3,0]$ part from the $(\hat\phi)^5$ term is $Q$-exact.
\end{itemize}
Thus, two separate operators in the same charge sector have been identified,
both of which are brane-fused operators.
They account for the two copies of fortuitous cohomologies found in the census.
Note that the specific symmetric product between $u_2$ and $\cO^{(4)}_{36}$ with $[6,0]$
is one linear combination of $\cO^{(4)}_{40a}$ and $\cO^{(4)}_{40b}$;
there should be another that is orthogonal.

Following the brane-fused interpretation, these $\SU{4}$ fortuitous operators 
are the $\SU{3}$ fortuitous operators wrapped by a ``brane'', or a dual giant graviton.
Those $\SU{3}$ operators are again the threshold $\SU{2}$ core black hole operator
wrapped by a ``brane''. It is in this sense that the $\SU{4}$ fortuitous operators were called
double brane-fused in \cite{Kim:2026mch}; the $\SU{2}$ core black hole wrapped by two branes.
However, I must note that the reference to branes is only speculative.

On the other hand, this indicates that no \emph{truly core} fortuitous operators have been found in the
$\SU{4}$ gauge theory within the BMN sector,
provided that we do not count the brane-fused operators as \emph{truly core}.
In other words, a new core fortuitous operator can arise at $j \geq 34$ at least.
This is disappointing but not surprising, considering that such core fortuitous (classical) BMN cohomologies
first appeared at $j=24$ in the $\SU{2}$ gauge, then at $j=36$ in the $\SU{3}$ gauge.

Again looking beyond the BMN sector, the first fortuitous cohomology
was found at $d_{\rm BMN}=2$ in \cite{Li:2026eub}.
It has the total charge $j=28$, making it the `threshold' fortuitous cohomology in the $\SU{4}$ theory
throughout both BMN and non-BMN sectors.
It has the odd $\cC$-parity, which is the same as gravitons in the same charge sector
($(J_1,J_2,Q_1,Q_2,Q_3,Y,d_{\rm BMN}) = (\frac32,\frac32,\frac92,\frac52,\frac52,9,2)$
for the highest weight component).
Curiously, the threshold transforms as a $[2,0]$ under the $\SU{3}_R$ global symmetry.
All of its charges are such that it may be a candidate brane-fused operator with the
threshold $\SU{3}$ fortuitous operator at $j=24$, also with $d_{\rm BMN}=2$, as the core.
Thus it remains to be seen if this is a `truly core' fortuitous cohomology.

\subsubsection{Higher or General $N$}\label{sec:SUN}

Finally, let me comment on higher gauge groups $N \geq 5$ and relatedly,
constructions of fortuitous cohomologies in general $N$.

Census-type analyses have been performed in \cite{Li:2026eub} for $5 \leq N \leq 15$,
but did not catch a fortuitous operator.
On the other hand, \cite{deMelloKoch:2026sbd,deMelloKoch:2026cvn}\footnote{I thank
Robert de Mello Koch and Minkyoo Kim for communication regarding this subsection.}
devised a significant generalization of the gauge group restriction map used for brane-fused operators,
and constructed classes of fortuitous cohomologies at higher $N$.
A fortuitous cohomology in the $\SU{N}$ gauge theory can be constructed using
cohomologies in $\SU{n_i}$ theories (at least one fortuitous),
where $N = n_1 + \cdots + n_k$ is an integer partition of $N$.
Their constructions are likely well beyond the threshold level where the smallest
fortuitous cohomologies exist. Nevertheless, they provide concrete examples and lessons.

Using the special case $N = 2 + 1 + \cdots + 1$ with the threshold fortuitous operator $\cO^{(2)}_{24}$
in the $\SU{2}$ part, a fermionic tower of fortuitous cohomologies
was explicitly constructed at every $N \geq 3$:
\begin{itemize}
\item $[m,0]$ at order $j = 24 + 2m$, $J=5$ and $Y = 7 + m$,
for every integer $m \geq 26(N-2)$.
\end{itemize}
The lower bound $m \geq 26(N-2)$ is a safe universal bound, but not the strongest possible one.
In fact, for $N=3$ and $N=4$ the quantum numbers coincide with those of the towers of brane-fused
operators introduced in Sections \ref{sec:SU3} and \ref{sec:SU4}, which start at much lower $m=3(N-2)$.
Note that coincident quantum numbers do not guarantee that they are the same cohomologies,
but they may well be.
Important lessons of this result are that the brane-fused construction is extended to all higher $N$,
and that the threshold order $j$ at which the first fortuitous
cohomology appears grows at most linearly in $N$.
Considering the role of trace relations which require $N+1$ matrices,
the threshold order cannot grow slower than linearly either (more specifically, $j_{\rm threshold} \geq 2N$),
so this proves that the threshold order grows linearly in $N$.

Meanwhile, based on $4 = 2 + 2$ and using $\cO^{(2)}_{24}$ again for both $\SU{2}$ parts,
a tower of {\bf multi-core} fortuitous cohomologies has been constructed.
Specifically, it consists of 
\begin{itemize}
\item bosonic cohomologies $[m,0]$ at order $j = 48 + 2m$, $J=10$ and $Y = 14 + m$,
for every odd $m = 105, 107, 109, \cdots$.
\end{itemize}
These can be thought of as consisting of the $\SU{2}$ black hole $\cO^{(2)}_{24}$ in
both parts of the $\SU{4} \supset \SU{2} \times \SU{2}$ restriction.\footnote{Their
$\SU{2} \times \SU{2}$ restrictions are proportional to similar restrictions of products between
two elements of the fermionic $\SU{4}$ tower in Section \ref{sec:SU4}.
It remains a possibility that they are in fact the same cohomologies.}
This tower of cohomologies, unlike the fermionic tower above,
carries $\cC$-parity that is equal to that of comparable gravitons.

\subsection{Black Hole Hairs}\label{sec:hairy}

The fortuity program started out to better understand the black hole microstates
by identifying and distinguishing them beyond the index's capacity.
So, after the 4 years, what have we understood?

Let me start with words of caution on making physical interpretations of the fortuity program.
The black holes as solutions of a (super-)gravity theory
\cite{Gutowski:2004ez,Gutowski:2004yv,Chong:2005da,Chong:2005hr,Kunduri:2006ek}
make sense under two limiting conditions on the string theory that is often known as
the weak version of the AdS/CFT correspondence.
In field theory language, the two conditions are that the ('t Hooft) coupling and $N$ are large.
However, the fortuity program concerns the opposite end of both limits.
We have been discussing the classical cohomology in the first interacting order of small $g_{\rm YM}$.
Next order corrections will be considered in Section \ref{sec:qfortuity} but it still remains perturbative
in the weak coupling. Moreover, we have been dealing mostly with fairly small values of $N \leq 4$.
Therefore, the lessons from the fortuity program should \emph{not} be taken as literal descriptions
of black holes. Rather, they provide hints as to how certain behaviors or characteristics that we would
associate with black holes, can be realized qualitatively in the concrete QFT language.

In this subsection I'd like to introduce one aspect of how dressings or fusion products of
fortuitous cohomologies can be connected with hairy black holes.

Recent studies on AdS black holes
\cite{Kim:2023sig,Choi:2024xnv,Bajaj:2024utv,Choi:2025lck,Larsen:2025jqo}
have suggested that the core asymptotically AdS$_d$ black hole solutions such as
\cite{Gutowski:2004ez,Gutowski:2004yv,Chong:2005da,Chong:2005hr,Kunduri:2006ek}
are not the only ``black hole solutions'' of the gravity theory.
Instead, there are also different classes of solutions that are sometimes even more stable,
which are built around the core solutions by adding non-interacting components
such as gravitons or branes in the mix.
The extra components typically alter the charges of the system, but not the entropy.

For example, when a black hole has excessive angular momenta so that
the rotational (chemical) potential $\Omega > 1$, it is superradiantly unstable and
the black hole would spontaneously emit gravitons that carry large angular momenta.
Simply because that way, the total entropy of the system increases.
The end product is called the {\bf grey galaxy}, which is a hairy black hole where
graviton hair is attached to the core black hole.
Similarly, when a black hole has excessive electric charges (R-charges) so that the
electric (chemical) potential $\Phi > 1$, it is again unstable against spontaneous emission
of dual giant gravitons that carry large charges.
The end product is called the {\bf dual-dressed black hole}.
Such hairy black holes allow supersymmetric black hole solutions to exist with arbitrary values
of charges and angular momenta, in contrast to the core black hole solutions
that needed to obey the charge constraint e.g. \eqref{5dcc}.

I have already proposed a dual picture for the latter example, the dual-dressed black hole.
The brane-fused black hole operators introduced in Section \ref{sec:SU3} are
$Q$-closed operators $\cO^{(3)}$ whose $\SU{3} \to \SU{2} \times \UU{1}$ gauge restriction contains
\be
\cO^{(3)} \supset \hat\phi^{i_1} \cdots \hat\phi^{i_n} \cdot \cO^{(2)}_{\rm core}~.
\ee
As I argued in Section \ref{sec:SU3} (in the paragraph below \eqref{decomposen1-1}),
the totally symmetric product between scalars can be thought of as the gauge theory dual of
the dual giant gravitons \cite{Grisaru:2000zn,Hashimoto:2000zp}.
These are the D3-branes that wrap $S^3 \subset {\rm AdS}_5$ and are pointlike in $S^5$.
The effect of a D3-brane is that it reduces the RR 5-form flux by one unit inside compared to the outside.
This fits well with the picture of the $\SU{2}$ black hole in the core:
it is the $\SU{2}$ theory black hole operator around the center of AdS$_5$ wrapped by a D3-brane,
that looks like an $\SU{3}$ theory black hole operator when seen from the outside.
For the double brane-fused operators in the $\SU{4}$ theory, there are two layers of D3-branes.
$N$ is thus reduced by 2, making the wrapped $\SU{2}$ black hole look like an $\SU{4}$ black hole from outside.
It is tempting to connect the observation that the $\UU{1}$ part required at least 3 scalar factors,
to the minimal size of the dual giant graviton to wrap the core black hole.
Through this feature, further examples may reinforce (or ruin) the brane-fused picture itself.
For example, if larger core black holes required higher powers of the $\UU{1}$ scalars,
it would support the interpretation of the $\UU{1}$ scalars as the wrapping dual giant graviton.

Then, we suggest interpreting the grey galaxy with graviton hairs as fortuitous cohomologies
multiplied (or dressed) by graviton cohomologies.
A prominent example appeared already in Section \ref{sec:SU2}.
As suggested by the non-graviton index \eqref{SU2-BMN-index}, each core primary fortuitous cohomology
and its descendants, can be dressed by arbitrary numbers of the $w_2$ gravitons \cite{myWIP}.
In general, a fortuitous cohomology times a graviton cohomology would be $Q$-closed,
but whether it is a new fortuitous cohomology depends on its $Q$-exactness.
It turned out that surprisingly many gravitons make it $Q$-exact when it is multiplied to the core
fortuitous cohomology $\cO^{(2)}_{24}$, with the only exception of $w_2$.
The gravity picture suggests that the graviton hairs in the grey galaxy should have high angular momenta.
In the BMN sector that is free of derivatives, no graviton carries arbitrarily large amount of angular momenta,
and $w_2$ is the closest graviton to having large angular momenta.

Dressings of fortuitous cohomologies by the $w_2$ gravitons continued to the $\SU{3}$ gauge theory.
In the same way that any totally symmetric product between $u_2$ or $u_3$ gravitons and
a brane-fused operator $\cO^{(3)}_{30}$ or $\cO^{(3)}_{32}$ can be proved to be also brane-fused,
a product between $w_2$ and the brane-fused operators can also be proved to be brane-fused.\footnote{See
\cite{deMelloKoch:2024pcs} for limited arguments on analogous products with $w_3$ gravitons.}
All these results suggest that dressings of fortuitous cohomologies by the $w$-type gravitons are universal,
and it has a weak link to the grey galaxy picture of the core black hole with graviton hairs.
Investigations outside of the BMN sector regarding gravitons with actually large angular momenta
may reinforce (or ruin) the claim.

\subsection{Quantum Correction to Fortuity}\label{sec:qfortuity}

We have focused on the classical $Q$-cohomologies so far.
That means we have been neglecting corrections in higher orders of $g_{\rm YM}$
in how $Q$ acts on the letters \eqref{Q0action}.
This already contained much information on which of the free-level BPS operators,
i.e. any gauge-invariant combinations of the BPS letters,
are lifted by not being $Q$-closed or being $Q$-exact under the `classical' supercharge $Q$.
It had been hoped that higher loop corrections will not change anything;
that the BPS operator spectrum is 1-loop exact. Well, that is too good to be true.
The first example of quantum correction to the BPS cohomology spectrum
was found in the $\SO{7}$ gauge theory.
The $\SO{7}$ gauge theory contained an extra pair of classical cohomologies compared to its
S-dual $\Sp{6}$ theory \cite{Gadde:2025yoa,Chang:2025mqp}.
It was soon found that the pair is lifted by quantum correction, i.e. the two operators are related
by a quantum-corrected $Q$ \cite{Choi:2025bhi}.
Quantum corrections with various gauge groups, including $\SU{N}$, are being studied extensively
\cite{Budzik:2025zvu,Kim:2026rnx,Kim:2026mch,Github:2026,Kibe:2026qid,Li:2026eub}.
For example, instances of three-loop lifting were found in the $\SO{11}$, $\SO{12}$ and $\SO{13}$ theories.

Let us rename the classical $Q$ that we have been working with, as $Q_0$.
It acts on the letters as \eqref{Q0action} with $\blue{-i \gYM}$ factors removed.
The true quantum supercharge $Q$ is $Q_0$ with corrections:
\be\label{fullQ}
Q = Q_0 + \gYM^2 \, Q_1 + O(\gYM^4)~.
\ee
Now let us see how the cohomologies with respect to the full quantum $Q$ are related to
classical cohomologies with respect to $Q_0$.
For this, let us also expand the cohomology $\cO$ in powers of $\gYM^2$,
\be\label{fullO}
\cO = \cO_0 + \gYM^2 \, \cO_1 + O(\gYM^4)~,
\ee
where the leading order $\cO_0$ is a classical cohomology with respect to $Q_0$,
and we are anticipating corrections to it. Then,
\bea\label{QOpert}
Q \cO
&=& (Q_0 + \gYM^2 \, Q_1) (\cO_0 + \gYM^2 \, \cO_1) + O(\gYM^4) \nn\\
&=& \gYM^2 \, (Q_1 \cO_0 + Q_0 \cO_1) + O(\gYM^4)~.
\eea
For the second equality, we used $Q_0 \cO_0 = 0$ because $\cO_0$ is a classical cohomology.
For $\cO$ to be a full quantum cohomology, it must necessarily be $Q$-closed.
So we need $Q_1 \cO_0 = - Q_0 \cO_1$, i.e. $Q_1 \cO_0$ is $Q_0$-exact.
Then (minus) the pre-image will determine the correction $\cO_1$ to the classical cohomology.
In conclusion, a classical cohomology $\cO_0$ lifts (from being BPS) because it is not $Q$-closed at
the 1-loop level, when $Q_1 \cO_0$ is not $Q_0$-exact.

What happens if it lifts?
If $\cO$ is not a true quantum BPS cohomology, then it must form a superpartner pair with
another operator $Q \cO = \gYM^2 \, (Q_1 \cO_0 + Q_0 \cO_1) + O(\gYM^4)$.
The latter operator is another classical cohomology.
For convenience let us divide by the non-zero $\gYM^2$. Then it is nothing other than $Q_1 \cO_0$,
which is apparently (classically) cohomologous to $Q_1 \cO_0 + Q_0 \cO_1$.
If $\cO_0$ was a classical cohomology and it lifts because $Q_1 \cO_0$ is not $Q_0$-exact,
$Q_1 \cO_0$ is also a classical cohomology:
\begin{itemize}
\item Note the nilpotency $Q^2 = 0$. The $\gYM^2$ order of the LHS gives $\{Q_0, Q_1 \} = 0$. Then,
\be
Q_0 (Q_1 \cO_0) = - Q_1 Q_0 \cO_0 = 0.
\ee
Therefore, $Q_1 \cO_0$ is $Q_0$-closed.

\item $Q_1 \cO_0$ is not $Q_0$-exact by assumption.
\end{itemize}
Therefore, $\cO_0$ and $Q_1 \cO_0$ are precisely the pair of classical cohomologies that lift together:
the former is no longer $Q$-closed, and the latter is now $Q$-exact.

To summarize, a classical cohomology $\cO_0$ can lift at the one-loop level through two mechanisms;
by $Q_1 \cO_0$ not being $Q_0$-exact, or by being a $Q_1$-image of another classical cohomology.
Two types of lifted cohomologies are matched one-to-one.
It is straightforward to repeat the arguments for every higher order inductively.

The BMN level defined in \eqref{def-dBMN} provides a useful selection rule for quantum corrections.
Every perturbative order $Q_n$ of the quantum supercharge $Q$ must carry the same
quantum numbers, specifically $Q_{1,2,3}$ and $J_{1,2}$, since the coupling has nothing to do
with the superconformal algebra. However, the number of letters $Y$ is not a true symmetry,
but was well-defined only within the classical cohomologies.
\eqref{Q0action} makes it clear that a $Q_0$-action increases the number of letters by 1.
Combining with the quantum numbers carried by $Q_0$ (and by all $Q_n$),
$Q_0$ does not change the BMN level $d_{\rm BMN}$,
which was the reason it could be used as a quantum number for classical cohomologies.
On the other hand, every order $Q_n$ changes the number of letters by $1-n$:
it acts on $n+1$ letters at once to turn them into two letters.
It follows that $Q_n$ increases the BMN level $d_{\rm BMN}$ by $n$.
For example, the first order quantum correction $Q_1$ would relate two classical cohomologies
whose $d_{\rm BMN}$ differ by 1, e.g. the one within the BMN subsector and the one above it
with $d_{\rm BMN} = 1$ (two units of $\lambda_\pm$ and $\partial_\pm$).

As a corollary, a classical cohomology $\cO_0$ in the BMN subsector can never be lifted due to being
$Q$-exact at quantum level, because that would require a superpartner with negative $d_{\rm BMN}$.
Instead, it can only be lifted by failing to be $Q$-closed, e.g. by $Q_1 \cO_0$ not being $Q_0$-exact.

We now review the quantum properties of some of the classical cohomologies in
$\SU{N}$ gauge theories that we have met so far.

First of all, graviton (monotone) cohomologies in the BMN subsector and Coulomb-type
monotones outside the BMN subsector, are protected at all perturbative levels.
All graviton operators (with appropriate quantum corrections as in \eqref{fullO}) are annihilated
by the full perturbative quantum supercharge $Q$ \cite{Kibe:2026qid,Li:2026eub}.\footnote{I thank
Tanay Kibe, Sam van Leuven, Kayleigh Mathieson and Seok Kim for communications on this matter.}
Since classical cohomologies in the BMN subsector cannot be a $Q$-image of another classical
cohomology due to $d_{\rm BMN}$ being non-negative,
it follows that those BMN monotones are protected at all loops. Furthermore,
\cite{Kibe:2026qid,Li:2026eub} showed that (the classical order of) every $Q$-image is non-Coulomb,
i.e. it vanishes on the Coulomb branch where every gauge-adjoint letter is replaced by a diagonal matrix.
Thus, a Coulomb-type graviton cohomology cannot be a $Q$-image either,
protecting them at all perturbative levels even outside the BMN subsector.
Whether non-Coulomb type and non-BMN gravitons can be a superpartner
of fortuitous cohomologies, remains an open question for unitary gauge groups.
Such examples were found for $\SO{N}$ gauge groups in \cite{Li:2026eub}.

Results on fortuitous cohomologies are shorter, but they suggest a theme
\cite{Kim:2026rnx,Kim:2026mch,Github:2026,Li:2026eub}.
\begin{itemize}
\item The $\SU{2}$ threshold fortuitous cohomology $\cO_{24}^{(2)}$ at $j=24$
is protected at all loops.

\item A few dressed cohomologies obtained by multiplying some graviton cohomologies
to $\cO_{24}^{(2)}$ are also one-loop protected.

\item The infinite towers of brane-fused operators $\cO_{24+2m}^{(3)}$ and $\cO_{28+2m}^{(3)}$
($m \geq 3$) in the $\SU{3}$ theory, i.e. classes 1 and 2 in Section \ref{sec:SU3}, are all-loop protected.

\item Several non-BMN fortuitous cohomologies in the $\SU{2}$, $\SU{3}$ and $\SU{4}$ theories,
including the threshold cohomologies in the $\SU{3}$ and $\SU{4}$,
are all-loop protected \cite{Li:2026eub}.
\end{itemize}
On the other hand,
\begin{itemize}
\item the additional `core' fortuitous operators in the $\SU{2}$ theory,
namely the singlets $\cO_{36}^{(2)}$, $\cO_{48}^{(2)}$, $\cO_{60}^{(2)}$ and $\cO_{72}^{(2)}$,
all lift at one loop.

\item The ``class 3'' singlet in the BMN sector of the $\SU{3}$ theory in Section \ref{sec:SU3}
lifts at one loop.
\end{itemize}
The quantum lifting property is shared across each superconformal multiplet,
as it should since the coupling does not alter the superconformal algebra.
An empirical theme of quantum lifting is that hairy cohomologies in the sense of Section \ref{sec:hairy},
including both graviton dressing and brane-fusion, are protected if the core is protected.
Which cores are protected, is a more fundamental question whose answer is less clear.
At least, threshold fortuitous cohomologies of the $\SU{2}$, $\SU{3}$ and $\SU{4}$ theories
are all protected.

The one-loop lifting of the ``class 3'' singlet in the $\SU{3}$ theory produced a drama titled
{\bf the $\cC$-parity conjecture}.
This fortuitous classical cohomology carries the \emph{same} $\cC$-parity as gravitons in the same
charge sector, ready to be the first such example at the time.
However, that it turns out to be lifted by quantum corrections strongly encouraged
\cite{Kim:2026mch} to conjecture that all fortuitous cohomologies at full quantum level
have the opposite $\cC$-parity to gravitons.
It took only a month to see actual counterexamples.
\cite{Li:2026eub} found three fortuitous operators that carry the same $\cC$-parity as gravitons
but survive at all perturbative orders: one each in the $\SU{2}$ (at $j=40$),
$\SU{3}$ (at $j=24$) and $\SU{4}$ (at $j=28$) theories
as discussed at the end of the respective subsubsections within Section \ref{sec:SYMfortuity}.
Note that these all lie outside of the BMN sector, so counterexamples to the conjecture
within the BMN sector have yet to be found.
\cite{deMelloKoch:2026cvn} presents such classical cohomologies (see the last paragraph
of Section \ref{sec:SUN}), but their quantum fate is not yet known.

Another relevant point is that any $\cC$-parity eigenoperator that is non-zero on the Coulomb branch
(i.e. when each gauge-adjoint letter is restricted to a diagonal matrix as explained in Section \ref{sec:SU2})
has $\cC$-parity $(-1)^Y$ which is the same as that of gravitons.
Thus, a Coulomb-type fortuitous operator would automatically be a counterexample to the
$\cC$-parity conjecture. The $\SU{2}$ and $\SU{3}$ examples in the previous paragraph turn out
to be Coulomb-type, while the $\SU{4}$ example may potentially be a brane-fused version of the $\SU{3}$ example.
A natural subsequent question is if there is a non-Coulomb type core fortuitous cohomology that
still has the same $\cC$-parity as gravitons.
The relations between fortuity, non-Coulombness and having opposite $\cC$-parity to gravitons
are a broad open problem.

\subsection{Outlook}

I reviewed the fortuity program, focusing on its motivation,
realization and progress in the $\cN=4$ SYM.
I conclude by briefly discussing its extensions, applications and open questions.

\medskip \noindent
{\bf Faster, Higher, Stronger.}\footnote{Citius, Altius, Fortius.}
The fortuity program, formulated in the $\cN=4$ SYM once and for all,
becomes a huge unbounded computational problem calling for higher $N$,
higher $j$ and higher order of the coupling $\gYM$.
It is no surprise that better computers had boosted progress in the past,
and now without doubt, it is one of the many areas where AI can bring in,
and is bringing in, enormous boosts.
The contrast between recent simultaneous postings \cite{Kim:2026mch,Github:2026}
by two groups has very much underscored this aspect.
While more human-led \cite{Kim:2026mch} exhibited richer physical interpretations
and imaginations, more AI-led \cite{Github:2026} demonstrated machines' efficiency
and impeccability, and suggested a modern way of making and sharing research progress
by sharing their codes and results in a \texttt{Github} repository instead of a traditional paper.
It is curious to further find out what the new era has to offer to the fortuity program,
and of course, to science in general.

\medskip \noindent
{\bf The black hole charge constraint.}
As a theme that bonds all lectures in these notes together,
one of the goals of the fortuity program is to resolve black hole microstates along the line
through which the index can only count collectively.
One definite objective that such a resolution can achieve is the microscopic accounting
of the supersymmetric AdS black hole charge constraint, e.g. \eqref{5dcc} for the AdS$_5$ black hole.

It should be noted that according to studies on hairy black holes reviewed in Section \ref{sec:hairy},
it is not that black hole solutions do not exist away from the charge constraint.
Rather, it is only the core, non-hairy black holes that are subject to the constraint.
This motivates us to gain better understanding on what are the truly core black hole operators
and what can be considered hairy,
while also extending the study from the gravitational side beyond the semi-classical picture.

A related phenomenon of R-charge concentration has been observed in a few other theories
such as the SYK model \cite{Fu:2016vas,Heydeman:2022lse,Chang:2024lxt},
the D1-D5 system \cite{Chang:2025wgo}
or a simple fermionic matrix quantum mechanics model \cite{Chen:2025sum},
but an application to an actual holographically dual black hole (which would require large $N$
among other difficulties) seems well beyond reach.

\medskip \noindent
{\bf Other theories.}
Speaking of other theories, much effort has been put in extending the fortuity program
beyond the $\cN=4$ SYM.
Within $\cN=4$ SYM, identification of gravitons versus black holes as monotone versus fortuitous
is relatively well motivated.
However, similar classification of monotone versus fortuitous operators can be made in
any other theory as long as it is labeled by some parameter(s) $N$,
and one can define a chain of operators throughout the series of theories
that can be considered as the `same' operators \cite{Chang:2024zqi}.
In general, a cohomology class is monotone if it contains a representative whose larger-$N$
counterparts still represent cohomologies.

Some theories require adaptations to the classification.
For example, the ABJ theory \cite{Aharony:2008gk} consists of two nodes of gauge groups,
say $\UU{N_1} \times \UU{N_2}$, where $N_1$ and $N_2$ can differ.
Then there are two \emph{layers} of fortuity, according to if an operator stays as a
cohomology when $N_1$ is increased, or when $N_2$ is increased \cite{Kim:2025vup}.
In the Klebanov-Witten theory \cite{Klebanov:1998hh} with a bifundamental quiver,
the classification needed a revision so that baryonic operators,
which are fortuitous in a naive sense due to their definition involving $\epsilon$,
are instead classified as the \emph{generalized} monotone class \cite{Choi:2026faq}.

More curiously, the fortuity classification can be made in a far broader range of theories
beyond where black holes live, the most extreme example being
a fermionic matrix quantum mechanics model \cite{Chen:2025sum}.
Thus, fortuity is not identified verbatim with black holes, and it is still an open question to make
precise the link between fortuity and black holes even in theories with black holes,
including $\cN=4$ super-Yang-Mills theory.
In a sense, fortuity is a broader notion than that of black hole,
that can be related to the latter when it comes to holographic theories.
That being said, it is curious if fortuity can broaden our understanding of black holes,
e.g. by representing a superior concept (such as chaos) which black hole is an example of.
It is perhaps the most far-reaching question of the fortuity program.

\newpage

\section*{Acknowledgments}

I thank the organizers (Augustin Basilavecchia, William Delplanque, Seppe Geukens,
Guillermo Mera \'Alvarez and Thomas Tappeiner) of the Modave Summer School in Mathematical Physics,
22nd edition (2026), for the invitation and for very successful organization of the school.
I thank all participants and fellow lecturers in the school, in particular Cristoforo Iossa,
for sparkling questions and discussions.
I also thank Chi-Ming Chang, Jehyun Lee and Sam van Leuven for helpful comments on the draft.
I acknowledge use of Claude by Anthropic, partly supported by the Claude Team plan for scientists,
for producing some of the graphics and tables
in this note and for numerous comments on the draft.
My work is supported by FWO projects G094523N and G003523N,
KU Leuven project C16/25/01 and the FWO Junior Postdoctoral Fellowship 1274626N.

\bibliographystyle{JHEP}
\bibliography{ModaveNote}

\providecommand{\href}[2]{#2}\begingroup\raggedright\begin{thebibliography}{100}

\bibitem{Hawking:1974rv}
S.~W. Hawking, \emph{{Black hole explosions}},
  \href{http://dx.doi.org/10.1038/248030a0}{\emph{Nature} {\bf 248} (1974)
  30--31}.

\bibitem{Hawking:1975vcx}
S.~W. Hawking, \emph{{Particle Creation by Black Holes}},
  \href{http://dx.doi.org/10.1007/BF02345020}{\emph{Commun. Math. Phys.} {\bf
  43} (1975) 199--220}.

\bibitem{Bekenstein:1972tm}
J.~D. Bekenstein, \emph{{Black holes and the second law}},
  \href{http://dx.doi.org/10.1007/BF02757029}{\emph{Lett. Nuovo Cim.} {\bf 4}
  (1972) 737--740}.

\bibitem{Bekenstein:1973ur}
J.~D. Bekenstein, \emph{{Black holes and entropy}},
  \href{http://dx.doi.org/10.1103/PhysRevD.7.2333}{\emph{Phys. Rev. D} {\bf 7}
  (1973) 2333--2346}.

\bibitem{Bekenstein:1974ax}
J.~D. Bekenstein, \emph{{Generalized second law of thermodynamics in black hole
  physics}}, \href{http://dx.doi.org/10.1103/PhysRevD.9.3292}{\emph{Phys. Rev.
  D} {\bf 9} (1974) 3292--3300}.

\bibitem{Bardeen:1973gs}
J.~M. Bardeen, B.~Carter and S.~W. Hawking, \emph{{The Four laws of black hole
  mechanics}}, \href{http://dx.doi.org/10.1007/BF01645742}{\emph{Commun. Math.
  Phys.} {\bf 31} (1973) 161--170}.

\bibitem{Maldacena:1997re}
J.~M. Maldacena, \emph{{The Large $N$ limit of superconformal field theories
  and supergravity}},
  \href{http://dx.doi.org/10.4310/ATMP.1998.v2.n2.a1}{\emph{Adv. Theor. Math.
  Phys.} {\bf 2} (1998) 231--252},
  [\href{https://arxiv.org/abs/hep-th/9711200}{{\tt hep-th/9711200}}].

\bibitem{Gubser:1998bc}
S.~S. Gubser, I.~R. Klebanov and A.~M. Polyakov, \emph{{Gauge theory
  correlators from noncritical string theory}},
  \href{http://dx.doi.org/10.1016/S0370-2693(98)00377-3}{\emph{Phys. Lett. B}
  {\bf 428} (1998) 105--114}, [\href{https://arxiv.org/abs/hep-th/9802109}{{\tt
  hep-th/9802109}}].

\bibitem{Witten:1998qj}
E.~Witten, \emph{{Anti de Sitter space and holography}},
  \href{http://dx.doi.org/10.4310/ATMP.1998.v2.n2.a2}{\emph{Adv. Theor. Math.
  Phys.} {\bf 2} (1998) 253--291},
  [\href{https://arxiv.org/abs/hep-th/9802150}{{\tt hep-th/9802150}}].

\bibitem{Haag:1974qh}
R.~Haag, J.~T. Lopuszanski and M.~Sohnius, \emph{{All Possible Generators of
  Supersymmetries of the s Matrix}},
  \href{http://dx.doi.org/10.1016/0550-3213(75)90279-5}{\emph{Nucl. Phys. B}
  {\bf 88} (1975) 257}.

\bibitem{Nahm:1977tg}
W.~Nahm, \emph{{Supersymmetries and Their Representations}},
  \href{http://dx.doi.org/10.1016/0550-3213(78)90218-3}{\emph{Nucl. Phys. B}
  {\bf 135} (1978) 149}.

\bibitem{Strominger:1996sh}
A.~Strominger and C.~Vafa, \emph{{Microscopic origin of the Bekenstein-Hawking
  entropy}}, \href{http://dx.doi.org/10.1016/0370-2693(96)00345-0}{\emph{Phys.
  Lett. B} {\bf 379} (1996) 99--104},
  [\href{https://arxiv.org/abs/hep-th/9601029}{{\tt hep-th/9601029}}].

\bibitem{Gutowski:2004ez}
J.~B. Gutowski and H.~S. Reall, \emph{{Supersymmetric AdS(5) black holes}},
  \href{http://dx.doi.org/10.1088/1126-6708/2004/02/006}{\emph{JHEP} {\bf 02}
  (2004) 006}, [\href{https://arxiv.org/abs/hep-th/0401042}{{\tt
  hep-th/0401042}}].

\bibitem{Gutowski:2004yv}
J.~B. Gutowski and H.~S. Reall, \emph{{General supersymmetric AdS(5) black
  holes}}, \href{http://dx.doi.org/10.1088/1126-6708/2004/04/048}{\emph{JHEP}
  {\bf 04} (2004) 048}, [\href{https://arxiv.org/abs/hep-th/0401129}{{\tt
  hep-th/0401129}}].

\bibitem{Chong:2005da}
Z.~W. Chong, M.~Cvetic, H.~Lu and C.~N. Pope, \emph{{Five-dimensional gauged
  supergravity black holes with independent rotation parameters}},
  \href{http://dx.doi.org/10.1103/PhysRevD.72.041901}{\emph{Phys. Rev. D} {\bf
  72} (2005) 041901}, [\href{https://arxiv.org/abs/hep-th/0505112}{{\tt
  hep-th/0505112}}].

\bibitem{Chong:2005hr}
Z.~W. Chong, M.~Cvetic, H.~Lu and C.~N. Pope, \emph{{General non-extremal
  rotating black holes in minimal five-dimensional gauged supergravity}},
  \href{http://dx.doi.org/10.1103/PhysRevLett.95.161301}{\emph{Phys. Rev.
  Lett.} {\bf 95} (2005) 161301},
  [\href{https://arxiv.org/abs/hep-th/0506029}{{\tt hep-th/0506029}}].

\bibitem{Kunduri:2006ek}
H.~K. Kunduri, J.~Lucietti and H.~S. Reall, \emph{{Supersymmetric multi-charge
  AdS(5) black holes}},
  \href{http://dx.doi.org/10.1088/1126-6708/2006/04/036}{\emph{JHEP} {\bf 04}
  (2006) 036}, [\href{https://arxiv.org/abs/hep-th/0601156}{{\tt
  hep-th/0601156}}].

\bibitem{Kim:2006he}
S.~Kim and K.-M. Lee, \emph{{1/16-BPS Black Holes and Giant Gravitons in the
  AdS(5) X S**5 Space}},
  \href{http://dx.doi.org/10.1088/1126-6708/2006/12/077}{\emph{JHEP} {\bf 12}
  (2006) 077}, [\href{https://arxiv.org/abs/hep-th/0607085}{{\tt
  hep-th/0607085}}].

\bibitem{Kinney:2005ej}
J.~Kinney, J.~M. Maldacena, S.~Minwalla and S.~Raju, \emph{{An Index for 4
  dimensional super conformal theories}},
  \href{http://dx.doi.org/10.1007/s00220-007-0258-7}{\emph{Commun. Math. Phys.}
  {\bf 275} (2007) 209--254}, [\href{https://arxiv.org/abs/hep-th/0510251}{{\tt
  hep-th/0510251}}].

\bibitem{Romelsberger:2005eg}
C.~Romelsberger, \emph{{Counting chiral primaries in N = 1, d=4 superconformal
  field theories}},
  \href{http://dx.doi.org/10.1016/j.nuclphysb.2006.03.037}{\emph{Nucl. Phys. B}
  {\bf 747} (2006) 329--353}, [\href{https://arxiv.org/abs/hep-th/0510060}{{\tt
  hep-th/0510060}}].

\bibitem{Fuchs:1997jv}
J.~Fuchs and C.~Schweigert, \emph{{Symmetries, Lie algebras and
  representations: A graduate course for physicists}}.
\newblock Cambridge University Press, 2003.

\bibitem{Feger:2019tvk}
R.~Feger, T.~W. Kephart and R.~J. Saskowski, \emph{{LieART 2.0 {\textendash} A
  Mathematica application for Lie Algebras and Representation Theory}},
  \href{http://dx.doi.org/10.1016/j.cpc.2020.107490}{\emph{Comput. Phys.
  Commun.} {\bf 257} (2020) 107490},
  [\href{https://arxiv.org/abs/1912.10969}{{\tt 1912.10969}}].

\bibitem{DiFrancesco:1997nk}
P.~Di~Francesco, P.~Mathieu and D.~Senechal, \emph{{Conformal Field Theory}}.
\newblock Graduate Texts in Contemporary Physics. Springer-Verlag, New York,
  1997,
  \href{http://dx.doi.org/10.1007/978-1-4612-2256-9}{10.1007/978-1-4612-2256-9}.

\bibitem{Rychkov:2016iqz}
S.~Rychkov, \emph{{EPFL Lectures on Conformal Field Theory in $D\geq 3$
  Dimensions}}.
\newblock SpringerBriefs in Physics. Springer, 2016,
  \href{http://dx.doi.org/10.1007/978-3-319-43626-5}{10.1007/978-3-319-43626-5}.

\bibitem{Simmons-Duffin:2016gjk}
D.~Simmons-Duffin, \emph{{The Conformal Bootstrap}},  in \emph{{Theoretical
  Advanced Study Institute in Elementary Particle Physics}: {New Frontiers in
  Fields and Strings}}, pp.~1--74, 2017.
\newblock \href{https://arxiv.org/abs/1602.07982}{{\tt 1602.07982}}.
\newblock \href{http://dx.doi.org/10.1142/9789813149441_0001}{DOI}.

\bibitem{Minwalla:1997ka}
S.~Minwalla, \emph{{Restrictions imposed by superconformal invariance on
  quantum field theories}},
  \href{http://dx.doi.org/10.4310/ATMP.1998.v2.n4.a4}{\emph{Adv. Theor. Math.
  Phys.} {\bf 2} (1998) 783--851},
  [\href{https://arxiv.org/abs/hep-th/9712074}{{\tt hep-th/9712074}}].

\bibitem{Cordova:2016emh}
C.~Cordova, T.~T. Dumitrescu and K.~Intriligator, \emph{{Multiplets of
  Superconformal Symmetry in Diverse Dimensions}},
  \href{http://dx.doi.org/10.1007/JHEP03(2019)163}{\emph{JHEP} {\bf 03} (2019)
  163}, [\href{https://arxiv.org/abs/1612.00809}{{\tt 1612.00809}}].

\bibitem{Yamatsu:2015npn}
N.~Yamatsu, \emph{{Finite-Dimensional Lie Algebras and Their Representations
  for Unified Model Building}},  \href{https://arxiv.org/abs/1511.08771}{{\tt
  1511.08771}}.

\bibitem{Mack:1975je}
G.~Mack, \emph{{All unitary ray representations of the conformal group SU(2,2)
  with positive energy}},
  \href{http://dx.doi.org/10.1007/BF01613145}{\emph{Commun. Math. Phys.} {\bf
  55} (1977) 1}.

\bibitem{Dolan:2005wy}
F.~A. Dolan, \emph{{Character formulae and partition functions in higher
  dimensional conformal field theory}},
  \href{http://dx.doi.org/10.1063/1.2196241}{\emph{J. Math. Phys.} {\bf 47}
  (2006) 062303}, [\href{https://arxiv.org/abs/hep-th/0508031}{{\tt
  hep-th/0508031}}].

\bibitem{Lee:2019uen}
S.~Lee and S.~Lee, \emph{{Notes on superconformal representations in two
  dimensions}},
  \href{http://dx.doi.org/10.1016/j.nuclphysb.2020.115033}{\emph{Nucl. Phys. B}
  {\bf 956} (2020) 115033}, [\href{https://arxiv.org/abs/1911.10391}{{\tt
  1911.10391}}].

\bibitem{Gunaydin:1984fk}
M.~Gunaydin and N.~Marcus, \emph{{The Spectrum of the s**5 Compactification of
  the Chiral N=2, D=10 Supergravity and the Unitary Supermultiplets of U(2,
  2/4)}}, \href{http://dx.doi.org/10.1088/0264-9381/2/2/001}{\emph{Class.
  Quant. Grav.} {\bf 2} (1985) L11}.

\bibitem{Dobrev:1985qv}
V.~K. Dobrev and V.~B. Petkova, \emph{{All Positive Energy Unitary Irreducible
  Representations of Extended Conformal Supersymmetry}},
  \href{http://dx.doi.org/10.1016/0370-2693(85)91073-1}{\emph{Phys. Lett. B}
  {\bf 162} (1985) 127--132}.

\bibitem{Ferrara:2000xg}
S.~Ferrara and E.~Sokatchev, \emph{{Representations of (1,0) and (2,0)
  superconformal algebras in six-dimensions: Massless and short superfields}},
  \href{http://dx.doi.org/10.1023/A:1007667404374}{\emph{Lett. Math. Phys.}
  {\bf 51} (2000) 55--69}, [\href{https://arxiv.org/abs/hep-th/0001178}{{\tt
  hep-th/0001178}}].

\bibitem{Dobrev:2002dt}
V.~K. Dobrev, \emph{{Positive energy unitary irreducible representations of D =
  6 conformal supersymmetry}},
  \href{http://dx.doi.org/10.1088/0305-4470/35/33/308}{\emph{J. Phys. A} {\bf
  35} (2002) 7079--7100}, [\href{https://arxiv.org/abs/hep-th/0201076}{{\tt
  hep-th/0201076}}].

\bibitem{Dolan:2002zh}
F.~A. Dolan and H.~Osborn, \emph{{On short and semi-short representations for
  four-dimensional superconformal symmetry}},
  \href{http://dx.doi.org/10.1016/S0003-4916(03)00074-5}{\emph{Annals Phys.}
  {\bf 307} (2003) 41--89}, [\href{https://arxiv.org/abs/hep-th/0209056}{{\tt
  hep-th/0209056}}].

\bibitem{Bhattacharya:2008zy}
J.~Bhattacharya, S.~Bhattacharyya, S.~Minwalla and S.~Raju, \emph{{Indices for
  Superconformal Field Theories in 3,5 and 6 Dimensions}},
  \href{http://dx.doi.org/10.1088/1126-6708/2008/02/064}{\emph{JHEP} {\bf 02}
  (2008) 064}, [\href{https://arxiv.org/abs/0801.1435}{{\tt 0801.1435}}].

\bibitem{Dolan:2008vc}
F.~A. Dolan, \emph{{On Superconformal Characters and Partition Functions in
  Three Dimensions}}, \href{http://dx.doi.org/10.1063/1.3211091}{\emph{J. Math.
  Phys.} {\bf 51} (2010) 022301}, [\href{https://arxiv.org/abs/0811.2740}{{\tt
  0811.2740}}].

\bibitem{Cordova:2016xhm}
C.~Cordova, T.~T. Dumitrescu and K.~Intriligator, \emph{{Deformations of
  Superconformal Theories}},
  \href{http://dx.doi.org/10.1007/JHEP11(2016)135}{\emph{JHEP} {\bf 11} (2016)
  135}, [\href{https://arxiv.org/abs/1602.01217}{{\tt 1602.01217}}].

\bibitem{Zaffaroni:2019dhb}
A.~Zaffaroni, \emph{{AdS black holes, holography and localization}},
  \href{http://dx.doi.org/10.1007/s41114-020-00027-8}{\emph{Living Rev. Rel.}
  {\bf 23} (2020) 2}, [\href{https://arxiv.org/abs/1902.07176}{{\tt
  1902.07176}}].

\bibitem{Gadde:2020yah}
A.~Gadde, \emph{{Lectures on the Superconformal Index}},
  \href{http://dx.doi.org/10.1088/1751-8121/ac42ac}{\emph{J. Phys. A} {\bf 55}
  (2022) 063001}, [\href{https://arxiv.org/abs/2006.13630}{{\tt 2006.13630}}].

\bibitem{Witten:1982df}
E.~Witten, \emph{{Constraints on Supersymmetry Breaking}},
  \href{http://dx.doi.org/10.1016/0550-3213(82)90071-2}{\emph{Nucl. Phys. B}
  {\bf 202} (1982) 253}.

\bibitem{Witten:1986bf}
E.~Witten, \emph{{Elliptic Genera and Quantum Field Theory}},
  \href{http://dx.doi.org/10.1007/BF01208956}{\emph{Commun. Math. Phys.} {\bf
  109} (1987) 525}.

\bibitem{Schellekens:1986xh}
A.~N. Schellekens and N.~P. Warner, \emph{{Anomalies, Characters and Strings}},
  \href{http://dx.doi.org/10.1016/0550-3213(87)90108-8}{\emph{Nucl. Phys. B}
  {\bf 287} (1987) 317}.

\bibitem{Kawai:1993jk}
T.~Kawai, Y.~Yamada and S.-K. Yang, \emph{{Elliptic genera and N=2
  superconformal field theory}},
  \href{http://dx.doi.org/10.1016/0550-3213(94)90428-6}{\emph{Nucl. Phys. B}
  {\bf 414} (1994) 191--212}, [\href{https://arxiv.org/abs/hep-th/9306096}{{\tt
  hep-th/9306096}}].

\bibitem{Bachas:1996bp}
C.~Bachas and E.~Kiritsis, \emph{{F(4) terms in N=4 string vacua}},
  \href{http://dx.doi.org/10.1016/S0920-5632(97)00079-0}{\emph{Nucl. Phys. B
  Proc. Suppl.} {\bf 55} (1997) 194--199},
  [\href{https://arxiv.org/abs/hep-th/9611205}{{\tt hep-th/9611205}}].

\bibitem{Gregori:1997hi}
A.~Gregori, E.~Kiritsis, C.~Kounnas, N.~A. Obers, P.~M. Petropoulos and
  B.~Pioline, \emph{{R**2 corrections and nonperturbative dualities of N=4
  string ground states}},
  \href{http://dx.doi.org/10.1016/S0550-3213(97)00635-4}{\emph{Nucl. Phys. B}
  {\bf 510} (1998) 423--476}, [\href{https://arxiv.org/abs/hep-th/9708062}{{\tt
  hep-th/9708062}}].

\bibitem{Gross:1980he}
D.~J. Gross and E.~Witten, \emph{{Possible Third Order Phase Transition in the
  Large N Lattice Gauge Theory}},
  \href{http://dx.doi.org/10.1103/PhysRevD.21.446}{\emph{Phys. Rev. D} {\bf 21}
  (1980) 446--453}.

\bibitem{Wadia:1980cp}
S.~R. Wadia, \emph{{$N$ = Infinity Phase Transition in a Class of Exactly
  Soluble Model Lattice Gauge Theories}},
  \href{http://dx.doi.org/10.1016/0370-2693(80)90353-6}{\emph{Phys. Lett. B}
  {\bf 93} (1980) 403--410}.

\bibitem{Jurkiewicz:1982iz}
J.~Jurkiewicz and K.~Zalewski, \emph{{Vacuum Structure of the U($N \to$
  Infinity) Gauge Theory on a Two-dimensional Lattice for a Broad Class of
  Variant Actions}},
  \href{http://dx.doi.org/10.1016/0550-3213(83)90221-3}{\emph{Nucl. Phys. B}
  {\bf 220} (1983) 167--184}.

\bibitem{Aharony:2003sx}
O.~Aharony, J.~Marsano, S.~Minwalla, K.~Papadodimas and M.~Van~Raamsdonk,
  \emph{{The Hagedorn - deconfinement phase transition in weakly coupled large
  N gauge theories}},
  \href{http://dx.doi.org/10.4310/ATMP.2004.v8.n4.a1}{\emph{Adv. Theor. Math.
  Phys.} {\bf 8} (2004) 603--696},
  [\href{https://arxiv.org/abs/hep-th/0310285}{{\tt hep-th/0310285}}].

\bibitem{Kim:1985ez}
H.~J. Kim, L.~J. Romans and P.~van Nieuwenhuizen, \emph{{The Mass Spectrum of
  Chiral N=2 D=10 Supergravity on S**5}},
  \href{http://dx.doi.org/10.1103/PhysRevD.32.389}{\emph{Phys. Rev. D} {\bf 32}
  (1985) 389}.

\bibitem{Pestun:2007rz}
V.~Pestun, \emph{{Localization of gauge theory on a four-sphere and
  supersymmetric Wilson loops}},
  \href{http://dx.doi.org/10.1007/s00220-012-1485-0}{\emph{Commun. Math. Phys.}
  {\bf 313} (2012) 71--129}, [\href{https://arxiv.org/abs/0712.2824}{{\tt
  0712.2824}}].

\bibitem{Kapustin:2009kz}
A.~Kapustin, B.~Willett and I.~Yaakov, \emph{{Exact Results for Wilson Loops in
  Superconformal Chern-Simons Theories with Matter}},
  \href{http://dx.doi.org/10.1007/JHEP03(2010)089}{\emph{JHEP} {\bf 03} (2010)
  089}, [\href{https://arxiv.org/abs/0909.4559}{{\tt 0909.4559}}].

\bibitem{Jafferis:2010un}
D.~L. Jafferis, \emph{{The Exact Superconformal R-Symmetry Extremizes Z}},
  \href{http://dx.doi.org/10.1007/JHEP05(2012)159}{\emph{JHEP} {\bf 05} (2012)
  159}, [\href{https://arxiv.org/abs/1012.3210}{{\tt 1012.3210}}].

\bibitem{Pestun:2016zxk}
V.~Pestun et~al., \emph{{Localization techniques in quantum field theories}},
  \href{http://dx.doi.org/10.1088/1751-8121/aa63c1}{\emph{J. Phys. A} {\bf 50}
  (2017) 440301}, [\href{https://arxiv.org/abs/1608.02952}{{\tt 1608.02952}}].

\bibitem{Benini:2015noa}
F.~Benini and A.~Zaffaroni, \emph{{A topologically twisted index for
  three-dimensional supersymmetric theories}},
  \href{http://dx.doi.org/10.1007/JHEP07(2015)127}{\emph{JHEP} {\bf 07} (2015)
  127}, [\href{https://arxiv.org/abs/1504.03698}{{\tt 1504.03698}}].

\bibitem{Benini:2015eyy}
F.~Benini, K.~Hristov and A.~Zaffaroni, \emph{{Black hole microstates in
  AdS$_{4}$ from supersymmetric localization}},
  \href{http://dx.doi.org/10.1007/JHEP05(2016)054}{\emph{JHEP} {\bf 05} (2016)
  054}, [\href{https://arxiv.org/abs/1511.04085}{{\tt 1511.04085}}].

\bibitem{Benini:2016rke}
F.~Benini, K.~Hristov and A.~Zaffaroni, \emph{{Exact microstate counting for
  dyonic black holes in AdS4}},
  \href{http://dx.doi.org/10.1016/j.physletb.2017.05.076}{\emph{Phys. Lett. B}
  {\bf 771} (2017) 462--466}, [\href{https://arxiv.org/abs/1608.07294}{{\tt
  1608.07294}}].

\bibitem{Hosseini:2017mds}
S.~M. Hosseini, K.~Hristov and A.~Zaffaroni, \emph{{An extremization principle
  for the entropy of rotating BPS black holes in AdS$_{5}$}},
  \href{http://dx.doi.org/10.1007/JHEP07(2017)106}{\emph{JHEP} {\bf 07} (2017)
  106}, [\href{https://arxiv.org/abs/1705.05383}{{\tt 1705.05383}}].

\bibitem{Cabo-Bizet:2018ehj}
A.~Cabo-Bizet, D.~Cassani, D.~Martelli and S.~Murthy, \emph{{Microscopic origin
  of the Bekenstein-Hawking entropy of supersymmetric AdS$_{5}$ black holes}},
  \href{http://dx.doi.org/10.1007/JHEP10(2019)062}{\emph{JHEP} {\bf 10} (2019)
  062}, [\href{https://arxiv.org/abs/1810.11442}{{\tt 1810.11442}}].

\bibitem{Choi:2018hmj}
S.~Choi, J.~Kim, S.~Kim and J.~Nahmgoong, \emph{{Large AdS black holes from
  QFT}}, \href{http://dx.doi.org/10.1007/s40042-026-01671-z}{\emph{J. Korean
  Phys. Soc.} {\bf 89} (2026) 697--729},
  [\href{https://arxiv.org/abs/1810.12067}{{\tt 1810.12067}}].

\bibitem{Benini:2018ywd}
F.~Benini and E.~Milan, \emph{{Black Holes in 4D $\mathcal{N}$=4
  Super-Yang-Mills Field Theory}},
  \href{http://dx.doi.org/10.1103/PhysRevX.10.021037}{\emph{Phys. Rev. X} {\bf
  10} (2020) 021037}, [\href{https://arxiv.org/abs/1812.09613}{{\tt
  1812.09613}}].

\bibitem{Honda:2019cio}
M.~Honda, \emph{{Quantum Black Hole Entropy from 4d Supersymmetric Cardy
  formula}}, \href{http://dx.doi.org/10.1103/PhysRevD.100.026008}{\emph{Phys.
  Rev. D} {\bf 100} (2019) 026008},
  [\href{https://arxiv.org/abs/1901.08091}{{\tt 1901.08091}}].

\bibitem{ArabiArdehali:2019tdm}
A.~Arabi~Ardehali, \emph{{Cardy-like asymptotics of the 4d $ \mathcal{N}=4 $
  index and AdS$_{5}$ blackholes}},
  \href{http://dx.doi.org/10.1007/JHEP06(2019)134}{\emph{JHEP} {\bf 06} (2019)
  134}, [\href{https://arxiv.org/abs/1902.06619}{{\tt 1902.06619}}].

\bibitem{Kim:2019yrz}
J.~Kim, S.~Kim and J.~Song, \emph{{A 4d $ \mathcal{N} $ = 1 Cardy Formula}},
  \href{http://dx.doi.org/10.1007/JHEP01(2021)025}{\emph{JHEP} {\bf 01} (2021)
  025}, [\href{https://arxiv.org/abs/1904.03455}{{\tt 1904.03455}}].

\bibitem{Cabo-Bizet:2019osg}
A.~Cabo-Bizet, D.~Cassani, D.~Martelli and S.~Murthy, \emph{{The asymptotic
  growth of states of the 4d $ \mathcal{N}=1 $ superconformal index}},
  \href{http://dx.doi.org/10.1007/JHEP08(2019)120}{\emph{JHEP} {\bf 08} (2019)
  120}, [\href{https://arxiv.org/abs/1904.05865}{{\tt 1904.05865}}].

\bibitem{Larsen:2019oll}
F.~Larsen, J.~Nian and Y.~Zeng, \emph{{AdS$_{5}$ black hole entropy near the
  BPS limit}}, \href{http://dx.doi.org/10.1007/JHEP06(2020)001}{\emph{JHEP}
  {\bf 06} (2020) 001}, [\href{https://arxiv.org/abs/1907.02505}{{\tt
  1907.02505}}].

\bibitem{Murthy:2020scj}
S.~Murthy, \emph{{Growth of the $\frac {1} {16}$-BPS index in 4d $N=4$
  supersymmetric Yang-Mills theory}},
  \href{http://dx.doi.org/10.1103/PhysRevD.105.L021903}{\emph{Phys. Rev. D}
  {\bf 105} (2022) L021903}, [\href{https://arxiv.org/abs/2005.10843}{{\tt
  2005.10843}}].

\bibitem{Agarwal:2020zwm}
P.~Agarwal, S.~Choi, J.~Kim, S.~Kim and J.~Nahmgoong, \emph{{AdS black holes
  and finite N indices}},
  \href{http://dx.doi.org/10.1103/PhysRevD.103.126006}{\emph{Phys. Rev. D} {\bf
  103} (2021) 126006}, [\href{https://arxiv.org/abs/2005.11240}{{\tt
  2005.11240}}].

\bibitem{GonzalezLezcano:2020yeb}
A.~Gonz{\'a}lez~Lezcano, J.~Hong, J.~T. Liu and L.~A. Pando~Zayas,
  \emph{{Sub-leading Structures in Superconformal Indices: Subdominant Saddles
  and Logarithmic Contributions}},
  \href{http://dx.doi.org/10.1007/JHEP01(2021)001}{\emph{JHEP} {\bf 01} (2021)
  001}, [\href{https://arxiv.org/abs/2007.12604}{{\tt 2007.12604}}].

\bibitem{Choi:2021lbk}
S.~Choi, S.~Jeong and S.~Kim, \emph{{The Yang-Mills duals of small AdS black
  holes}}, \href{http://dx.doi.org/10.1007/JHEP07(2024)067}{\emph{JHEP} {\bf
  07} (2024) 067}, [\href{https://arxiv.org/abs/2103.01401}{{\tt 2103.01401}}].

\bibitem{Colombo:2021kbb}
E.~Colombo, \emph{{The large-N limit of 4d superconformal indices for general
  BPS charges}}, \href{http://dx.doi.org/10.1007/JHEP12(2022)013}{\emph{JHEP}
  {\bf 12} (2022) 013}, [\href{https://arxiv.org/abs/2110.01911}{{\tt
  2110.01911}}].

\bibitem{Choi:2021rxi}
S.~Choi, S.~Jeong, S.~Kim and E.~Lee, \emph{{Exact QFT duals of AdS black
  holes}}, \href{http://dx.doi.org/10.1007/JHEP09(2023)138}{\emph{JHEP} {\bf
  09} (2023) 138}, [\href{https://arxiv.org/abs/2111.10720}{{\tt 2111.10720}}].

\bibitem{Aharony:2024ntg}
O.~Aharony, O.~Mamroud, S.~Nowik and M.~Weissman, \emph{{Bethe Ansatz for the
  superconformal index with unequal angular momenta}},
  \href{http://dx.doi.org/10.1103/PhysRevD.109.085015}{\emph{Phys. Rev. D} {\bf
  109} (2024) 085015}, [\href{https://arxiv.org/abs/2402.03977}{{\tt
  2402.03977}}].

\bibitem{Cardy:1986ie}
J.~L. Cardy, \emph{{Operator Content of Two-Dimensional Conformally Invariant
  Theories}}, \href{http://dx.doi.org/10.1016/0550-3213(86)90552-3}{\emph{Nucl.
  Phys. B} {\bf 270} (1986) 186--204}.

\bibitem{DiPietro:2014bca}
L.~Di~Pietro and Z.~Komargodski, \emph{{Cardy formulae for SUSY theories in $d
  =$ 4 and $d =$ 6}},
  \href{http://dx.doi.org/10.1007/JHEP12(2014)031}{\emph{JHEP} {\bf 12} (2014)
  031}, [\href{https://arxiv.org/abs/1407.6061}{{\tt 1407.6061}}].

\bibitem{Choi:2018fdc}
S.~Choi, C.~Hwang, S.~Kim and J.~Nahmgoong, \emph{{Entropy Functions of BPS
  Black Holes in AdS$_{4}$ and AdS$_{6}$}},
  \href{http://dx.doi.org/10.3938/jkps.76.101}{\emph{J. Korean Phys. Soc.} {\bf
  76} (2020) 101--108}, [\href{https://arxiv.org/abs/1811.02158}{{\tt
  1811.02158}}].

\bibitem{Choi:2019zpz}
S.~Choi, C.~Hwang and S.~Kim, \emph{{Quantum vortices, M2-branes and black
  holes}}, \href{http://dx.doi.org/10.1007/JHEP09(2024)096}{\emph{JHEP} {\bf
  09} (2024) 096}, [\href{https://arxiv.org/abs/1908.02470}{{\tt 1908.02470}}].

\bibitem{Hosseini:2018dob}
S.~M. Hosseini, K.~Hristov and A.~Zaffaroni, \emph{{A note on the entropy of
  rotating BPS AdS$_7\times S^4$ black holes}},
  \href{http://dx.doi.org/10.1007/JHEP05(2018)121}{\emph{JHEP} {\bf 05} (2018)
  121}, [\href{https://arxiv.org/abs/1803.07568}{{\tt 1803.07568}}].

\bibitem{Choi:2019miv}
S.~Choi and S.~Kim, \emph{{Large AdS$_{6}$ black holes from CFT$_{5}$}},
  \href{http://dx.doi.org/10.1007/JHEP08(2024)228}{\emph{JHEP} {\bf 08} (2024)
  228}, [\href{https://arxiv.org/abs/1904.01164}{{\tt 1904.01164}}].

\bibitem{Larsen:2021wnu}
F.~Larsen and S.~Lee, \emph{{Microscopic entropy of AdS$_{3}$ black holes
  revisited}}, \href{http://dx.doi.org/10.1007/JHEP07(2021)038}{\emph{JHEP}
  {\bf 07} (2021) 038}, [\href{https://arxiv.org/abs/2101.08497}{{\tt
  2101.08497}}].

\bibitem{Bobev:2015kza}
N.~Bobev, M.~Bullimore and H.-C. Kim, \emph{{Supersymmetric Casimir Energy and
  the Anomaly Polynomial}},
  \href{http://dx.doi.org/10.1007/JHEP09(2015)142}{\emph{JHEP} {\bf 09} (2015)
  142}, [\href{https://arxiv.org/abs/1507.08553}{{\tt 1507.08553}}].

\bibitem{Larsen:2024fmp}
F.~Larsen and S.~Lee, \emph{{Supersymmetric charge constraints on AdS black
  holes from free fields}},
  \href{http://dx.doi.org/10.1007/JHEP09(2024)118}{\emph{JHEP} {\bf 09} (2024)
  118}, [\href{https://arxiv.org/abs/2405.17648}{{\tt 2405.17648}}].

\bibitem{Lee:2024jui}
S.~Lee, \emph{{Quantum Anatomy of Supersymmetric Black Holes in AdS
  Spacetimes}}.
\newblock PhD thesis, Michigan U., 2024.
\newblock \href{https://arxiv.org/abs/2409.03862}{{\tt 2409.03862}}.
\newblock 10.7302/24063.

\bibitem{Maldacena:1998bw}
J.~M. Maldacena and A.~Strominger, \emph{{AdS(3) black holes and a stringy
  exclusion principle}},
  \href{http://dx.doi.org/10.1088/1126-6708/1998/12/005}{\emph{JHEP} {\bf 12}
  (1998) 005}, [\href{https://arxiv.org/abs/hep-th/9804085}{{\tt
  hep-th/9804085}}].

\bibitem{Jevicki:1998rr}
A.~Jevicki and S.~Ramgoolam, \emph{{Noncommutative gravity from the AdS / CFT
  correspondence}},
  \href{http://dx.doi.org/10.1088/1126-6708/1999/04/032}{\emph{JHEP} {\bf 04}
  (1999) 032}, [\href{https://arxiv.org/abs/hep-th/9902059}{{\tt
  hep-th/9902059}}].

\bibitem{Ho:1999bn}
P.-M. Ho, S.~Ramgoolam and R.~Tatar, \emph{{Quantum space-times and finite N
  effects in 4-D superYang-Mills theories}},
  \href{http://dx.doi.org/10.1016/S0550-3213(99)00819-6}{\emph{Nucl. Phys. B}
  {\bf 573} (2000) 364--376}, [\href{https://arxiv.org/abs/hep-th/9907145}{{\tt
  hep-th/9907145}}].

\bibitem{McGreevy:2000cw}
J.~McGreevy, L.~Susskind and N.~Toumbas, \emph{{Invasion of the giant gravitons
  from Anti-de Sitter space}},
  \href{http://dx.doi.org/10.1088/1126-6708/2000/06/008}{\emph{JHEP} {\bf 06}
  (2000) 008}, [\href{https://arxiv.org/abs/hep-th/0003075}{{\tt
  hep-th/0003075}}].

\bibitem{Myers:1999ps}
R.~C. Myers, \emph{{Dielectric branes}},
  \href{http://dx.doi.org/10.1088/1126-6708/1999/12/022}{\emph{JHEP} {\bf 12}
  (1999) 022}, [\href{https://arxiv.org/abs/hep-th/9910053}{{\tt
  hep-th/9910053}}].

\bibitem{Grisaru:2000zn}
M.~T. Grisaru, R.~C. Myers and O.~Tafjord, \emph{{SUSY and goliath}},
  \href{http://dx.doi.org/10.1088/1126-6708/2000/08/040}{\emph{JHEP} {\bf 08}
  (2000) 040}, [\href{https://arxiv.org/abs/hep-th/0008015}{{\tt
  hep-th/0008015}}].

\bibitem{Hashimoto:2000zp}
A.~Hashimoto, S.~Hirano and N.~Itzhaki, \emph{{Large branes in AdS and their
  field theory dual}},
  \href{http://dx.doi.org/10.1088/1126-6708/2000/08/051}{\emph{JHEP} {\bf 08}
  (2000) 051}, [\href{https://arxiv.org/abs/hep-th/0008016}{{\tt
  hep-th/0008016}}].

\bibitem{Balasubramanian:2001nh}
V.~Balasubramanian, M.~Berkooz, A.~Naqvi and M.~J. Strassler, \emph{{Giant
  gravitons in conformal field theory}},
  \href{http://dx.doi.org/10.1088/1126-6708/2002/04/034}{\emph{JHEP} {\bf 04}
  (2002) 034}, [\href{https://arxiv.org/abs/hep-th/0107119}{{\tt
  hep-th/0107119}}].

\bibitem{Aprile:2020uxk}
F.~Aprile, J.~M. Drummond, P.~Heslop, H.~Paul, F.~Sanfilippo, M.~Santagata
  et~al., \emph{{Single particle operators and their correlators in free $
  \mathcal{N} $ = 4 SYM}},
  \href{http://dx.doi.org/10.1007/JHEP11(2020)072}{\emph{JHEP} {\bf 11} (2020)
  072}, [\href{https://arxiv.org/abs/2007.09395}{{\tt 2007.09395}}].

\bibitem{Corley:2001zk}
S.~Corley, A.~Jevicki and S.~Ramgoolam, \emph{{Exact correlators of giant
  gravitons from dual N=4 SYM theory}},
  \href{http://dx.doi.org/10.4310/ATMP.2001.v5.n4.a6}{\emph{Adv. Theor. Math.
  Phys.} {\bf 5} (2002) 809--839},
  [\href{https://arxiv.org/abs/hep-th/0111222}{{\tt hep-th/0111222}}].

\bibitem{DHoker:1999kzh}
E.~D'Hoker, D.~Z. Freedman, S.~D. Mathur, A.~Matusis and L.~Rastelli,
  \emph{{Graviton exchange and complete four point functions in the AdS / CFT
  correspondence}},
  \href{http://dx.doi.org/10.1016/S0550-3213(99)00525-8}{\emph{Nucl. Phys. B}
  {\bf 562} (1999) 353--394}, [\href{https://arxiv.org/abs/hep-th/9903196}{{\tt
  hep-th/9903196}}].

\bibitem{deMelloKoch:2004crq}
R.~de~Mello~Koch and R.~Gwyn, \emph{{Giant graviton correlators from dual SU(N)
  super Yang-Mills theory}},
  \href{http://dx.doi.org/10.1088/1126-6708/2004/11/081}{\emph{JHEP} {\bf 11}
  (2004) 081}, [\href{https://arxiv.org/abs/hep-th/0410236}{{\tt
  hep-th/0410236}}].

\bibitem{Bissi:2011dc}
A.~Bissi, C.~Kristjansen, D.~Young and K.~Zoubos, \emph{{Holographic
  three-point functions of giant gravitons}},
  \href{http://dx.doi.org/10.1007/JHEP06(2011)085}{\emph{JHEP} {\bf 06} (2011)
  085}, [\href{https://arxiv.org/abs/1103.4079}{{\tt 1103.4079}}].

\bibitem{Eden:2011we}
B.~Eden, P.~Heslop, G.~P. Korchemsky and E.~Sokatchev, \emph{{Hidden symmetry
  of four-point correlation functions and amplitudes in N=4 SYM}},
  \href{http://dx.doi.org/10.1016/j.nuclphysb.2012.04.007}{\emph{Nucl. Phys. B}
  {\bf 862} (2012) 193--231}, [\href{https://arxiv.org/abs/1108.3557}{{\tt
  1108.3557}}].

\bibitem{Caputa:2012yj}
P.~Caputa, R.~de~Mello~Koch and K.~Zoubos, \emph{{Extremal versus Non-Extremal
  Correlators with Giant Gravitons}},
  \href{http://dx.doi.org/10.1007/JHEP08(2012)143}{\emph{JHEP} {\bf 08} (2012)
  143}, [\href{https://arxiv.org/abs/1204.4172}{{\tt 1204.4172}}].

\bibitem{Chicherin:2018avq}
D.~Chicherin, A.~Georgoudis, V.~Gon{\c{c}}alves and R.~Pereira, \emph{{All
  five-loop planar four-point functions of half-BPS operators in $\mathcal N=4$
  SYM}}, \href{http://dx.doi.org/10.1007/JHEP11(2018)069}{\emph{JHEP} {\bf 11}
  (2018) 069}, [\href{https://arxiv.org/abs/1809.00551}{{\tt 1809.00551}}].

\bibitem{Jiang:2019xdz}
Y.~Jiang, S.~Komatsu and E.~Vescovi, \emph{{Structure constants in $
  \mathcal{N} $ = 4 SYM at finite coupling as worldsheet g-function}},
  \href{http://dx.doi.org/10.1007/JHEP07(2020)037}{\emph{JHEP} {\bf 07} (2020)
  037}, [\href{https://arxiv.org/abs/1906.07733}{{\tt 1906.07733}}].

\bibitem{Jiang:2019zig}
Y.~Jiang, S.~Komatsu and E.~Vescovi, \emph{{Exact Three-Point Functions of
  Determinant Operators in Planar $N=4$ Supersymmetric Yang-Mills Theory}},
  \href{http://dx.doi.org/10.1103/PhysRevLett.123.191601}{\emph{Phys. Rev.
  Lett.} {\bf 123} (2019) 191601},
  [\href{https://arxiv.org/abs/1907.11242}{{\tt 1907.11242}}].

\bibitem{Jiang:2023uut}
Y.~Jiang, Y.~Wu and Y.~Zhang, \emph{{Giant correlators at quantum level}},
  \href{http://dx.doi.org/10.1007/JHEP05(2024)345}{\emph{JHEP} {\bf 05} (2024)
  345}, [\href{https://arxiv.org/abs/2311.16791}{{\tt 2311.16791}}].

\bibitem{He:2026ios}
S.~He, C.~Shi, Y.~Tang and C.~Wen, \emph{{Bootstrapping giant graviton
  correlators}}, \href{http://dx.doi.org/10.1103/9nr9-5y4f}{\emph{Phys. Rev. D}
  {\bf 114} (2026) 046029}, [\href{https://arxiv.org/abs/2605.14281}{{\tt
  2605.14281}}].

\bibitem{Chen:2026fnf}
J.~Chen, X.-E. Du, H.~Paul and X.~Zhou, \emph{{Quantum gravity corrections to
  giant graviton correlators}},
  \href{http://dx.doi.org/10.1007/JHEP11(2026)208}{\emph{JHEP} {\bf 11} (2026)
  208}, [\href{https://arxiv.org/abs/2607.25054}{{\tt 2607.25054}}].

\bibitem{Mikhailov:2000ya}
A.~Mikhailov, \emph{{Giant gravitons from holomorphic surfaces}},
  \href{http://dx.doi.org/10.1088/1126-6708/2000/11/027}{\emph{JHEP} {\bf 11}
  (2000) 027}, [\href{https://arxiv.org/abs/hep-th/0010206}{{\tt
  hep-th/0010206}}].

\bibitem{Biswas:2006tj}
I.~Biswas, D.~Gaiotto, S.~Lahiri and S.~Minwalla, \emph{{Supersymmetric states
  of N=4 Yang-Mills from giant gravitons}},
  \href{http://dx.doi.org/10.1088/1126-6708/2007/12/006}{\emph{JHEP} {\bf 12}
  (2007) 006}, [\href{https://arxiv.org/abs/hep-th/0606087}{{\tt
  hep-th/0606087}}].

\bibitem{Beasley:2002xv}
C.~E. Beasley, \emph{{BPS branes from baryons}},
  \href{http://dx.doi.org/10.1088/1126-6708/2002/11/015}{\emph{JHEP} {\bf 11}
  (2002) 015}, [\href{https://arxiv.org/abs/hep-th/0207125}{{\tt
  hep-th/0207125}}].

\bibitem{Berenstein:2005aa}
D.~Berenstein, \emph{{Large N BPS states and emergent quantum gravity}},
  \href{http://dx.doi.org/10.1088/1126-6708/2006/01/125}{\emph{JHEP} {\bf 01}
  (2006) 125}, [\href{https://arxiv.org/abs/hep-th/0507203}{{\tt
  hep-th/0507203}}].

\bibitem{Lin:2004nb}
H.~Lin, O.~Lunin and J.~M. Maldacena, \emph{{Bubbling AdS space and 1/2 BPS
  geometries}},
  \href{http://dx.doi.org/10.1088/1126-6708/2004/10/025}{\emph{JHEP} {\bf 10}
  (2004) 025}, [\href{https://arxiv.org/abs/hep-th/0409174}{{\tt
  hep-th/0409174}}].

\bibitem{Mandal:2006tk}
G.~Mandal and N.~V. Suryanarayana, \emph{{Counting 1/8-BPS dual-giants}},
  \href{http://dx.doi.org/10.1088/1126-6708/2007/03/031}{\emph{JHEP} {\bf 03}
  (2007) 031}, [\href{https://arxiv.org/abs/hep-th/0606088}{{\tt
  hep-th/0606088}}].

\bibitem{Grant:2008sk}
L.~Grant, P.~A. Grassi, S.~Kim and S.~Minwalla, \emph{{Comments on 1/16 BPS
  Quantum States and Classical Configurations}},
  \href{http://dx.doi.org/10.1088/1126-6708/2008/05/049}{\emph{JHEP} {\bf 05}
  (2008) 049}, [\href{https://arxiv.org/abs/0803.4183}{{\tt 0803.4183}}].

\bibitem{Chang:2013fba}
C.-M. Chang and X.~Yin, \emph{{1/16 BPS states in $\mathcal N=$ 4
  super-Yang-Mills theory}},
  \href{http://dx.doi.org/10.1103/PhysRevD.88.106005}{\emph{Phys. Rev. D} {\bf
  88} (2013) 106005}, [\href{https://arxiv.org/abs/1305.6314}{{\tt
  1305.6314}}].

\bibitem{Chang:2022mjp}
C.-M. Chang and Y.-H. Lin, \emph{{Words to describe a black hole}},
  \href{http://dx.doi.org/10.1007/JHEP02(2023)109}{\emph{JHEP} {\bf 02} (2023)
  109}, [\href{https://arxiv.org/abs/2209.06728}{{\tt 2209.06728}}].

\bibitem{Choi:2022caq}
S.~Choi, S.~Kim, E.~Lee and J.~Park, \emph{{The shape of non-graviton operators
  for SU(2)}}, \href{http://dx.doi.org/10.1007/JHEP09(2024)029}{\emph{JHEP}
  {\bf 09} (2024) 029}, [\href{https://arxiv.org/abs/2209.12696}{{\tt
  2209.12696}}].

\bibitem{Choi:2023znd}
S.~Choi, S.~Kim, E.~Lee, S.~Lee and J.~Park, \emph{{Towards quantum black hole
  microstates}}, \href{http://dx.doi.org/10.1007/JHEP11(2023)175}{\emph{JHEP}
  {\bf 11} (2023) 175}, [\href{https://arxiv.org/abs/2304.10155}{{\tt
  2304.10155}}].

\bibitem{Choi:2023vdm}
J.~Choi, S.~Choi, S.~Kim, J.~Lee and S.~Lee, \emph{{Finite N black hole
  cohomologies}}, \href{http://dx.doi.org/10.1007/JHEP12(2024)029}{\emph{JHEP}
  {\bf 12} (2024) 029}, [\href{https://arxiv.org/abs/2312.16443}{{\tt
  2312.16443}}].

\bibitem{deMelloKoch:2024pcs}
R.~de~Mello~Koch, M.~Kim, S.~Kim, J.~Lee and S.~Lee, \emph{{Brane-fused black
  hole operators}},
  \href{http://dx.doi.org/10.1007/JHEP07(2025)216}{\emph{JHEP} {\bf 07} (2025)
  216}, [\href{https://arxiv.org/abs/2412.08695}{{\tt 2412.08695}}].

\bibitem{Gaikwad:2025ugk}
A.~Gaikwad, T.~Kibe, S.~van Leuven and K.~Mathieson, \emph{{To gauge or to
  double gauge? Matrix models, global symmetry, and black hole cohomologies}},
  \href{http://dx.doi.org/10.1007/JHEP05(2026)133}{\emph{JHEP} {\bf 05} (2026)
  133}, [\href{https://arxiv.org/abs/2512.02103}{{\tt 2512.02103}}].

\bibitem{Chang:2024zqi}
C.-M. Chang and Y.-H. Lin, \emph{{Holographic covering and the fortuity of
  black holes}},
  \href{http://dx.doi.org/10.21468/SciPostPhys.21.5.119}{\emph{SciPost Phys.}
  {\bf 21} (2026) 119}, [\href{https://arxiv.org/abs/2402.10129}{{\tt
  2402.10129}}].

\bibitem{Chang:2025rqy}
C.-M. Chang, Y.-H. Lin and H.~Zhang, \emph{{Fortuity in the D1-D5 system}},
  \href{http://dx.doi.org/10.21468/scipostphys.21.4.096}{\emph{SciPost Phys.}
  {\bf 21} (2026) 096}, [\href{https://arxiv.org/abs/2501.05448}{{\tt
  2501.05448}}].

\bibitem{Hughes:2025tdy}
M.~R.~R. Hughes and M.~Shigemori, \emph{{Fortuity and supergravity}},
  \href{http://dx.doi.org/10.1007/JHEP03(2026)130}{\emph{JHEP} {\bf 03} (2026)
  130}, [\href{https://arxiv.org/abs/2505.14888}{{\tt 2505.14888}}].

\bibitem{Kim:2025vup}
S.~Kim, J.~Lee, S.~Lee and H.~Oh, \emph{{BPS phases and fortuity in higher spin
  holography}}, \href{http://dx.doi.org/10.1007/JHEP07(2026)218}{\emph{JHEP}
  {\bf 07} (2026) 218}, [\href{https://arxiv.org/abs/2511.03105}{{\tt
  2511.03105}}].

\bibitem{Chang:2025wgo}
C.-M. Chang and H.~Zhang, \emph{{Fortuity and R-charge concentration in the
  D1-D5 CFT}},  \href{https://arxiv.org/abs/2511.23294}{{\tt 2511.23294}}.

\bibitem{Belin:2025hsg}
A.~Belin, P.~Singh, R.~Vadala and A.~Zaffaroni, \emph{{Fortuity in ABJM}},
  \href{http://dx.doi.org/10.1007/JHEP08(2026)028}{\emph{JHEP} {\bf 08} (2026)
  028}, [\href{https://arxiv.org/abs/2512.04146}{{\tt 2512.04146}}].

\bibitem{Choi:2025pqr}
J.~Choi and S.~Kim, \emph{{Fortuity and relevant deformation}},
  \href{http://dx.doi.org/10.1007/JHEP07(2026)097}{\emph{JHEP} {\bf 07} (2026)
  097}, [\href{https://arxiv.org/abs/2512.12674}{{\tt 2512.12674}}].

\bibitem{Behan:2025hbx}
C.~Behan and L.~P. de~Gioia, \emph{{Two roads to fortuity in ABJM theory}},
  \href{http://dx.doi.org/10.1007/JHEP06(2026)217}{\emph{JHEP} {\bf 06} (2026)
  217}, [\href{https://arxiv.org/abs/2512.23603}{{\tt 2512.23603}}].

\bibitem{Giusto:2026rpl}
S.~Giusto, J.~Inglis and R.~Russo, \emph{{Fortuity beyond counting: an explicit
  construction}}, \href{http://dx.doi.org/10.1007/JHEP10(2026)142}{\emph{JHEP}
  {\bf 10} (2026) 142}, [\href{https://arxiv.org/abs/2606.20353}{{\tt
  2606.20353}}].

\bibitem{Chang:2024lxt}
C.-M. Chang, Y.~Chen, B.~S. Sia and Z.~Yang, \emph{{Fortuity in SYK models}},
  \href{http://dx.doi.org/10.1007/JHEP08(2025)003}{\emph{JHEP} {\bf 08} (2025)
  003}, [\href{https://arxiv.org/abs/2412.06902}{{\tt 2412.06902}}].

\bibitem{deMelloKoch:2025cec}
R.~de~Mello~Koch, A.~Ghosh and H.~J.~R. Van~Zyl, \emph{{Bosonic fortuity in
  vector models}}, \href{http://dx.doi.org/10.1007/JHEP06(2025)246}{\emph{JHEP}
  {\bf 06} (2025) 246}, [\href{https://arxiv.org/abs/2504.14181}{{\tt
  2504.14181}}].

\bibitem{Chen:2025sum}
Y.~Chen, \emph{{Fortuity with a single matrix}},
  \href{https://arxiv.org/abs/2511.00790}{{\tt 2511.00790}}.

\bibitem{Fliss:2026rad}
J.~R. Fliss, V.~Jejjala and O.~Parrikar, \emph{{Fortuity and complexity in a
  simple quark model}},
  \href{http://dx.doi.org/10.1007/JHEP09(2026)040}{\emph{JHEP} {\bf 09} (2026)
  040}, [\href{https://arxiv.org/abs/2605.16254}{{\tt 2605.16254}}].

\bibitem{Chryssanthacopoulos:2026mni}
J.~Chryssanthacopoulos and D.~Vegh, \emph{{Fortuity and fragility in
  supersymmetric SYK}},  \href{https://arxiv.org/abs/2608.12160}{{\tt
  2608.12160}}.

\bibitem{Gadde:2025yoa}
A.~Gadde, E.~Lee, R.~Raj and S.~Tomar, \emph{{Probing non-graviton spectra in $
  \mathcal{N}=4 $ SYM via BMN truncation and S-duality}},
  \href{http://dx.doi.org/10.1007/JHEP02(2026)026}{\emph{JHEP} {\bf 02} (2026)
  026}, [\href{https://arxiv.org/abs/2506.13887}{{\tt 2506.13887}}].

\bibitem{Chang:2025mqp}
C.-M. Chang and Y.-H. Lin, \emph{{Violation of S-duality in classical
  $Q$-cohomology}},  \href{https://arxiv.org/abs/2510.24008}{{\tt 2510.24008}}.

\bibitem{Choi:2025bhi}
J.~Choi and E.~Lee, \emph{{Konishi lifts a black hole}},
  \href{https://arxiv.org/abs/2511.09519}{{\tt 2511.09519}}.

\bibitem{Budzik:2025zvu}
K.~Budzik and J.~Kulp, \emph{{Loop corrected supercharges from holomorphic
  anomalies}}, \href{http://dx.doi.org/10.1007/JHEP08(2026)089}{\emph{JHEP}
  {\bf 08} (2026) 089}, [\href{https://arxiv.org/abs/2512.07771}{{\tt
  2512.07771}}].

\bibitem{Kim:2026rnx}
S.~Kim, S.~Kim, S.~Lee and J.~Park, \emph{{Quantum black hole cohomologies}},
  \href{https://arxiv.org/abs/2606.27955}{{\tt 2606.27955}}.

\bibitem{Behan:2026her}
C.~Behan and L.~P. de~Gioia, \emph{{Fortuitous ABJM Operators as Black Holes}},
   \href{https://arxiv.org/abs/2609.08052}{{\tt 2609.08052}}.

\bibitem{Choi:2026faq}
J.~Choi, S.~Choi and S.~Kim, \emph{{Fortuity on the conifold}},
  \href{https://arxiv.org/abs/2609.19297}{{\tt 2609.19297}}.

\bibitem{Kim:2026mch}
S.~Kim, J.~Lee, S.~Lee and J.~Song, \emph{{Black hole cohomologies in N=4
  SYM}},  \href{https://arxiv.org/abs/2610.20340}{{\tt 2610.20340}}.

\bibitem{Github:2026}
N.~Benjamin, A.~Guerrieri, V.~Rodriguez, D.~Simmons-Duffin, Y.~Wang and
  Z.~Zheng, ``{Fortuity: fortuitous BPS states of $\mathcal{N}=4$ SYM at weak
  coupling}.'' \href{https://github.com/davidsd/fortuity-ai}{GitHub repository
  \texttt{davidsd/fortuity-ai}}, 2026.

\bibitem{deMelloKoch:2026sbd}
R.~de~Mello~Koch, M.~Kim and S.~Liu, \emph{{Fortuitous BMN Cohomology at Every
  $N$}},  \href{https://arxiv.org/abs/2610.21592}{{\tt 2610.21592}}.

\bibitem{Kibe:2026qid}
T.~Kibe, S.~van Leuven and K.~Mathieson, \emph{{Non-Coulomb $Q$-cohomology and
  quantum lifting}},  \href{https://arxiv.org/abs/2610.22332}{{\tt
  2610.22332}}.

\bibitem{deMelloKoch:2026cvn}
R.~de~Mello~Koch, S.~Duary, M.~Kim and S.~Liu, \emph{{Fortuitous BMN Operators
  from Multiple Cores}},  \href{https://arxiv.org/abs/2611.04722}{{\tt
  2611.04722}}.

\bibitem{Chen:2026brc}
Y.~Chen, \emph{{BPS Bootstrap}},  \href{https://arxiv.org/abs/2611.13097}{{\tt
  2611.13097}}.

\bibitem{Li:2026eub}
B.~Li, K.~Liu and C.-M. Chang, \emph{{Holomorphic Feynman diagrams in four
  dimensions and the quantum BPS ring}},
  \href{https://arxiv.org/abs/2611.24160}{{\tt 2611.24160}}.

\bibitem{myWIP}
K.~Bajaj, Y.~Chen, T.~Kibe, S.~Lee, S.~van Leuven and K.~Mathieson. In
  preparation.

\bibitem{Beisert:2004ry}
N.~Beisert, \emph{{The Dilatation operator of N=4 super Yang-Mills theory and
  integrability}},
  \href{http://dx.doi.org/10.1016/j.physrep.2004.09.007}{\emph{Phys. Rept.}
  {\bf 405} (2004) 1--202}, [\href{https://arxiv.org/abs/hep-th/0407277}{{\tt
  hep-th/0407277}}].

\bibitem{Caputa:2025ikn}
P.~Caputa and R.~de~Mello~Koch, \emph{{Gauge invariants at arbitrary N and
  trace relations}},
  \href{http://dx.doi.org/10.1007/JHEP12(2025)165}{\emph{JHEP} {\bf 12} (2025)
  165}, [\href{https://arxiv.org/abs/2509.05834}{{\tt 2509.05834}}].

\bibitem{deMelloKoch:2026plq}
R.~de~Mello~Koch, M.~Kim, A.~L. Mahu and A.~Rudra, \emph{{A pedagogical
  introduction to invariant theory and finite-$N$ holography}},
  \href{https://arxiv.org/abs/2608.22952}{{\tt 2608.22952}}.

\bibitem{Intriligator:1998ig}
K.~A. Intriligator, \emph{{Bonus symmetries of N=4 superYang-Mills correlation
  functions via AdS duality}},
  \href{http://dx.doi.org/10.1016/S0550-3213(99)00242-4}{\emph{Nucl. Phys. B}
  {\bf 551} (1999) 575--600}, [\href{https://arxiv.org/abs/hep-th/9811047}{{\tt
  hep-th/9811047}}].

\bibitem{Berenstein:2002jq}
D.~E. Berenstein, J.~M. Maldacena and H.~S. Nastase, \emph{{Strings in flat
  space and pp waves from N=4 superYang-Mills}},
  \href{http://dx.doi.org/10.1088/1126-6708/2002/04/013}{\emph{JHEP} {\bf 04}
  (2002) 013}, [\href{https://arxiv.org/abs/hep-th/0202021}{{\tt
  hep-th/0202021}}].

\bibitem{Kim:2003rza}
N.~Kim, T.~Klose and J.~Plefka, \emph{{Plane wave matrix theory from N=4
  superYang-Mills on R x S**3}},
  \href{http://dx.doi.org/10.1016/j.nuclphysb.2003.08.019}{\emph{Nucl. Phys. B}
  {\bf 671} (2003) 359--382}, [\href{https://arxiv.org/abs/hep-th/0306054}{{\tt
  hep-th/0306054}}].

\bibitem{Zwiebel:2011wa}
B.~I. Zwiebel, \emph{{Charging the Superconformal Index}},
  \href{http://dx.doi.org/10.1007/JHEP01(2012)116}{\emph{JHEP} {\bf 01} (2012)
  116}, [\href{https://arxiv.org/abs/1111.1773}{{\tt 1111.1773}}].

\bibitem{Gomis:2025gzb}
J.~Gomis, \emph{{The AdS/$\mathsf{C}$-$\mathsf{P}$-${\mathsf T}$
  Correspondence}},  \href{https://arxiv.org/abs/2507.12467}{{\tt 2507.12467}}.

\bibitem{Kim:2023sig}
S.~Kim, S.~Kundu, E.~Lee, J.~Lee, S.~Minwalla and C.~Patel, \emph{{Grey
  Galaxies{\textquoteright} as an endpoint of the Kerr-AdS superradiant
  instability}}, \href{http://dx.doi.org/10.1007/JHEP11(2023)024}{\emph{JHEP}
  {\bf 11} (2023) 024}, [\href{https://arxiv.org/abs/2305.08922}{{\tt
  2305.08922}}].

\bibitem{Choi:2024xnv}
S.~Choi, D.~Jain, S.~Kim, V.~Krishna, E.~Lee, S.~Minwalla et~al., \emph{{Dual
  dressed black holes as the end point of the charged superradiant instability
  in $\mathcal{N} = 4$ Yang Mills}},
  \href{http://dx.doi.org/10.21468/SciPostPhys.18.4.137}{\emph{SciPost Phys.}
  {\bf 18} (2025) 137}, [\href{https://arxiv.org/abs/2409.18178}{{\tt
  2409.18178}}].

\bibitem{Bajaj:2024utv}
K.~Bajaj, V.~Kumar, S.~Minwalla, J.~Mukherjee and A.~Rahaman, \emph{{Grey
  galaxies in $AdS_5$}},
  \href{http://dx.doi.org/10.21468/scipostphys.20.6.178}{\emph{SciPost Phys.}
  {\bf 20} (2026) 178}, [\href{https://arxiv.org/abs/2412.06904}{{\tt
  2412.06904}}].

\bibitem{Choi:2025lck}
S.~Choi, D.~Jain, S.~Kim, V.~Krishna, G.~Kwon, E.~Lee et~al.,
  \emph{{Supersymmetric grey galaxies, dual dressed black holes and the
  superconformal index}},
  \href{http://dx.doi.org/10.21468/SciPostPhys.19.3.072}{\emph{SciPost Phys.}
  {\bf 19} (2025) 072}, [\href{https://arxiv.org/abs/2501.17217}{{\tt
  2501.17217}}].

\bibitem{Larsen:2025jqo}
F.~Larsen and S.~Lee, \emph{{Instability of black holes in AdS$_3\times S^3$}},
  \href{http://dx.doi.org/10.1016/j.nuclphysb.2026.117370}{\emph{Nucl. Phys. B}
  {\bf 1024} (2026) 117370}, [\href{https://arxiv.org/abs/2507.04131}{{\tt
  2507.04131}}].

\bibitem{Fu:2016vas}
W.~Fu, D.~Gaiotto, J.~Maldacena and S.~Sachdev, \emph{{Supersymmetric
  Sachdev-Ye-Kitaev models}},
  \href{http://dx.doi.org/10.1103/PhysRevD.95.026009}{\emph{Phys. Rev. D} {\bf
  95} (2017) 026009}, [\href{https://arxiv.org/abs/1610.08917}{{\tt
  1610.08917}}].

\bibitem{Heydeman:2022lse}
M.~Heydeman, G.~J. Turiaci and W.~Zhao, \emph{{Phases of $ \mathcal{N} $ = 2
  Sachdev-Ye-Kitaev models}},
  \href{http://dx.doi.org/10.1007/JHEP01(2023)098}{\emph{JHEP} {\bf 01} (2023)
  098}, [\href{https://arxiv.org/abs/2206.14900}{{\tt 2206.14900}}].

\bibitem{Aharony:2008gk}
O.~Aharony, O.~Bergman and D.~L. Jafferis, \emph{{Fractional M2-branes}},
  \href{http://dx.doi.org/10.1088/1126-6708/2008/11/043}{\emph{JHEP} {\bf 11}
  (2008) 043}, [\href{https://arxiv.org/abs/0807.4924}{{\tt 0807.4924}}].

\bibitem{Klebanov:1998hh}
I.~R. Klebanov and E.~Witten, \emph{{Superconformal field theory on
  three-branes at a Calabi-Yau singularity}},
  \href{http://dx.doi.org/10.1016/S0550-3213(98)00654-3}{\emph{Nucl. Phys. B}
  {\bf 536} (1998) 199--218}, [\href{https://arxiv.org/abs/hep-th/9807080}{{\tt
  hep-th/9807080}}].

\end{thebibliography}\endgroup

\end{document}